\documentclass[a4paper,11pt]{article}

\usepackage{./auxi/jheppub}
\usepackage[utf8]{inputenc}
\usepackage[ngerman, english]{babel}
\usepackage[T1]{fontenc}
\usepackage[titletoc]{appendix}
\usepackage{titletoc}
\usepackage{graphicx}
\usepackage{subcaption} 
\usepackage{xcolor}
\usepackage{amsmath,amssymb,amsthm}
\usepackage{bm}
\usepackage{float}
\usepackage[format=plain,labelfont={bf,it},textfont=it]{caption}
\usepackage{multirow}
\usepackage{slashed} 
\usepackage{tabularx}
\usepackage{bbold}
\usepackage[shortlabels]{enumitem}
\usepackage{tikz}
\usetikzlibrary{positioning,arrows,calc}
\usetikzlibrary{arrows.meta}
\usetikzlibrary{decorations.pathmorphing}
\usetikzlibrary{decorations.markings}
\usetikzlibrary{shapes.geometric}
\usetikzlibrary{patterns}
\tikzset{
  snake it/.style={
    decorate, 
    decoration=snake,
    segment length=3
  }
}
\usepackage{xparse}
\usepackage{pdfpages} 
\usepackage{titlesec} 
\usepackage{fancyhdr} 
\usepackage{emptypage} 
\usepackage{dsfont} 

\usepackage{booktabs}
\usepackage{tabularx}
\definecolor{DarkBlueGrey}{RGB}{76,94,107}
\definecolor{MediumBlueGrey}{RGB}{110,135,153}
\definecolor{LightBlueGrey}{RGB}{134,163,184}
\definecolor{VeryLightBlueGrey}{RGB}{242,249,255}
\definecolor{WCOrange}{RGB}{242,146,29}
\definecolor{VeryLightOrange}{RGB}{255,245,233}
\definecolor{SCRed}{RGB}{179,48,48}
\definecolor{VeryLightRed}{RGB}{255,239,239}
\definecolor{VertexColor}{RGB}{242,146,29}
\definecolor{GluonColor}{RGB}{255,172,172}
\definecolor{SEColor}{RGB}{134,163,184}
\definecolor{EuclideanColor}{RGB}{0, 255, 255}

\definecolor{BGBox}{RGB}{255,254,230}
\definecolor{PlaneColor}{RGB}{230,230,230}
\definecolor{BlobColor}{RGB}{190,180,230}

\newcommand{\eqn}[1]{eq.~(\ref{#1})}

\def\Om{{\mathcal{O}}}

\def\a{{\alpha}}

\usepackage{bbm}

\newcommand\zb{{\bar{z}}}

\newif\ifstartcompletesineup
\newif\ifendcompletesineup
\pgfkeys{
    /pgf/decoration/.cd,
    start up/.is if=startcompletesineup,
    start up=true,
    start up/.default=true,
    start down/.style={/pgf/decoration/start up=false},
    end up/.is if=endcompletesineup,
    end up=true,
    end up/.default=true,
    end down/.style={/pgf/decoration/end up=false}
}
\pgfdeclaredecoration{complete sines}{initial}
{
    \state{initial}[
        width=+0pt,
        next state=upsine,
        persistent precomputation={
            \ifstartcompletesineup
                \pgfkeys{/pgf/decoration automaton/next state=upsine}
                \ifendcompletesineup
                    \pgfmathsetmacro\matchinglength{
                        0.5*\pgfdecoratedinputsegmentlength / (ceil(0.5* \pgfdecoratedinputsegmentlength / \pgfdecorationsegmentlength) )
                    }
                \else
                    \pgfmathsetmacro\matchinglength{
                        0.5 * \pgfdecoratedinputsegmentlength / (ceil(0.5 * \pgfdecoratedinputsegmentlength / \pgfdecorationsegmentlength ) - 0.499)
                    }
                \fi
            \else
                \pgfkeys{/pgf/decoration automaton/next state=downsine}
                \ifendcompletesineup
                    \pgfmathsetmacro\matchinglength{
                        0.5* \pgfdecoratedinputsegmentlength / (ceil(0.5 * \pgfdecoratedinputsegmentlength / \pgfdecorationsegmentlength ) - 0.4999)
                    }
                \else
                    \pgfmathsetmacro\matchinglength{
                        0.5 * \pgfdecoratedinputsegmentlength / (ceil(0.5 * \pgfdecoratedinputsegmentlength / \pgfdecorationsegmentlength ) )
                    }
                \fi
            \fi
            \setlength{\pgfdecorationsegmentlength}{\matchinglength pt}
        }] {}
    \state{downsine}[width=\pgfdecorationsegmentlength,next state=upsine]{
        \pgfpathsine{\pgfpoint{0.5\pgfdecorationsegmentlength}{0.5\pgfdecorationsegmentamplitude}}
        \pgfpathcosine{\pgfpoint{0.5\pgfdecorationsegmentlength}{-0.5\pgfdecorationsegmentamplitude}}
    }
    \state{upsine}[width=\pgfdecorationsegmentlength,next state=downsine]{
        \pgfpathsine{\pgfpoint{0.5\pgfdecorationsegmentlength}{-0.5\pgfdecorationsegmentamplitude}}
        \pgfpathcosine{\pgfpoint{0.5\pgfdecorationsegmentlength}{0.5\pgfdecorationsegmentamplitude}}
}
    \state{final}{}
}

\tikzset{
corner/.style={line width=1pt,dashed,draw=black,dash pattern=on 6pt off 4pt},
scalar/.style={line width=1pt,draw=black},
gluon/.style={line width=1pt,decorate, draw=GluonColor,
    decoration={complete sines,aspect=0,amplitude=1.25mm,segment length=1.5mm,start up,end up}},
gluontwo/.style={line width=1pt,decorate, draw=GluonColor,
    decoration={complete sines,aspect=0,amplitude=.7mm,segment length=1mm,start up,end up}},
ghost/.style={line width=1pt,loosely dotted,draw=black},
wilson/.style={line width=2pt,draw=black},
 }
\NewDocumentCommand\semiloop{O{black}mmmO{}O{above}}
{%
\draw[#1] let \p1 = ($(#3)-(#2)$) in (#3) arc (#4:({#4+180}):({0.5*veclen(\x1,\y1)})node[midway, #6] {#5};)
}

\usetikzlibrary{decorations.pathmorphing}
\definecolor{cutred}{RGB}{150,20,20}
\definecolor{schan}{RGB}{60,120,200}
\definecolor{tchan}{RGB}{245,150,40}

\newcommand{\OPEconvergence}{\begin{tikzpicture}[scale=1.6,
    cut/.style={cutred, line width=1.1pt, decorate,
                decoration={zigzag, segment length=5pt, amplitude=2pt}}]
  \pgfmathsetmacro{\rr}{2/3}      
  \pgfmathsetmacro{\ri}{1/\rr}    
  \pgfmathsetmacro{\L}{2*\ri+0.5} 
  \pgfmathsetmacro{\H}{\ri+0.5}   
  \fill[schan, opacity=0.35, even odd rule] (0,0) circle (\ri) (0,0) circle (\rr);
  \begin{scope}
    \clip (\rr/2,-\ri) rectangle (2*\ri,\ri);
    \fill[tchan, opacity=0.35] (\ri,0) circle (\ri);
  \end{scope}
  \begin{scope}[xscale=-1]
    \clip (\rr/2,-\ri) rectangle (2*\ri,\ri);
    \fill[tchan, opacity=0.35] (\ri,0) circle (\ri);
  \end{scope}
  \draw[->, gray] (-\L,0) -- (\L,0);
  \draw[->, gray] (0,-\H) -- (0,\H);
  \node[draw, inner sep=3pt, anchor=north east] at (\L,\H) {$w$};
  \draw[dashed, gray] (0,0) circle (1);
  \draw[cut] (-\L+0.1,0) -- (-\ri,0);
  \draw[cut] (-\rr,0) -- (\rr,0);
  \draw[cut] (\ri,0) -- (\L-0.1,0);
  \foreach \p in {-\ri,-\rr,0,\rr,\ri} \fill (\p,0) circle (1.8pt);
  \node[below=3pt] at (\ri,0) {$\tfrac1r$};
  \node[below=3pt] at (-\ri,0) {$-\tfrac1r$};
  \node[below=3pt] at (\rr,0) {$r$};
  \node[below=3pt] at (-\rr,0) {$-r$};
  \node[above left] at (0,0) {$0$};
\end{tikzpicture}}

\newcommand{\ContourThermal}{\begin{tikzpicture}[scale=1, baseline={([yshift=-.5ex]current bounding box.center)}]
\draw[scalar,-Latex] (0,0) -- (6.2,0);
\draw[scalar,-Latex] (3,-2) -- (3,2);
\node[] at (5.75,1.75) {$w'$};
\draw[scalar] (5.4,1.9) -- (5.4,1.45);
\draw[scalar] (5.4,1.45) -- (6,1.45);
\draw[-, decorate, decoration={zigzag, segment length=6, amplitude=3},line width=1,cutred] (0,0) -- (1,0);
\draw[fill=cutred,cutred] (1,0) circle (.075);
\draw[fill=cutred,cutred] (2,0) circle (.075);
\draw[-, decorate, decoration={zigzag, segment length=6, amplitude=3},line width=1,cutred] (2,0) -- (4,0);
\draw[fill=cutred,cutred] (4,0) circle (.075);
\draw[-, decorate, decoration={zigzag, segment length=6, amplitude=3},line width=1,cutred] (5,0) -- (6,0);
\draw[fill=cutred,cutred] (5,0) circle (.075);
\draw[scalar,-Latex] (.6,.3) -- (.7,.3);
\draw[scalar,-Latex] (3.5,.3) -- (3.6,.3);
\draw[scalar,-Latex] (5.6,.3) -- (5.7,.3);
\draw[scalar] (0,.3) -- (1,.3);
\draw[scalar] (0,-.3) -- (1,-.3);
\draw[scalar] (1,-.3) arc (270:450:.3);
\draw[scalar] (2,.3) -- (4,.3);
\draw[scalar] (2,-.3) -- (4,-.3);
\draw[scalar] (2,.3) arc (90:270:.3);
\draw[scalar] (4,-.3) arc (270:450:.3);
\draw[scalar] (5,.3) -- (6,.3);
\draw[scalar] (5,-.3) -- (6,-.3);
\draw[scalar] (5,.3) arc (90:270:.3);
\end{tikzpicture}}

\newcommand{\AnalyticStructureThermal}{\begin{tikzpicture}[scale = 1, baseline={([yshift=-.5ex]current bounding box.center)}]
\draw[scalar,-Latex] (0,0) -- (6.2,0);
\draw[scalar,-Latex] (3,-2) -- (3,2);
\node[] at (5.7,1.7) {$w'$};
\draw[scalar] (5.4,1.9) -- (5.4,1.45);
\draw[scalar] (5.4,1.45) -- (6,1.45);
\draw[fill=MediumBlueGrey,MediumBlueGrey] (4,1.25) circle (.075);
\node[MediumBlueGrey] at (4.7,1.25) {$w$};
\draw[scalar] (4,1.25) circle (.4);
\draw[scalar,-Latex] (3.62,1.09) -- (3.62,1.08);
\draw[-, decorate, decoration={zigzag, segment length=6, amplitude=3},line width=1,cutred] (0,0) -- (1,0);
\draw[fill=cutred,cutred] (1,0) circle (.075);
\node[cutred] at (1,-.5) {$-1/r$};
\draw[fill=cutred,cutred] (2,0) circle (.075);
\node[cutred] at (2,-.5) {$-r$};
\draw[-, decorate, decoration={zigzag, segment length=6, amplitude=3},line width=1,cutred] (2,0) -- (4,0);
\draw[fill=cutred,cutred] (4,0) circle (.075);
\node[cutred] at (4,-.5) {$r$};
\draw[-, decorate, decoration={zigzag, segment length=6, amplitude=3},line width=1,cutred] (5,0) -- (6,0);
\draw[fill=cutred,cutred] (5,0) circle (.075);
\node[cutred] at (5,-.5) {$1/r$};
\end{tikzpicture}}

\usepackage{amsmath}

\newcolumntype{L}[1]{>{\raggedright\arraybackslash}p{#1}}

\usepackage[dvipsnames]{xcolor}

\allowdisplaybreaks[4]

\begin{document} 

\thispagestyle{empty}

\vspace*{-.6in}
\begin{flushright}
\end{flushright}

\vspace{1cm}
{\large
\begin{center}
    {\Large \bf Thermal Current Correlators:  From  OPE to Conductivity}
\end{center}}

\vspace{0.5cm}

\begin{center}
    {Deniz N. Bozkurt,$^{a,}\footnote{deniz.bozkurt@kuleuven.be}$ 
    Waltraut Knop,$^{b,}\footnote{waltraut.knop@desy.de}$
    and Elli Pomoni$^{b,}\footnote{elli.pomoni@desy.de}$}\\[0.5cm] 
    { \small
    $^{a}$ 
Institute for Theoretical Physics and Leuven Gravity Institute, KU Leuven,
Celestijnenlaan 200D, 3001 Leuven, Belgium\\
    \small
    $^{b}$ Deutsches Elektronen-Synchrotron DESY, Notkestr. 85, 22607 Hamburg, Germany
    }
\vspace{1cm}

   \bf Abstract
\end{center}

\begin{abstract}
\noindent We extend the analytic thermal bootstrap to two-point functions of
conserved currents and use it to derive the conductivity from the thermal OPE.
We construct the corresponding thermal Polyakov blocks in closed form, at
arbitrary separation and momentum, and obtain inversion formulas relating
thermal OPE data to quasinormal modes. Through the Kubo formula, the
conductivity becomes a sum over these blocks plus a remainder. In the free
scalar and the large-$N$ $O(N)$ model, the resummed operator towers reproduce
the exact conductivity, including the Drude weight. For the $R$-current of
$\mathcal N=4$ SYM, the remainder is exponentially small at large frequency
yet supplies the entire dissipative DC conductivity.

\end{abstract}

\newpage

\setcounter{tocdepth}{3}

\noindent

\tableofcontents

\setcounter{page}{1}

\section{Introduction and Summary}

Thermal two-point functions of conformal field theories (CFTs) contain a wealth of non-trivial dynamical information, going beyond their zero-temperature counterparts, which are fixed by conformal symmetry up to a scaling dimension and a normalization. At short distances, thermal correlators are organized by the thermal operator product expansion (OPE), in which each exchanged operator is weighted by its OPE coefficient and its thermal one-point function. The Kubo--Martin--Schwinger (KMS) condition~\cite{Kubo:1957mj,Martin:1959jp}, which is not manifestly satisfied by the thermal OPE, provides the central consistency condition~\cite{El-Showk:2011yvt,Iliesiu:2018fao}. The positivity constraints underlying the zero-temperature conformal bootstrap are generally not available at finite temperature, since thermal OPE coefficients are not sign-definite.\footnote{The absence of positivity does not preclude a numerical approach. Sum rules following from the KMS condition were derived in~\cite{Marchetto:2023xap}, together with the asymptotic behaviour of heavy operators, which follows from Tauberian theorems. Building on these results, a numerical method was proposed in~\cite{Barrat:2024aoa} and used there to solve the critical $O(N)$ models with $N=1,2,3$.} The analytic thermal bootstrap instead relies on the analytic structure of the correlator. A dispersion relation, combined with a sum over thermal images, allows the correlator to be organized into thermal Polyakov blocks, each of which is KMS-symmetric and built from a single exchange~\cite{Barrat:2025nvu,Barrat:2025twb}. 

In momentum space, this construction provides a bridge between the ultraviolet and the infrared~\cite{Barrat:2026jfg,Arnaudo:2026axe}. The Euclidean correlator at Matsubara frequencies can be analytically continued to the retarded one, relating the thermal OPE, which governs the large-frequency and -momentum behavior, to the low-frequency response and the quasinormal modes that control the late-time relaxation of the thermal state~\cite{Berti:2009kk,Faulkner:2009wj}. Inversion formulas make this relation quantitative in both directions. Thus, short-distance CFT data provide direct access to the real-time dynamics of the theory at finite temperature.

The real-time response of thermal states is of interest in several contexts, from quantum critical systems to numerical simulations and black-hole physics. Thermal observables describe the universal response of systems near quantum critical points and relate conformal data to physical quantities such as transport coefficients~\cite{Sachdev:2011fcc,Herzog:2007ij,pelissetto2002critical}. Numerical simulations give direct access to thermal correlators in Euclidean time, but their continuation to real time is ill-posed without further analytic input~\cite{Witczak-Krempa:2013nua,Katz:2014rla,Witczak-Krempa:2015pia,Lucas:2016fju,Lucas:2017dqa}. Through the AdS/CFT correspondence, thermal states of holographic CFTs provide a field-theoretic description of black holes and black branes~\cite{Maldacena:1997re,Witten:1998zw,Gubser:1998bc}, allowing thermal correlators to probe quantum gravity in regimes that are otherwise hard to access. Thermal CFTs are also a comparatively tractable setting for studying CFTs on non-flat backgrounds, where the geometry breaks conformal symmetry but strong constraints inherited from the underlying theory remain~\cite{Benjamin:2023qsc,Benjamin:2024kdg,Buric:2024kxo,Diatlyk:2024qpr,Anand:2025mfh,Buric:2025uqt,Komargodski:2026ain,Buric:2026pes,Parmentier:2026aqh}. These motivations have driven a broad effort to constrain and compute thermal correlators~\cite{Alday:2020eua,Marchetto:2023xap,Marchetto:2023fcw,Niarchos:2025cdg,Barrat:2024aoa,Ghosh:2026xnp}, with concrete results ranging from the $O(N)$ models~\cite{Iliesiu:2018zlz,David:2023uya,David:2024naf,Barrat:2025wbi,Barrat:2026kea} to holographic theories~\cite{Dodelson:2022yvn,Parisini:2023nbd,Dodelson:2023vrw,Ceplak:2024bja,Buric:2025anb,Buric:2025fye,Dodelson:2025jff,Dodelson:2025rng,Barrat:2025twb,Arnaudo:2026der,Buric:2026pes,Araya:2026shz}, and, most recently, to direct relations between thermal OPE data and quasinormal modes~\cite{Barrat:2026jfg,Arnaudo:2026axe}.

So far, the analytic thermal bootstrap has been developed for two-point functions of scalar operators. Extending it to operators with spin is a natural next step for two reasons. The first is universality: every local CFT contains a stress tensor, and every CFT with a continuous global symmetry contains a conserved current. Their thermal correlators are therefore defined in broad classes of theories and provide universal probes of transport. In particular, the two-point function of a conserved current determines the conductivity, while that of the stress tensor governs the transport of energy and momentum. The second reason is resolution. A spinning two-point function decomposes into several channels under the rotation group preserved by the thermal state, with each channel probing exchanged operators through a different combination of tensor structures. Spinning correlators can therefore resolve the operator spectrum more finely than scalar ones. This additional structure also changes the analytic bootstrap itself: the tensor structures have distinct dispersive properties, affect which operators survive the dispersion relation, and are related to one another by conservation.

In this paper, we take the first step in this direction by extending the analytic thermal bootstrap to two-point functions of conserved currents. Starting from the thermal OPE, we derive the tensor-valued OPE blocks in every channel, imposing current conservation, and construct the corresponding thermal Polyakov blocks in closed form, in both position and momentum space. We determine which operators survive the dispersion relation and classify the contributions that it does not capture. In momentum space, we derive inversion formulas at both zero and nonzero spatial momentum, relating thermal OPE coefficients to quasinormal modes. We also use the Kubo formula to express the conductivity as a sum over thermal Polyakov blocks plus a remainder. We test this decomposition in three solvable theories: the free complex scalar, the critical $O(N)$ model at large $N$, and the $R$-current of planar $\mathcal N=4$ SYM at strong coupling. In each case, the low-frequency response is not captured by any single operator: it emerges either from resumming an infinite tower or from a remainder that is exponentially small at large frequency which is fully under control thanks to Polyakov blocks in momentum space. Finally, we apply the inversion formula to a diffusive correlator and identify which features of hydrodynamics cannot directly arise from a unitary thermal OPE. This complements~\cite{Delacretaz:2020nit}, where hydrodynamics was used to determine the asymptotic behaviour of OPE coefficients involving heavy operators. The same construction applies to more general spinning correlators. In a companion paper~\cite{Bozkurt:2026stress}, we carry it out for the stress tensor, where the transport coefficient tied to the thermal OPE is the viscosity. We begin with a summary of our main results.

\subsection*{Summary}
We start by considering the current-current correlator at finite temperature,
\begin{equation}
    G^{\mu\nu}(\tau,y)\equiv\left\langle \mathcal J^\mu(\tau,y)\mathcal J^\nu(0) \right\rangle_\beta\,,
\end{equation}
where $\mathcal J^\mu$ is a conserved current of dimension
$\Delta_{\mathcal J}=d-1$. The thermal background breaks $SO(d)$ to $SO(d-1)$,
and the correlator decomposes accordingly into four channels,
$\mathcal R\in\{00,ii,0i,(ij)\}$. Its thermal OPE reads 
\begin{equation}
    \left<\mathcal{J}^\mu (x) \mathcal{J}^\nu (0)\right>_\beta  =\sum_{\mathcal{O}\in \mathcal{J}\times \mathcal{J}}\,\frac{b_\mathcal{O}}{c_\mathcal{O}\beta^{\Delta_\Om}}F_{\Om}^{\mu\nu}\, ,
\end{equation}
where the thermal OPE blocks are given in \eqref{eq:currentOPEblock} and
projected onto the four channels in Appendix~\ref{app:OPEforallRep}. Unlike in
the scalar case~\cite{Iliesiu:2018fao}, the three-point coefficients are
included in the blocks for convenience: an exchanged operator of spin $J\geq2$ couples to two
currents through four tensor structures, reduced to two by conservation, and
each channel selects a different combination of them. 

We then follow~\cite{Barrat:2025nvu,Barrat:2026jfg} and develop the analytic
bootstrap for this correlator. The first question is which exchanges survive
the dispersion relation. As for external scalars~\cite{Barrat:2025nvu}, the
double-twist operators built from the external operator,
$[\mathcal J\mathcal J]_{n,\ell}$, drop out. For currents this is less
immediate: the tensor structures shift the condition for a block to carry a
singularity, and it is the regularity of the double-twist OPE, that removes the remaining candidates. Operators that are not of
this type, such as the bilinears $[\phi\phi]_{n,\ell}$ of an underlying scalar,
do survive, and they build up the conductivity in the examples below.

Starting from a single thermal OPE block, we perform the sum over thermal images to construct a new object, which provides a KMS-symmetric completion of the original exchange:
\begin{equation}
P_{\mathcal{O}}^\mathcal{R}=\sum_{m=-\infty}^\infty F_{\mathcal{O}}^\mathcal{R}(\tau+m,y)\;.
\end{equation}
As in the scalar case, this object can be interpreted as the original block supplemented by a tower of double-twist contributions. As emphasized in~\cite{Barrat:2025nvu,Barrat:2026jfg}, these building blocks satisfy several thermal bootstrap axioms by construction. In this respect, they play a role analogous to that of Polyakov blocks~\cite{Polyakov:1974gs,Gopakumar:2016wkt,Gopakumar:2016cpb}, which follow from a conformal dispersion relation~\cite{Carmi:2019cub}, and the crossing-symmetric inversions of individual conformal blocks~\cite{Mazac:2018qmi} in the conformal bootstrap. We therefore call them \emph{thermal Polyakov blocks}. The full correlator is expressed in terms of these thermal blocks as
\begin{equation}
    G^{\mathcal R}(r,w)=\sum_{\mathcal O\in\mathcal J\times\mathcal J}\frac{b_{\mathcal O}}{c_{\mathcal O}}\,P^{\mathcal R}_{\mathcal O}(r,w)+G^{\mathcal R}_{\text{arc}}(r,w)\,.
\end{equation}
Here $G^{\mathcal R}_{\rm arc}$ collects what the image-summed dispersion
relation does not capture. In Section~\ref{subsec:arcs} we classify its
possible sources: the arcs of the original contour, and the terms generated by
exchanging the OPE sum with the dispersive integral and with the sum over
images. We show that the image sum absorbs the contour arcs, and that what can
remain are the images of spurious singularities and terms independent of
$\tau$.

A thermal Polyakov block contains more than the exchange it is built from. The
dispersion relation removes the double-twist operators
$[\mathcal J\mathcal J]_{n,\ell}$, and the sum over images restores them with
coefficients fixed by the seed, which yields their large-spin and
large-dimension asymptotics
(Section~\ref{subsec:InterpretPolyakovBlocks}). The blocks are moreover
periodic functions on all of $S^1_\beta\times\mathbb R^{d-1}$, whereas the OPE
converges only for $\tau^2+y^2<\beta^2$. They can therefore be Fourier
transformed term by term, which we do in closed form. Continuing from positive
Matsubara frequencies then gives the retarded correlator
\begin{align}
    G_R^{\mathcal R}(\omega,\mathbf k)
    &=
    (-i)^{\sigma_{\mathcal R}}
    \sum_{\mathcal O\in\mathcal J\times\mathcal J}
    \frac{b_{\mathcal O}}
         {c_{\mathcal O}\beta^{\Delta_{\mathcal O}}}\,
    \widetilde P_{\mathcal O}^{\mathcal R}(-i\omega,\mathbf k)
    +G_{R,\mathrm{arcs}}^{\mathcal R}(\omega,\mathbf k)\,,
    \label{eq:intro-retarded-polyakov}
\end{align}
where $(-i)^{\sigma_{\mathcal R}}$ is the channel-dependent Wick-rotation
factor of \eqref{eq:current-Wick-inversion}, the subscript $R$ denotes the
retarded correlator, and $G^{\mathcal R}_{R,\mathrm{arcs}}$ is the
corresponding continuation of the arc term.

The momentum-space decomposition can also be read in the opposite direction.
Building on~\cite{Barrat:2026jfg}, we derive inversion formulas for conserved
currents at $k=0$ and at $k\neq0$, which extract thermal OPE data from the
retarded correlator and, when it is meromorphic, from its quasinormal modes.
Compared with the scalar case, the several channels of the current correlator,
related by conservation, give additional relations between OPE data and
quasinormal modes, and in particular new sum rules. As an application, we
invert the diffusive correlator of hydrodynamics, extrapolated to large
momentum. The result contains poles whose angular dependence is incompatible
with the spins allowed by unitarity at the corresponding dimensions, which
shows where non-hydrodynamic contributions are required to complete diffusion
into the correlator of a thermal CFT.

The most direct link between the OPE and transport is the Kubo formula. Applied
to the spatial trace of the retarded correlator at zero spatial momentum, it
gives the frequency-dependent conductivity
\begin{equation}
\begin{aligned}
    \sigma(\omega)
    &=-\frac{1}{d-1}\sum_{\mathcal O\in\mathcal J\times\mathcal J}
    a_{\mathcal O}^{ii}\,\bigl[-i\omega\bigr]^{d-3-\Delta_{\mathcal O}}
    +\sigma_{\rm arc}(\omega)\,,
\end{aligned}
\end{equation}
where $a^{ii}_{\mathcal O}$ are the weighted thermal OPE coefficients
\eqref{eq:kzero-ope-coef} and $\sigma_{\rm arc}$ is the contribution of
$G^{ii}_{\rm arc}$. Each operator contributes a single power of the frequency, so
this is an expansion at large frequency, in general an asymptotic
one~\cite{Manenti:2019wxs,Caron-Huot:2009ypo,Dodelson:2023vrw,Jia:2025jbi},
while the DC limit lies at the opposite end. Low-frequency transport is
therefore never the contribution of a single operator. It arises either from
resumming an infinite tower, or from the arc, which can be exponentially small
at large frequency and still finite as $\omega\to0$. The examples below realize
both.

We test this in three examples. For the free complex scalar in four
dimensions, summing the thermal Polyakov blocks of the identity and of the
bilinears $[\phi\phi]_{0,J}$ reproduces the exact Wick-contracted density
correlator in position space, with no arc. At zero momentum the response has a
ballistic (Drude) contribution and a pair-production
continuum~\cite{Damle:1997rxu}; in the normalization of
Section~\ref{u1current},
\begin{equation}
    \operatorname{Re}\sigma_{\mathrm{free}}(\omega)
    =\frac{\pi}{9\beta^2}\,\delta(\omega)
    +\frac{\omega}{48\pi}\coth\!\left(\frac{\beta\omega}{4}\right).
    \label{eq:intro-free-conductivity}
\end{equation}
The continuum tends to $1/(12\pi\beta)$ at zero frequency. The thermal term
responsible for this limit is exponentially small at large real frequency and
invisible in the power expansion, yet the resummed tower reproduces it.

For the critical $O(N)$ model in three dimensions at $N=\infty$, the
thermal saddle gives an exact current correlator against which we can
test the momentum-space thermal Polyakov blocks. The identity, the
thermal scalar and the stress tensor reproduce the leading
large-frequency terms obtained by~\cite{Katz:2014rla}.
At the next order, we find that the spin-four current and the
higher-twist spin-two sector both contribute to the conductivity.
Extracting the weighted OPE coefficients at all dimensions from the
exact correlator, we can Borel resum the block expansion and continue
it directly to real frequency. The resulting small-frequency conductivity is
\begin{equation}
    \sigma_{O(N)}(\omega)
    =\frac{i\mathcal D}{\pi\omega}
    -i\left[
        0.0173171\,\beta\omega
        +0.00116928\,(\beta\omega)^3
        +O\!\left((\beta\omega)^5\right)
    \right]\,,
    \label{eq:intro-on-conductivity}
\end{equation}
with
\begin{equation}
    \frac{\beta\mathcal D}{\pi}=0.109722\ldots .
\end{equation}
Both the Drude weight and the regular terms agree with the
small-frequency expansion of the exact saddle-point conductivity
in~\cite{Katz:2014rla}. Although the $1/\omega$ term cancels in the
large-frequency expansion, the resummed tower recovers the Drude pole
associated with the infinite lifetime of the charged excitations at
$N=\infty$. In this example the Euclidean Borel sum therefore gives
direct access to the retarded response without a separate arc
contribution or a need for a holographic model for the analytic continuation.

Finally, we compute the zero-momentum $R$-current correlator of
planar $\mathcal N=4$ SYM at infinite coupling using the momentum-space
thermal Polyakov blocks and the arc contribution. We extract the
weighted thermal OPE coefficients from the large-frequency expansion
of the holographic correlator~\cite{Myers:2007we} and Borel resum the
corresponding blocks. The Borel transform has poles at the bouncing singularities of the real-time
correlator, and the residues crossed when rotating the Borel contour determine
the arc.
Combining the two
contributions and applying the Kubo formula, we obtain the
small-frequency conductivity
\begin{equation}
    \sigma_R(\omega)
    =\frac{N_c^2}{16\pi\beta}
    \left[
        1-2i\gamma_E\mathfrak w
        +\zeta(2)\mathfrak w^2
        +O(\mathfrak w^4)
    \right],
    \quad \text{with} \quad
    \mathfrak w=\frac{\beta\omega}{2\pi}\,,
    \label{eq:intro-r-conductivity}
\end{equation}
in the contact-term convention of Section~\ref{subsec:rcurrent}.
This agrees with the small-frequency expansion of the known
holographic conductivity~\cite{Myers:2007we}. The thermal
Polyakov-block decomposition further identifies where the finite DC
response is encoded. In our resummation prescription, the arc is
exponentially suppressed at large positive real frequency, yet its
contribution to $\operatorname{Re}\sigma_R$ approaches
$N_c^2/(16\pi\beta)$ as $\omega\to0$. The dispersive part has
vanishing real part in this limit, and its imaginary part cancels
that of the arc. Thus the arc carries the entire dissipative DC
conductivity. 
Together with the $O(N)$ example, this illustrates the two mechanisms above:
at $N=\infty$ the resummed operator tower alone recovers the ballistic pole,
while for the holographic plasma, in the prescription used here, the arc
accounts for the finite dissipative response.

Taken together, these examples test the role of thermal Polyakov
blocks in relating the thermal OPE to transport. The conductivities
themselves are known. What the block decomposition makes explicit is
how their low-frequency behavior emerges upon resumming the UV
expansion, and when an arc contribution is also required. These
examples thus give a new account, in terms of thermal OPE data and
arcs, of how a Drude weight or a finite dissipative DC conductivity
arises in a thermal CFT. We plan to combine these results with the sum rules of
Appendix~\ref{sec:sumrules} to compute transport coefficients in theories where
they are not known, and to use the momentum-space inversion formulas to
constrain thermal OPE data from quasinormal modes and vice versa. A systematic
way to compute the arc contributions from OPE data alone, building on the
classification of Section~\ref{subsec:arcs}, is an important open problem, to
which we hope to return.

In what follows, we start by reviewing the basic properties of scalar
thermal correlators and generalize them to conserved current correlators
in Section~\ref{sec:sec2}. In Section~\ref{sec:three}, we derive the position-space
dispersion relations, construct the corresponding thermal Polyakov blocks
and discuss the origin of the arc contributions. 
In Section~\ref{sec:momentum}, we obtain
the momentum-space thermal Polyakov blocks for both the Euclidean and
retarded correlators. We then derive the momentum-space inversion formulas
at zero and nonzero spatial momentum in Section~\ref{sec:inversion}.
 In
Section~\ref{sec:Kubo}, we establish the connection between the thermal OPE
data and the conductivity through the Kubo formula. Finally, in
Section~\ref{eq:sec:examples}, we illustrate our framework in three
explicit examples. We relegate various technical details, thermal sum
rules and the inversion of a hydrodynamic correlator to the appendices.
\section{Current-current correlator and thermal OPE}
\label{sec:sec2}

In this section, we review the basic features of CFTs at finite temperature by placing them on the manifold $S^1 \times \mathbb{R}^{d-1}$. We begin by reviewing scalar two-point functions in this background, following the framework developed in \cite{Iliesiu:2018fao} and subsequently studied from the perspective of the analytic bootstrap in \cite{Barrat:2025nvu,Barrat:2025twb,Barrat:2026jfg}. In doing so, we emphasize the ingredients that become particularly important when extending the analysis to spinning correlators. We then turn to two-point functions of conserved currents on the thermal background and present their OPE, thereby setting up the analytic bootstrap problem studied in the next sections.

\subsection{Review of basics}

In a CFT on $\mathbb{R}^d$, conformal symmetry completely fixes the two- and three-point functions up to a set of theory-dependent data. The CFT data consists of the scaling dimensions $\Delta_{\mathcal{O}}$ of local operators and their three-point function coefficients $f_{\mathcal{O}_1\mathcal{O}_2\mathcal{O}_3}$. Conformal invariance furthermore implies that the only operator with non-vanishing one-point function is the identity.

We turn on temperature in a CFT by placing it on a $d$-dimensional cylinder, $S^1_{\beta}\times\mathbb{R}^{d-1}$, where the euclidean time direction ($\tau$) is periodically identified with period $\beta$, the inverse temperature. In this setup we label the coordinates as: 
\begin{equation}\label{eq:positionspaceCoord}
    x^\mu=\tau e^\mu+y^\mu\;, \quad\quad x^\mu x_\mu=r^2\;, \quad\quad  y^\mu y_\mu=y^2\;,
\end{equation}
additionally, we define two sets of unit vectors
\begin{equation}
     e^\mu=\delta^{0\mu}\;, \qquad n^\mu = y^\mu/|y|\;.\label{eq:positionspaceunit}
\end{equation}
On this geometry the rotational symmetry breaks from $SO(d)$ to $SO(d-1)$. As a result, primary operators with even spin and transforming in symmetric-traceless representations of $SO(d)$ can acquire non-vanishing one-point functions. These take the form
\begin{equation}\label{eq:onepointdef}
    \left<\mathcal{O}^{\mu_1 \cdots \mu_J}\right>_\beta = \frac{b_{\mathcal{O}}}{\beta^\Delta}(e^{\mu_1}\cdots e^{\mu_J}-\text{traces})\;,
\end{equation}
where $b_{\mathcal{O}}$ is the only undetermined coefficient. The non-vanishing thermal one-point functions imply that thermal two-point functions contain dynamical information beyond that fixed by symmetry. For scalars we define the thermal two-point function
\begin{equation}\label{eq:scalar2pt}
    g(\tau,y)\equiv\langle\phi(\tau,y)\phi(0,0)\rangle_\beta\,.
\end{equation}
At zero temperature, the OPE of two scalars takes the form
\begin{equation}\label{eq:scalarOPE}
	\phi(x)\times\phi(0)=\sum_{\mathcal{O}\in\phi\times\phi}\frac{f_{\phi\phi\mathcal{O}}}{c_\mathcal{O}}r^{\Delta_\mathcal{O}-2\Delta_\phi-J}x_{\mu_1}\cdots x_{\mu_J} \mathcal{O}^{\mu_1\cdots\mu_J}(0)\;,
\end{equation}
where the sum runs over operators $\mathcal{O}$ appearing in the $\phi\times\phi$ OPE. Here $f_{\phi\phi\mathcal{O}}$ denotes the corresponding zero-temperature three-point function coefficient, while $c_{\mathcal{O}}$ is the normalization of the two-point function of $\mathcal{O}$. While it can conventionally be set to one for many operators, it is useful to retain it explicitly since operators such as the stress tensor are often assigned a different normalization.

Now, using the identity
\begin{equation}\label{eq:GegenbauerID}
    r^{-J}(x_{\mu_1}\cdots x_{\mu_J})(e^{\mu_1}\cdots e^{\mu_J}-\text{traces})=\frac{J!}{2^J(\nu)_J}C^{(\nu)}_J(\eta)\,,
\end{equation}
where $C_J^{(\nu)}(x)$ are Gegenbauer polynomials, $\nu =\frac{d-2}{2}$ and $\eta=\frac{\tau}{r}$, we can insert the OPE into the thermal two-point function. This gives a thermal conformal block expansion:
\begin{equation}\label{eq:scalarBlockExp}
    g(\tau,y)=\sum_{\mathcal{O}\in\phi\times\phi}\frac{f_{\phi\phi\mathcal{O}}b_\mathcal{O}}{c_\mathcal{O}\beta^\Delta}\frac{J!}{2^J(\nu)_J}\left(\tau^2+y^2\right)^{\Delta_\mathcal{O}/2-\Delta_\phi}C^{(\nu)}_J(\eta)\, .
\end{equation}
The thermal two-point function is also constrained by the periodicity of the Euclidean thermal circle. In particular, the Kubo--Martin--Schwinger (KMS) condition implies
\begin{equation}\label{eq:scalarKMS}
    g\left(\frac{\beta}{2}-\tau,y\right)=g\left(\frac{\beta}{2}+\tau,y\right) \;.
\end{equation}
The block expansion above is not manifestly invariant under this transformation. This mismatch between the KMS constraint and the conformal block decomposition provides a useful set of constraints that can be exploited in thermal bootstrap applications, as in \cite{Iliesiu:2018fao,Marchetto:2023xap,Barrat:2025nvu,Karlsson:2019dbd,Iliesiu:2018zlz,Buric:2025anb,Buric:2025fye}. When the analytic thermal bootstrap framework is established using the dispersion relation as we will consider here, there is a list of \textit{bootstrap axioms} that we use as a starting point and also as a consistency check once the thermal correlators are computed using dispersion relation. These consistency conditions are \textit{KMS relation} as given in \eqref{eq:scalarKMS}, \textit{consistency with the OPE} as given in \eqref{eq:scalarBlockExp}, \textit{analytic structure} which we will describe detailly in Section \ref{subsec:analyticstructure}, \textit{Regge boundedness} which requires correlators to be polynomially bounded in the variables $(r, w)$\footnote{Here, $rw=\tau+iy$ and $r/w=\tau-iy$.}, in the Regge limit
    \begin{equation}
        w \to \infty \,, \quad  \text{with $r$ fixed}.
    \end{equation}
All of these axioms are satisfied by the analytic bootstrap for scalar by construction. In this work we will see that they are similarly satisfied by the dispersion relation for the current correlators. In addition to these conditions, there is also the equivalently essential \textit{clustering} requirement. At large spatial separation, the two-point function of a unitary theory must satisfy the clustering condition
    \begin{equation}
        g(\tau,y) \xrightarrow{y \to \infty} \langle \phi \rangle_\beta^2 + O(e^{-m_\text{th} y})\,,\label{eq:clustering}
    \end{equation}
    The precise approach to this asymptotic value depends on the theory. Note that the clustering decomposition may be violated if the theory is not unitary and in particular if there are operators with negative anomalous dimensions (see the discussion on this point in \cite{Barrat:2025nvu}). In general, for theories without an extensive symmetry structure,\footnote{A simple counterexample is the $4d$ free scalar theory, where the correlator between fundamental scalars decays as a power law: $g(\tau,x) \sim 1/x$.} the expected behavior is an exponential decay as given in \eqref{eq:clustering} 
    where $m_\text{th} \propto 1/\beta$ is the thermal mass. We will refer to these consistency conditions as we discuss various parts of the analytic bootstrap framework for current correlators and note the clustering behavior and its consequences for each example we consider.

\subsection{Thermal two-point function and blocks for currents}
\label{subsec:currentblocks}

In this paper, we extend this analysis from scalar to spinning external operators, specifically focusing on currents. We consider the thermal two-point function
\begin{equation}\label{eq:current2pt}
    G^{\mu\nu}(\tau,y)\equiv\left\langle \mathcal J^\mu(\tau,y)\mathcal J^\nu(0) \right\rangle_\beta\,,
\end{equation}
where $\mathcal{J}^\mu$ is a conserved current
\begin{equation}\label{eq:Jconservation}
    \partial_\mu \mathcal{J}^\mu=0\,,\quad \text{and} \quad \Delta_{\mathcal{J}}=d-1\,.
\end{equation}
Since the current transforms in the vector representation of $SO(d)$, it decomposes nontrivially under the breaking $SO(d)\longrightarrow SO(d-1)$ induced by the thermal background: the temporal component $\mathcal{J}^0$ is a singlet, while the spatial components $\mathcal{J}^i$, with $i = 1,\ldots,d-1$, form a vector under $SO(d-1)$. Correspondingly, the thermal two-point function \eqref{eq:current2pt} decomposes into two singlets, a vector, and a symmetric-traceless tensor of $SO(d-1)$.

To expand the correlator in these irreducible components, note that the only vectors available in the thermal background are the unit vector along the thermal circle, $e^\mu$, and the spatial unit vector $n^\mu$ (see \eqref{eq:positionspaceunit}). Consequently, $SO(d-1)$ covariance fixes each component up to a single scalar function of $(\tau,y)$ multiplying a unique tensor structure, and the full correlator takes the form
\begin{align}\label{eq:irrepGdecomp}
    G^{\mu\nu}(\tau,y)=G^{00}(\tau,y)\,e^\mu e^\nu +\,G^{ii}(\tau,y)\,\frac{P^{\mu\nu}}{d-1} +\,&G^{0i}(\tau,y)\left(e^\mu n^\nu + e^\nu n^\mu\right)\,\nonumber\\&+\,G^{(ij)}(\tau,y)\left(n^\mu n^\nu - \frac{P^{\mu\nu}}{d-1}\right)\,,
\end{align}
where $P^{\mu\nu}\equiv\delta^{\mu\nu}-e^\mu e^\nu$ projects onto the diagonal spatial directions. Here, $G^{00}$ and $G^{ii}$ are the two singlet channels, with the latter denoting the spatial trace, $G^{0i}$ is the vector channel, and $G^{(ij)}$ is the symmetric-traceless tensor channel. With a slight abuse of notation we use the same index labels for these scalar functions as for the corresponding tensor components, although all of the index structure is carried by the accompanying tensors. We refer to the four scalar functions collectively as
\begin{equation}\label{eq:irrepDecomp}
    G^{\mathcal{R}}(\tau,y)\,, \qquad \mathcal{R}\in\left\{00,\ ii,\ 0i,\ (ij)\right\}\,,
\end{equation}
where $\mathcal{R}$ labels the $SO(d-1)$ representation channel\footnote{Not to be confused with a retarded correlator which we will denote by $G_R$.}. 

The KMS condition acts differently on the temporal and spatial components of the current:
\begin{equation}\label{eq:J0transf}
    \mathcal{J}^0(\tau)=-\mathcal{J}^0(-\tau),\quad \text{while} \quad \mathcal{J}^i(\tau)=\mathcal{J}^i(-\tau)\,.
\end{equation}
It follows that the two singlet channels and the symmetric-traceless tensor channel are even under the KMS transformation, whereas the mixed temporal-spatial channel is odd. Thus, distinct representations of the current-current correlator exhibit the same periodic behavior under the $\tau\to\tau+\beta$ shift,
\begin{equation}\label{eq:currentKMSeven}
    G^{\mathcal{R}}\left(\frac{\beta}{2}-\tau,y\right)=G^{\mathcal{R}}\left(\frac{\beta}{2}+\tau,y\right), \quad \text{for} \quad \mathcal{R} \in \left\{00,\ ii,\ (ij)\right\}\;,
\end{equation}
whereas the vector representation is odd under the same reflection: 
\begin{equation}\label{eq:currentKMSodd}
    G^{0i}\left(\frac{\beta}{2}-\tau,y\right)=-\,G^{0i}\left(\frac{\beta}{2}+\tau,y\right)\,.
\end{equation}
We now look at the zero temperature OPE between two currents \cite{Costa:2011dw,Costa:2011mg}\footnote{For further information on the representations of spinning operators in OPE see also \cite{,Costa:2016hju,Reehorst:2019pzi} and the references there in.}. Since we are only interested in contributions to the thermal correlator arising from one-point functions, we restrict our attention to exchanged operators with even spin and in symmetric-traceless representations of $SO(d)$. For a generic symmetric-traceless exchanged operator $\mathcal{O}$ of spin $J$ and scaling dimension $\Delta$, there are up to four independent tensor structures compatible with rotational symmetry. All four structures are available for $J\geq 2$, while for $J=0$ only the first two exist \footnote{For $J=1$, only the first three structures are present. Since we restrict attention here to situations in which odd-spin operators do not acquire thermal one-point functions, the distinction will not be important for the applications considered below. It can, however, become relevant in backgrounds that source odd-spin one-point functions, for example in the presence of an external electric field.}:
\begin{equation}
    \begin{split}\label{eq:JJtensorstruc}
        \mathcal{J}^\mu (\vec{x}) \times \mathcal{J}^\nu (0) \supset\,  & f_{\!_{\mathcal{J}\mathcal{J}\mathcal{O}}}^{(1)} \,\delta^{\mu\nu}r^{\Delta-2\Delta_{\mathcal{J}}-J}(x_{\alpha_1}\cdots x_{\alpha_J})\,\mathcal{O}^{\alpha_1 \cdots \alpha_J}\\
        + &f_{\!_{\mathcal{J}\mathcal{J}\mathcal{O}}}^{(2)} \,x^\mu x^\nu r^{\Delta-2\Delta_{\mathcal{J}}-J-2}(x_{\alpha_1}\cdots x_{\alpha_J})\,\mathcal{O}^{\alpha_1 \cdots \alpha_J}\\
        + &f_{\!_{\mathcal{J}\mathcal{J}\mathcal{O}}}^{(3)} \,x^\mu r^{\Delta-2\Delta_{\mathcal{J}}-J}(x_{\alpha_1}\cdots x_{\alpha_{J-1}})\,\mathcal{O}^{\nu\,\alpha_1 \cdots \alpha_{J-1}}+ (\mu \leftrightarrow \nu)\\
        + &f_{\!_{\mathcal{J}\mathcal{J}\mathcal{O}}}^{(4)} \,r^{\Delta-2\Delta_{\mathcal{J}}-J+2}(x_{\alpha_1}\cdots x_{\alpha_{J-2}})\,\mathcal{O}^{\mu \nu\,\alpha_1 \cdots \alpha_{J-2} }\, .
    \end{split}
\end{equation}
The four coefficients $f_{\!_{\mathcal{J}\mathcal{J}\mathcal{O}}}^{(i)}$ are not independent once current conservation is imposed, which for an exchanged operator with $J\geq 2$ reduces the number of independent three-point function coefficients down to two through the following linear relations:
\begin{equation}\label{eq:spin2relations}
    \begin{split}
        (\Delta -2\Delta_{\mathcal{J}}-J)f_{\!_{\mathcal{J}\mathcal{J}\mathcal{O}}}^{(1)} + (\Delta -\Delta_{\mathcal{J}})f_{\!_{\mathcal{J}\mathcal{J}\mathcal{O}}}^{(2)} + (\Delta -2\Delta_{\mathcal{J}} -J)f_{\!_{\mathcal{J}\mathcal{J}\mathcal{O}}}^{(3)} =0,\\
        J f_{\!_{\mathcal{J}\mathcal{J}\mathcal{O}}}^{(1)} +(\Delta -\Delta_{\mathcal{J}}+1)f_{\!_{\mathcal{J}\mathcal{J}\mathcal{O}}}^{(3)} +(\Delta -2\Delta_{\mathcal{J}}-J+2)f_{\!_{\mathcal{J}\mathcal{J}\mathcal{O}}}^{(4)} =0.
    \end{split}
\end{equation}
For exchanged scalars we have $\left(J=f_{\!_{\mathcal{J}\mathcal{J}\mathcal{O}}}^{(3)}=f_{\!_{\mathcal{J}\mathcal{J}\mathcal{O}}}^{(4)}=0\right)$ and conservation reduces the two structures down to one:
\begin{equation}\label{eq:spin0relations}
    f_{\!_{\mathcal{J}\mathcal{J}\mathcal{O}}}^{(1)}(\Delta-2\Delta_{\mathcal{J}})+f_{\!_{\mathcal{J}\mathcal{J}\mathcal{O}}}^{(2)}(\Delta-\Delta_{\mathcal{J}})=0\;.
\end{equation}
Since the resulting expressions for the thermal blocks are somewhat cumbersome, we will retain all four coefficients in an abbreviated form $f_i \equiv f_{\!_{\mathcal{J}\mathcal{J}\mathcal{O}}}^{(i)}$ in the intermediate expressions and impose the conservation relations only when necessary.

To obtain the thermal conformal blocks, we insert the OPE expansion above into the thermal two-point function and evaluate the resulting tensor structures against the thermal one-point function of the exchanged operator \eqref{eq:onepointdef}. The derivatives of the Gegenbauer polynomials that arise in this procedure can be simplified using
\begin{equation}
    \frac{\partial^n}{\partial x^n}C^{\nu}_J(x)=2^n(\nu)_n C^{(\nu +n)}_{J-n}(x).
\end{equation}
This leads to the following conformal block expansion of the thermal two-point function of two currents: 
\begin{equation}\label{eq:currentOPE}
    \left<\mathcal{J}^\mu (x) \mathcal{J}^\nu (0)\right>_\beta  =\sum_{\mathcal{O}\in \mathcal{J}\times \mathcal{J}}\,\frac{b_\mathcal{O}}{c_\mathcal{O}\beta^{\Delta_\Om}}F_{\Om}^{\mu\nu}\, ,
\end{equation}
such that the thermal OPE blocks are given as\footnote{Note that, in the previous literature, thermal OPE blocks were defined as the purely kinematical part of the scalar thermal OPE in \eqref{eq:scalarBlockExp}. For spinning correlators, however, different representations of a given conformal primary can mix in the OPE. For convenience, we therefore define the current thermal OPE blocks to include the corresponding three-point function coefficients.}
\begin{equation}
    \begin{split}
        F_{\Om}^{\mu\nu}&=r^{\Delta-2\Delta_{\mathcal{J}}}\Bigg[\!\left(f_1 \delta^{\mu\nu}
        +f_2\frac{x^\mu x^\nu}{r^2}\right)\frac{J!}{2^J(\nu)_J}C^{(\nu)}_J(\eta)\\
        &+ f_3\frac{(J-1)!}{2^J(\nu)_J} \left(2\nu \left(x^\mu\partial^\nu \eta + x^\nu\partial^\mu \eta\right)C^{(\nu+1)}_{J-1}(\eta) + 2J \frac{x^\mu x^\nu}{r^2} C^{(\nu)}_J(\eta) \right)\\
        &+ f_4\frac{(J-2)!}{2^J(\nu)_J} \bigg(\!2\nu \left(r^{2} \partial^\mu \partial^\nu \eta + J\left(x^\mu \partial^\nu \eta + x^\nu \partial^\mu \eta\right)\right)C^{(\nu+1)}_{J-1}(\eta)\,+\\ 
        & \qquad+\left.4(\nu)_2\,r^{2}(\partial^\mu \eta)(\partial^\nu \eta)\,C^{(\nu +2)}_{J-2}(\eta) + J\left((J-2)\frac{x^\mu x^\nu}{r^2} +\delta^{\mu\nu}\right)C^{(\nu)}_J(\eta)\!\right)\!\Bigg]
   \end{split}\label{eq:currentOPEblock}
\end{equation}
where the sum runs over all even spin symmetric-traceless operators appearing in the $\mathcal{J}\times\mathcal{J}$ OPE and we suppressed the indices of the three point functions for convinience. From here on we will use $f_i$ instead of $f_{\!_{\mathcal{J}\mathcal{J}\mathcal{O}}}^{(i)}$, keeping in mind for each operator these three point functions differ. Note that for a scalar operator contribution to the OPE one must take the limit $J\to0$ together with $f_{3,4}\to0$. In this limit only the first line survives. This expansion converges when $|r|<\beta$. 

The four $SO(d-1)$ irreducible components of the current-current correlator, listed in \eqref{eq:irrepDecomp}, can now be obtained by projecting \eqref{eq:currentOPE} onto the corresponding representation channels. In this way, each channel admits a conformal block expansion whose coefficients are determined by the same set of exchanged operators and their thermal one-point function coefficients. For example the singlet representation in $\tau$ direction takes the form\footnote{We emphasize that the representation specific thermal OPE blocks as given in \eqref{eq:current-00repOPE} is the thermal OPE blocks given in \eqref{eq:currentOPEblock} but we strip the unit vectors given in \eqref{eq:irrepGdecomp} which is important to omit for defining the dispersion relation and the Fourier transform.},
\begin{equation}\label{eq:current-00repOPE}
    G^{00}(\tau,y)=\sum_{\mathcal{O} \in \mathcal{J}\times\mathcal{J}}\frac{b_\mathcal{O}}{c_\mathcal{O}\beta^\Delta}F_{\mathcal{O}}^{00}(\tau,y)
\end{equation}
such that the current thermal OPE block for this representations is given as
\begin{equation}
\begin{split}
&F_{\mathcal O}^{00}
=\mathcal N_{J}r^{\Delta_{\mathcal O}-2\Delta_{\mathcal J}}
\Bigg[
(f_1+f_2\eta^2)C_J^{(\nu)}(\eta)
+\frac{f_3}{J}
\Big(
4\nu\eta(1-\eta^2)C_{J-1}^{(\nu+1)}(\eta)
+2J\eta^2 C_J^{(\nu)}(\eta)
\Big)+\frac{f_4}{J(J-1)}
\nonumber\\
&
\quad\times
\Big(
2\nu(2J-3)\eta(1-\eta^2)
C_{J-1}^{(\nu+1)}(\eta)
+4(\nu)_2(1-\eta^2)^2
C_{J-2}^{(\nu+2)}(\eta)
+J\big(1+(J-2)\eta^2\big)
C_J^{(\nu)}(\eta)
\Big)
\Bigg].
\end{split}
\end{equation}
for 
\begin{align}
\mathcal N_{J}
\equiv
\frac{J!}{2^J(\nu)_J}\;.
\end{align}
Importantly, here we avoid writing the $J=0$ contributions separately since they can be obtained from the $J\geq2$ expression given above by taking $f_3,f_4\to0$ and $J\to0$. And note that a simple dimensional analysis for the different representations of the current-current tensor agrees with the OPE expansion given above however for exact coefficients are only obtained by taking $J,f_3,f_4\to0$. The explicit forms for the rest of the representations can be found in Appendix \ref{app:OPEforallRep}.

As in the scalar case, the resulting block decomposition is not manifestly invariant under the KMS transformation. Imposing the KMS relations in \eqref{eq:currentKMSeven} and \eqref{eq:currentKMSodd} therefore yields nontrivial constraints on the thermal conformal block expansion and can be used as input for a thermal bootstrap analysis. An additional important feature of the spinning case is that the different $SO(d-1)$ representation channels are not independent: a given exchanged operator contributes to all allowed channels with coefficients determined by the same zero-temperature OPE data and, crucially, by a single thermal one-point function coefficient $b_{\mathcal{O}}$. The relations between the representation channels therefore provide additional structure beyond the individual KMS constraints.

To demonstrate these internal relation between different representations and the implications of KMS and OPE we will focus on the analytic structure of the thermal correlators for spinning operators. A parallel route is to derive sum rules using the KMS invariance by taking derivatives at the KMS symmetric point, $(\tau,y)=(1/2,0)$:
\begin{align}
    \frac{\partial^n}{\partial \tau^n}\frac{\partial^\ell}{\partial y^\ell}G^\mathcal{R}(\tau,y)\Big|_{(\tau,y)=(1/2,0)}=0\;.\label{eq:sumruledef}
\end{align}
Since $G^{\mathcal R}$ is symmetric under $\tau\to1-\tau$ for $\mathcal R=00,ii,(ij)$ and anti-symmetric for $\mathcal R=0i$, see \eqref{eq:currentKMSeven} and \eqref{eq:currentKMSodd}, this condition is only non-trivial for odd $n$ in the even representations and for even $n$ in the vector representation. The remaining derivatives vanish identically by symmetry and impose no constraint. The non-trivial ones, on the other hand, constrain the thermal data, since the conformal block expansion is not manifestly invariant under $\tau\to1-\tau$. By using the large $\Delta$ and large $J$ asymptotics derived in Section \ref{subsec:InterpretPolyakovBlocks}, we can make use of the sum rules derived from the expression above and numerically obtain the thermal one-point functions of the operators with small $\Delta$ and $J$ as presented in \cite{Marchetto:2023xap,Barrat:2025wbi}. We present the sum rules in Appendix \ref{sec:sumrules} and present various checks however we leave the explicit numerical bootstrap problem to future.
\subsection{Analytic structure}\label{subsec:analyticstructure}

Finally, we need the analytic structure of the correlators. For the scalar thermal two-point function the analytic structure was argued in \cite{Iliesiu:2018fao}. This argument runs the same for external spinning operators and since the tensor components in \eqref{eq:irrepGdecomp} don't add any additional singularities, the tensor-stripped correlators should have the same structure.

It will be convenient to work with the tensor-stripped correlators $G^{\mathcal{R}}$ introduced in \eqref{eq:irrepDecomp}, where $\mathcal R$ labels one of the four $SO(d-1)$ representation channels. The tensor structures associated with the external currents are then kept fixed, and the dispersion relation can be formulated directly for the corresponding scalar functions. The different channels will only differ in their behavior under the discrete symmetries of the correlator, and consequently in the kernels appearing in the dispersion relation. Following \cite{Iliesiu:2018fao} and starting from the coordinates \eqref{eq:positionspaceCoord}, it is useful to introduce complex coordinates
\begin{equation}\label{eq:zbarzcoord}
    z = \tau + iy\,, \qquad \bar{z} = \tau - iy\,,
\end{equation}
and to parametrize them in terms of radial and angular variables
\begin{equation}\label{eq:rwCoordinates}
    z = rw\,, \qquad \bar{z} = \frac{r}{w}\,.
\end{equation}
For Euclidean kinematics, $w$ lies on the unit circle and for Lorentzian kinematics $w$ lies on the real $w$ axis. We will regard $w$ as a complex variable while keeping $r$ fixed and will study the analytic structure of the thermal correlator in the complex $w$-plane.

\begin{figure}[h!]
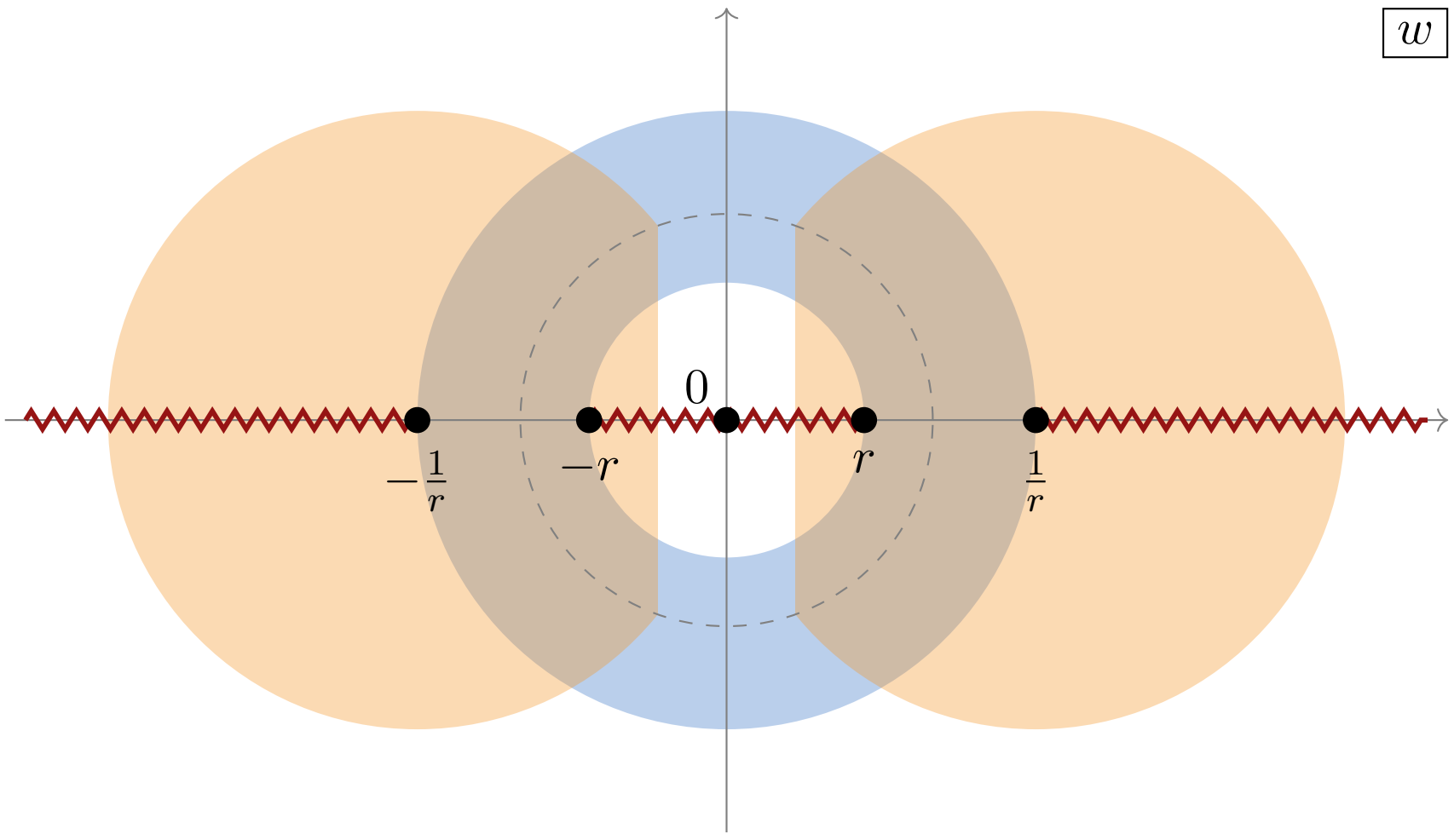

    \centering
    \OPEconvergence
    \caption{Analytic structure of the thermal current-current correlator in
the complex $w$-plane at fixed $r<1$. The blue and orange regions denote
the regions of convergence of the $s$- and $t$-channel thermal OPE
expansions, respectively. The branch cuts along the real axis originate
from the lightcone singularities of the thermal images. Note that only
the $t$-channel expansion gives access to the discontinuities across
the positive real axis.}
    \label{fig:OPEconvergence}
\end{figure}

The analytic structure of the scalar thermal two-point function derived in \cite{Iliesiu:2018fao,Barrat:2025nvu} relies only on general properties of thermal correlators: analyticity of the Euclidean correlator under continuation to complex coordinates, with singularities arising only when the two operators become lightlike separated, together with the periodicity of the thermal circle. None of these ingredients depend on the spin of the external operators, so the same argument applies to each component of $G^{\mu\nu}$. The tensor-stripped correlators $G^{\mathcal{R}}$ are in turn obtained from $G^{\mu\nu}$ by contracting with fixed tensor structures built from $e^\mu$ and $y^\mu$, which are polynomial in the coordinates and therefore cannot introduce additional singularities. Each $G^{\mathcal{R}}$ thus inherits the same $w$-plane analytic structure as in the scalar case, shown in Figure \ref{fig:OPEconvergence}. For simplicity we set $\beta=1$ for the rest of the manuscript keeping in mind that the $\beta$ can always be restored back by dimensional analysis.

At fixed $r<1$, the only branch cuts in the $w$-plane are at
\begin{equation}\label{eq:wPlaneCuts}
    \left(-\infty,-\frac1r\right)\,, \qquad (-r,0)\,, \qquad (0,r)\,, \qquad \left(\frac1r,\infty\right)\,.
\end{equation}
The branch points originate from the lightcone singularities of the correlator. For a fixed positive $r$, the lightcone itself, $z=0$ and $\bar z=0$, sits at $w=0$ and $w=\infty$. Its images under the thermal identification $\tau\to\tau\pm1$, namely $\bar z=\pm1$ and $z=\pm1$, give the remaining branch points at $w=\pm r$ and $w=\pm\frac1r$, respectively. Away from these cuts the correlator is analytic in the complex $w$-plane. The four cuts are mapped into each other by the transformations
\begin{equation}\label{eq:wtransf}
    w\longrightarrow \frac{1}{w}\,, \qquad w\longrightarrow -w\,.
\end{equation}
The first exchanges $z\leftrightarrow\bar z$, i.e. $y\to-y$, and reduces to complex conjugation on the Euclidean unit circle. The second sends $(\tau,y)\to(-\tau,-y)$. Their composition, $w\to-w^{-1}$, is the time reflection $\tau\to-\tau$ at fixed $y$. While $G^{00}$, $G^{ii}$, and $G^{(ij)}$ are even under both transformations, $G^{0i}$ is odd under the latter. This sign comes from $\mathcal{J}^0$ being odd under time reflection \eqref{eq:J0transf}, and is the same sign that distinguishes the KMS conditions \eqref{eq:currentKMSeven} and \eqref{eq:currentKMSodd}. Lastly, we will assume that $G^{\mathcal{R}}$ is polynomially bounded as $w\to\infty$, growing at most as $w^{J_\star}$ for some theory-dependent $J_\star$. By the $w\to w^{-1}$ symmetry, it then grows at most as $w^{-J_\star}$ as $w\to0$.

The thermal conformal block expansion \eqref{eq:currentOPE}, and hence its projections onto the channels $G^{\mathcal{R}}$ such as \eqref{eq:current-00repOPE}, converges for $|z|,|\bar z|<1$. At fixed $r$ this is the annulus $r<|w|<\frac1r$, marked blue in Figure \ref{fig:OPEconvergence}. We call this the $s$-channel expansion. Taking its KMS image $z\to1-z$, $\bar z\to1-\bar z$ gives the $t$-channel expansion, which converges for $|1-z|,|1-\bar z|<1$, marked orange in Figure \ref{fig:OPEconvergence}. This region surrounds the branch points $w=r$ and $w=\frac1r$. Importantly, the $t$-channel convergence region therefore partially covers the cuts $(0,r)$ and $(\frac1r,\infty)$, while the $s$-channel annulus lies strictly between the cuts and misses them completely. The cuts on the negative real axis are reached in the same way by the image expansion around $\tau=-1$, or equivalently via $w\to-w$.

\section{Thermal Polyakov blocks in position space}
\label{sec:three}

In this section, we derive the dispersion relations for the thermal current-current correlator starting from the analytic structure of the correlator described in the previous sections. Then we use these dispersion relations to define the corresponding thermal Polyakov blocks, generalizing the derivation in \cite{Barrat:2025nvu}. Without loss of generality we set $\beta=1$ in the rest of the manuscript and note that the $\beta$ factors can be restored by dimensional analysis.

\subsection{Dispersion relation}
\begin{figure}[t]
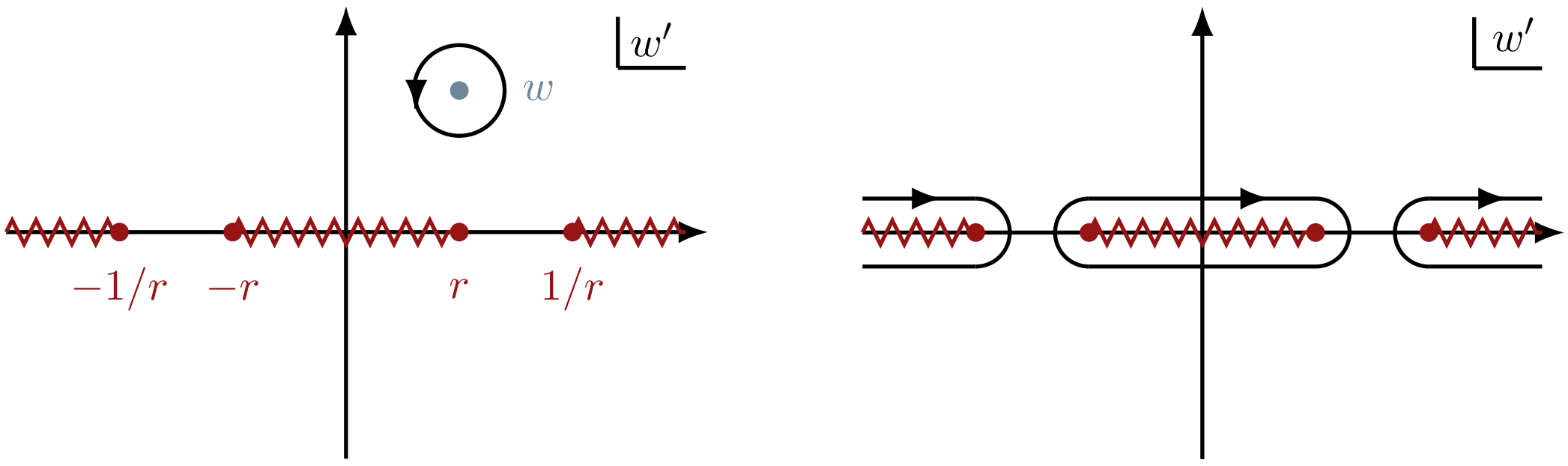

    \centering
    \begin{minipage}{.5\textwidth}
    \centering
    \AnalyticStructureThermal
    \end{minipage}%
    \begin{minipage}{.5\textwidth}
    \centering
    \ContourThermal
    \end{minipage} 
    \caption{\textbf{Left panel}: Analytic structure of a thermal correlator in the complex $w$-plane. \textbf{Right panel}: Contours used in the derivation of the dispersion relation.}
    \label{fig:AnalyticStructurethermal}
\end{figure}

We now derive the dispersion relation in the $w$-plane. The starting point
is Cauchy's formula,
\begin{equation}\label{eq:Cauchyform}
    G^{\mathcal{R}}(r,w)= \oint_{\mathcal{C}} \frac{\text{d} w'}{2 \pi i} \frac{G^{\mathcal{R}}(r,w')}{w' -w} \ .
\end{equation}
where $\mathcal{C}$ is a contour surrounding the point $w$ and lying within the analytic domain, see the left panel of Figure \ref{fig:AnalyticStructurethermal}.
We can deform the contour $\mathcal{C}$ away from the point $w$ and onto the branch cuts of the correlator. In doing so, we also encounter singularities at $w'=0$ and $w'\rightarrow\infty$ if $J_\star\geq0$. We refer to the latter as ``arc'' contributions. The resulting expression can therefore be written schematically as
\begin{equation}\label{eq:dispnoGMI}
    G^{\mathcal{R}}(r,w) = G^{\mathcal{R}}_{\text{cut}}(r,w) + G^{\mathcal{R}}_{\text{arc}}(r,w)\,,
\end{equation}
where $G^{\mathcal{R}}_{\text{cut}}$ denotes the contribution from the branch cuts (see right panel of figure \ref{fig:AnalyticStructurethermal}) and $G^{\mathcal{R}}_{\text{arc}}$ contains the contributions from the contours around $w'=0$ and $w'\rightarrow\infty$.

Using the symmetries \eqref{eq:wtransf}, we can map the contributions of all four cuts onto the single cut $(0,r)$. Defining the discontinuity as
\begin{equation}
    \operatorname{Disc}[G(r,w')] = G(r,w'+i0) - G(r,w'-i0)\,.
\end{equation}
the cut contribution becomes
\begin{equation}\label{eq:DRcut}
    G^{\mathcal{R}}_{\text{cut}}(r,w) = \int_0^{r} \frac{\text{d}w'}{2\pi i}\, K_{\pm}(w,w')\, \operatorname{Disc} \left[G^{\mathcal{R}}(r,w')\right]\,.
\end{equation}
with the kernels
\begin{equation}
    \begin{split}
        K_+(w,u)
        &\equiv
        \left[
            \frac{1}{u-w}+\frac{1}{u+w}
            -\frac{1}{u}
            \left(\frac{1}{1-uw}+\frac{1}{1+uw}\right)
        \right] \\
        &= \frac{2w^2(1-u^4)}
        {u(u^2-w^2)(1-u^2w^2)}, \\
        K_-(w,u)
        &\equiv
        \left[
            \frac{1}{u-w}+\frac{1}{u+w}
            +\frac{1}{u}
            \left(\frac{1}{1-uw}+\frac{1}{1+uw}\right)
        \right] \\
        &= \frac{2\left[2u^2-w^2(1+u^4)\right]}
        {u(u^2-w^2)(1-u^2w^2)}.
    \end{split}
\end{equation}
Since all four channels are even under $w\rightarrow -w$ the choice of kernel is determined by the transformation of $G^{\mathcal{R}}$ under $w\rightarrow w^{-1}$, which descends from the time-reflection property \eqref{eq:J0transf} of the current. For the correlators $G^{00}$, $G^{ii}$, and $G^{(ij)}$, which are even under this transformation, we use $K_+$, whereas for $G^{0i}$, which is odd, we use $K_-$.

We now want to evaluate the discontinuity using the thermal OPE. As discussed in the previous section, the $s$-channel expansion carries no information about the cuts. The discontinuity is instead accessed through the $t$-channel expansion,
\begin{equation}\label{eq:tchannelexp}
    G^{\mathcal R}(z,\bar z)\equiv \sum_{\mathcal O\in\mathcal J\times\mathcal J}\frac{b_{\mathcal O}}{c_{\mathcal O}}\,F^{\mathcal R}_{\mathcal O}(1-z,1-\bar z)\,,
\end{equation}
where $F^{\mathcal R}_{\mathcal O}$ are the projected blocks, e.g. \eqref{eq:current-00repOPE}. This expansion converges around the branch point $w=r$ and so covers part of the cut $(0,r)$, see Figure \ref{fig:OPEconvergence}. It does not, however, reach the region near $w'=0$. Consequently, inserting the $t$-channel expansion into \eqref{eq:DRcut} and exchanging the OPE sum with the integral does not give an exact representation of the full discontinuity. Instead, it captures the large-spin part of the thermal OPE, with corrections that are exponentially suppressed at large spin \cite{Barrat:2025nvu}. A related manifestation of this is that the result obtained from a single thermal image does not satisfy the KMS condition: it has the correct cuts, but it only reconstructs the part of the correlator accessible from one OPE region, while KMS relates this region to its thermal images.

We therefore use the generalized method of images, developed in \cite{Barrat:2025nvu,Barrat:2026jfg}, to reconstruct the thermal correlator. The idea is to apply the single-image dispersion relation to each image of the thermal OPE and then sum the resulting functions. To make this explicit, let us introduce coordinates associated with the $m$-th thermal image:
\begin{equation}\label{eq:imageCoordz}
    z_m=z+m\,, \qquad \bar{z}_m=\bar{z}+m\,,
\end{equation}
or equivalently
\begin{equation}\label{eq:imageCoordrw}
    r_m=\sqrt{(z+m)(\bar{z}+m)}\,, \qquad w_m=\sqrt{\frac{z+m}{\bar{z}+m}}\,.
\end{equation}
Summing the dispersive contribution of the $t$-channel expansion over all images defines the thermal Polyakov blocks of the current-current correlator,
\begin{equation}\label{eq:PolyakovBlock}
    P^{\mathcal R}_{\mathcal O}(r,w)\equiv\frac{1}{2}\sum_{m\in\mathbb Z}\int_0^{r_m}\frac{\mathrm{d}w'}{2\pi i}\,K_{\pm}(w_m,w')\,\operatorname{Disc}\left[F^{\mathcal R}_{t,\mathcal O}(r_m,w')\right]\,,
\end{equation}
where $F^{\mathcal R}_{t,\mathcal O}$ denotes a single term in the $t$-channel expansion \eqref{eq:tchannelexp} transformed to $r,w$ coordinates. The correlator in each representation channel then takes the form
\begin{equation}\label{eq:imageDR}
    G^{\mathcal R}(r,w)=\sum_{\mathcal O\in\mathcal J\times\mathcal J}\frac{b_{\mathcal O}}{c_{\mathcal O}}\,P^{\mathcal R}_{\mathcal O}(r,w)+G^{\mathcal R}_{\text{arc}}(r,w)\,,
\end{equation}
where $G^{\mathcal R}_{\text{arc}}$ now collects everything not reproduced by the image-summed dispersive integral, see the discussion in Section \ref{subsec:arcs}. The sum over images does not introduce additional branch cuts for the original correlator. Rather, each term is the dispersion-relation reconstruction performed in a different thermal image, and the purpose of the image sum is to incorporate the information from all thermal OPE regions that is missing from the single-image dispersion relation.

\subsection{Evaluating the thermal Polyakov blocks}
\label{subsec:evalope}
Let us first consider the ($m=0$) contribution to the thermal Polyakov block \eqref{eq:PolyakovBlock}. Since we are working with the $t$-channel OPE, the relevant discontinuity is taken across the corresponding $t$-channel branch cut. In terms of the radial variables $z$ and $\zb$, defined in \eqref{eq:zbarzcoord}, the cut $0<w<r$ is mapped to $\bar{z}>1$ and $0<z<r^2$. The branch point $\zb=1$ is located at $w=r$, while $z$ stays away from its own branch point at $z=1$. Only the dependence on $(1-\bar{z})$ can thus contribute to the discontiniuity.

To make this dependence explicit, recall that each block $F^{\mathcal{R}}_{\mathcal{O}}$ is of the form $r^{\Delta_{\mathcal O}-2\Delta_{\mathcal J}}$ times a polynomial in $\eta=\tau/r$, see \eqref{eq:currentOPEblock}. In the $t$-channel we have 
\begin{equation}
    r_t^2=(1-z)(1-\bar{z})=\left(r-\frac{1}{w}\right)(r-w)\quad \text{and} \quad \tau_t=1-\tau\, ,
\end{equation}
so expanding the Gegenbauer polynomials in $F^{\mathcal{R}}_{\mathcal{O}}(1-z,1-\bar{z})$ we obtain a finite sum of terms, schematically of the form
\begin{equation}\label{eq:schematicExp-tchannel}
    F^{\mathcal{R}}_{\mathcal{O}}(1-z,1-\bar{z})=\sum_{n=0}^{J/2+1} A^\mathcal{R}_n\tau_t^{2n}[(1-z)(1-\bar{z})]^{\Delta_{\mathcal O}/2-\Delta_{\mathcal J}-n}\;,\qquad\qquad \mathcal{R}\in\{00,ii,(ij)\}\;,
\end{equation}
and for the vector representation given as (for the spatial unit vector $n^i=y^i/y$),
\begin{equation}
    F_{\mathcal O}^{0i}(1-z,1-\bar z)
    =
    y\sum_{n=0}^{J/2}
    A_n^{0i}\,\tau_t^{2n+1}
    \left[(1-z)(1-\bar z)\right]^{
        \Delta_{\mathcal O}/2-\Delta_{\mathcal J}-n-1
    }.\label{eq:schematic-t-vector}
\end{equation}
Note that we can get rid of the $y$ factor above by just using $y^\mu$. However since unit vectors are more convenient to work with for the dispersion relation and allows us to isolate the thermal OPE blocks that contribute to $w-$plane analysis without worrying about the vector components we keep the overall factor of $y$ here. And when we consider the $y\to0$ limit in the following section we adjust the limit by dividing by this factor.

The expansion in \eqref{eq:schematicExp-tchannel} applies to
the even representations, while the vector representation has an
additional factor of $y$ and odd powers of $\tau_t$. Here, the upper limit of the sum for even representations follows because the angular polynomials of the thermal OPE blocks given in \eqref{eq:currentOPEblock}, have degree at most \(J+2\) however depending on the representation $\mathcal{R}$, some leading coefficients can vanish for particular OPE data. The coefficients $A_n^{\mathcal{R}}$ are fixed by the three-point function coefficients $f_i$ and are given in Appendix \ref{app:OPEforallRep}.

The important features are that $\tau_t$ is regular at $\bar{z}=1$, and that all powers of $(1-\bar{z})$ differ from $\Delta_{\mathcal O}/2-\Delta_{\mathcal J}$ by integers. There are two ways the discontinuity can then contribute. If $\Delta_{\mathcal O}/2-\Delta_{\mathcal J}$ is \underline{not} an integer, then each term in \eqref{eq:schematicExp-tchannel} has a branch cut starting at $\bar{z}=1$. Since the exponents of the different terms only differ by integers, they all pick up the same phase across the cut up to a sign $(-1)^n$, which can be absorbed by writing each term in terms of $(\bar{z}-1)$ rather than $(1-\bar{z})$. The discontinuity is then simply proportional to the block itself
\begin{equation}
    \operatorname{Disc}
    \left[F_{\mathcal O}^{\mathcal R}(1-z,1-\bar z)\right]
    =
    2i\sin(\pi(\Delta_{\mathcal O}/2-\Delta_{\mathcal J}))\,
    e^{i\pi(\Delta_{\mathcal O}/2-\Delta_{\mathcal J})}\,
    F_{\mathcal O}^{\mathcal R}(1-z,1-\bar z).\label{eq:discnonint}
\end{equation} 
Alternatively, if $\Delta_{\mathcal O}/2-\Delta_{\mathcal J}$ is an integer, all powers in \eqref{eq:schematicExp-tchannel} are integers and there is no branch cut. The block \underline{can} however have a pole at $\bar{z}=1$, namely whenever some term in \eqref{eq:schematicExp-tchannel} comes with a negative power of $(1-\bar{z})$. In this case the contour around the cut shrinks to a small circle around $w'=r$ and the contribution to the Polyakov block becomes a residue calculation. This happens if
\begin{equation}\label{eq:polecondition}
    \Delta_{\mathcal O}/2-\Delta_{\mathcal J} \in \mathbb{Z} \quad \text{and} \quad \Delta_{\mathcal O}/2-\Delta_{\mathcal J}-J/2-1<0
\end{equation}
In this case a part of the contributions coming from the thermal OPE blocks as given in \eqref{eq:schematicExp-tchannel} drop however the rest contributes. Therefore, when the condition given above is satisfied, for a non-trivial $n_*$, the following expression
\begin{equation}\label{eq:schematicExp-tchannel-case2}
    F^{\mathcal{R}}_{\mathcal{O}}(1-z,1-\bar{z})=\sum_{n=n_*}^{J/2+1} A^\mathcal{R}_n\tau_t^{2n}[(1-z)(1-\bar{z})]^{\Delta_{\mathcal O}/2-\Delta_{\mathcal J}-n}\;,\qquad \mathcal{R}\in\{00,ii,(ij)\}\;,
\end{equation}
gives a non-trivial contribution to the dispersion relation. This also holds for the vector representation given in \eqref{eq:schematic-t-vector}. In this case, the zero of $\sin(\pi(\Delta_{\mathcal O}/2-\Delta_{\mathcal J}))$ in \eqref{eq:discnonint} is compensated by a pole of the dispersive integral, coming from the non-integrable behavior at $w'=r$, and the two together reproduce the residue.

Operators that do not fall in these two categories do not contribute: they have integer $\Delta_{\mathcal O}/2-\Delta_{\mathcal J}$ and only non-negative powers of $(1-\bar{z})$, so their $t$-channel blocks have neither a cut nor a pole. These are in particular the double twist operators with
\begin{equation}
    \Delta_{[\mathcal{J}\mathcal{J}]_{n,J}}=2\Delta_{\mathcal{J}}+2n+J \quad \text{with}\quad n\geq 1\,.
\end{equation}
In particular depending on whether the indices of the two current operators are contracted or not there are two families which have these scaling dimensions and spin. The sum over Polyakov blocks therefore can contain less operators than the sum over conformal blocks. 

It is instructive to compare these conditions to the scalar case \cite{Barrat:2025nvu,Barrat:2026jfg}. The first case is identical: for non-integer $\Delta_{\mathcal O}/2-\Delta_{\mathcal J}$ the discontinuity is proportional to $\sin(\pi(\Delta_{\mathcal O}/2-\Delta_{\mathcal J}))$ and the dispersion relation reconstructs the full block. The second case, however, includes more operators. For scalar external operators the block is $r^{\Delta_{\mathcal O}-2\Delta_{\mathcal J}}C^{(\nu)}_J(\eta)$, a polynomial of degree $J$ in $\eta$, so the lowest power of $(1-\bar z)$ is $\Delta_{\mathcal O}/2-\Delta_{\mathcal J}-J/2$. A pole then only arises for $\Delta_{\mathcal O}/2-\Delta_{\mathcal J}<\frac J2$, and in particular all double-twist operators $\Delta_{\mathcal O}=2\Delta_\phi+J+2n$ with $n\geq0$ are annihilated by the dispersion relation. We will see later in section \ref{subsubsec:GFVF} that double traces built from the external spin-1 operator will also not contribute as in the scalar case, but for a different reason. Other operators with this dimension though will generically contribute.

We now turn to the sum over images. The analysis above applies to each image separately, with $(r,w)$ replaced by $(r_m,w_m)$. Summing over $m$, the thermal Polyakov block for non-integer $\Delta_{\mathcal O}/2-\Delta_{\mathcal J}$ becomes the sum over thermal images of the block itself, while for integer $\Delta_{\mathcal O}/2-\Delta_{\mathcal J}$ satisfying \eqref{eq:polecondition} it becomes the sum over images of its principal part: 
\begin{equation}\label{eq:Polyakovimages}
    P_{\mathcal{O}}^\mathcal{R}=\sum_{m=-\infty}^\infty  F_{\mathcal{O}}^\mathcal{R}(\tau+m,y)\;.
\end{equation}
To evaluate the image sums explicitly, we remind ourselves that after expanding the Gegenbauer polynomials, each term in \eqref{eq:Polyakovimages} is of the form $\tau_m^{a}\,r_m^{2(\Delta_{\mathcal O}/2-\Delta_{\mathcal J}-n)}$ with $\tau_m=\tau+m$. Following \cite{Barrat:2026jfg}, these sums can be written in terms of the Epstein-Hurwitz $\zeta$-function,
\begin{equation}\label{eq:EHdefiniton}
    \zeta_{\text{EH}}(q;\tau,y)=\sum_{m\in \mathbb{Z}}\frac{1}{(y^2 + (\tau+m)^2)^{q}} = \sum_{m\in \mathbb{Z}} \frac{1}{r_m^{2q}}\, ,
\end{equation}
which converges for $\text{Re}(q)>1/2$. Extending to arbitrary $q$ through analytic continuation one has
\begin{equation}\label{eq:EHZeta_AnalyticContinuation}
    \zeta_{\mathrm{EH}}(q;\tau,y)= \frac{\sqrt{\pi}\,\Gamma\!\left(q-\frac{1}{2}\right)}{\Gamma(q)}\,y^{1-2q}+\frac{4\pi^q}{\Gamma(q)}\,y^{1/2-q}\,\sum_{n=1}^{\infty}n^{\,q-\frac{1}{2}}K_{q-\frac{1}{2}}\!\left(2\pi n y\right)\cos \!\left(2\pi n \tau \right)\,.
\end{equation}
where $K_q(x)$ is modified Bessel function of the second kind. To evaluate the thermal Polyakov blocks explicitly, we first expand the Gegenbauer polynomials in a single image block in \eqref{eq:Polyakovimages}. This gives a finite sum of terms involving powers of $r$ and $\eta=\tau/r$. We can then eliminate the dependence on $\eta$ by writing $\tau^2=r^2-y^2$ and expanding the resulting powers using the generalized binomial theorem. In this way, each term can be expressed as a sum of terms involving only powers of $r$ and $y$.


We now perform the sum over thermal images by replacing $r$ with $r_m$ and $\tau$ with $\tau_m=\tau+m$ in each term. In the even representations, the image sums can be written in terms of the Epstein--Hurwitz zeta function defined in \eqref{eq:EHdefiniton}. For the vector representation, the additional factor of $\tau_m$ is absorbed into a $\tau$-derivative, so that the image sums are instead given by the derivative of the Epstein--Hurwitz zeta function. The thermal Polyakov blocks can then be written as
\begin{equation}
\begin{aligned}
    P_{\mathcal O}^{\mathcal R}(\tau,y)
    &=
    \sum_{n=0}^{J/2+1} A_n^{\mathcal R}
    \sum_{k=0}^{n}
    (-1)^k\binom{n}{k}y^{2k}\,
    \zeta_{\mathrm{EH}}
    (\Delta_{\mathcal J}-\Delta_{\mathcal O}/2+k;\tau,y),
    \qquad
    \mathcal R=00,ii,(ij),
    \\
    P^{0i}_{\mathcal O}(\tau,y)&=y\sum_{n=0}^{J/2}A^{0i}_n\sum_{k=0}^n\binom nk\frac{(-1)^k y^{2k}}{(\Delta_{\mathcal O}-2\Delta_{\mathcal J}-2k)}\,\partial_\tau\zeta_{\rm EH}(\Delta_{\mathcal J}-\Delta_{\mathcal O}/2+k;\tau,y).
\end{aligned}
\end{equation}
Note that the summand in the vector representation is regular at $k=\Delta_{\mathcal O}/2-\Delta_{\mathcal J}$. The zeta functions and image sums are understood by analytic
continuation whenever necessary. 

This expression holds for all exchanged operators and the analytic continuation of the Epstein--Hurwitz zeta function automatically distinguishes how an operator contributes. Since both terms in \eqref{eq:EHZeta_AnalyticContinuation} are proportional to $1/\Gamma(q)$, the function vanishes identically at non-positive integer $q$,
\begin{equation}
    \zeta_{\rm EH}(q;\tau,y)=0 \quad \text{for}\quad q=0,-1,-2,\dots\,,
\end{equation}
while it is non-zero otherwise. For the arguments $q=\Delta_{\mathcal J}-\Delta_{\mathcal O}/2+k$ appearing above, there are three cases. If $\Delta_{\mathcal O}-2\Delta_{\mathcal J}$ is not an even integer, the operator contributes through a full discontinuity and every term in the sum is used as is. If $\Delta_{\mathcal O}-2\Delta_{\mathcal J}$ is an even integer with $\Delta_{\mathcal O}<2\Delta_{\mathcal J}+J+2$, the operator contributes only through a residue, and the terms with $2k\leq\Delta_{\mathcal O}-2\Delta_{\mathcal J}$ (a strict inequality for the vector representation) vanish, leaving precisely the principal part entering \eqref{eq:Polyakovimages}. Finally, if $\Delta_{\mathcal O}\geq2\Delta_{\mathcal J}+J+2$, every Epstein--Hurwitz function in the sum vanishes and the operator has no discontinuity or residue, so its thermal Polyakov block is zero. This exactly reproduces the classification of contributing operators from the beginning of the section.

For scalar exchanged operators these expressions drastically simplify. Setting $J=0$ and $f_3=f_4=0$ gives
\begin{equation}\label{eq:polyakovScalars}
\begin{aligned}
    P_{\mathcal O}^{00}(\tau,y)
    &=
    (f_1+f_2)\,
    \zeta_{\mathrm{EH}}
    (\Delta_{\mathcal J}-\Delta_{\mathcal O}/2;\tau,y)
    -f_2y^2\,
    \zeta_{\mathrm{EH}}
    (\Delta_{\mathcal J}-\Delta_{\mathcal O}/2+1;\tau,y),
    \\
    P_{\mathcal O}^{ii}(\tau,y)
    &=
    (d-1)f_1\,
    \zeta_{\mathrm{EH}}
    (\Delta_{\mathcal J}-\Delta_{\mathcal O}/2;\tau,y)
    +f_2y^2\,
    \zeta_{\mathrm{EH}}
    (\Delta_{\mathcal J}-\Delta_{\mathcal O}/2+1;\tau,y),
    \\
    P_{\mathcal O}^{(ij)}(\tau,y)
    &=
    f_2y^2\,
    \zeta_{\mathrm{EH}}
    (\Delta_{\mathcal J}-\Delta_{\mathcal O}/2+1;\tau,y),
    \\
    P_{\mathcal O}^{0i}(\tau,y)
    &=
    \frac{f_2\,y}{\Delta_{\mathcal O}-2\Delta_{\mathcal J}}\,\partial_\tau\zeta_{\rm EH}(\Delta_{\mathcal J}-\Delta_{\mathcal O}/2;\tau,y).
\end{aligned}
\end{equation}
The scalar-exchange expressions at integer
$\Delta_{\mathcal O}/2-\Delta_{\mathcal J}$ are understood using the same continuation
and dispersive prescription. 

Compared with a scalar external correlator, the tensor structures
of the current correlator produce several powers of $r_m$ and
$\tau_m$. Consequently, the even representations involve
Epstein--Hurwitz functions with shifted arguments, while the vector
representation contains the additional factor $\tau+m$ displayed
above. For nonzero-spin exchanged operators, further shifts arise
from the Gegenbauer polynomials in the thermal blocks.


\subsection{Interpretation of thermal Polyakov blocks}
\label{subsec:InterpretPolyakovBlocks}

In this section we develop some intuition for the thermal Polyakov blocks. We first consider the generalized free vector field, where the thermal correlator turns out to be a single Polyakov block, that of the identity exchange. This simple example also allows us to understand why double traces, despite having dimensions that would a priori allow them to contribute, drop out of the Polyakov block expansion.

We then expand the Polyakov blocks back into conformal blocks. This makes explicit how the double traces are still contained in a Polyakov block, as a tower generated by its thermal images, and gives access to their large-$J$ asymptotics. Finally, we take the $y\to0$ limit. In this limit the spin resolution is lost and the current-current correlator becomes very similar to the scalar thermal correlator, but the induced coefficients can be computed in closed form, which gives their large-$\Delta$ asymptotics. These asymptotics are needed to solve the sum rules discussed in Section \ref{subsec:currentblocks} and in more detail in Appendix \ref{sec:sumrules}.

\subsubsection{Generalized free vector fields}
\label{subsubsec:GFVF}

We start with the simplest example, a generalized free vector field (GFVF) $V^\mu$ in $d$ dimensions. In this example the spin-1 field does not have to be a conserved current, so we keep its dimension $\Delta_V$ general, subject only to the unitarity bound $\Delta_V\geq d-1$. For $\Delta_V=d-1$ the field is conserved and we recover the setup of the previous sections. For generic $\Delta_V$ the conservation relations \eqref{eq:spin2relations} do not apply and all four three-point coefficients $f_i$ are independent. None of the analysis of the previous sections relied on conservation, so everything goes through with $\Delta_{\mathcal J}\to\Delta_V$.

At zero temperature, conformal symmetry fixes the two-point function of a vector primary of any dimension to be
\begin{equation}\label{eq:GFVF2pt}
    \langle V^\mu(x)\, V^\nu(0) \rangle = \frac{C_V}{r^{2\Delta_V}}\left( \delta^{\mu\nu} - 2 \frac{x^\mu x^\nu}{r^2} \right)\;,
\end{equation}
where $C_V$ is the normalization. Since the theory is generalized free, the thermal two-point function is obtained by summing over the thermal images of \eqref{eq:GFVF2pt}. Projecting onto the four representation channels gives
\begin{equation}\label{eq:GFVFchannels}
    \begin{split}
        G^{00}(\tau,y)&=C_V\sum_{m\in\mathbb Z}\frac{y^2-\tau_m^2}{r_m^{2\Delta_V+2}}=C_V\Big[2y^2\,\zeta_{\text{EH}}(\Delta_V+1,\tau,y)-\zeta_{\text{EH}}(\Delta_V,\tau,y)\Big]\\
        G^{ii}(\tau,y)&=C_V\sum_{m\in\mathbb Z}\frac{(d-1)\,r_m^2-2y^2}{r_m^{2\Delta_V+2}}=C_V\Big[(d-1)\,\zeta_{\text{EH}}(\Delta_V,\tau,y)-2y^2\,\zeta_{\text{EH}}(\Delta_V+1,\tau,y)\Big]\\
        G^{0i}(\tau,y)&=-2C_V\,y\sum_{m\in\mathbb Z}\frac{\tau_m}{r_m^{2\Delta_V+2}}=\frac{C_V}{\Delta_V}\,y\,\partial_\tau\zeta_{\text{EH}}(\Delta_V,\tau,y)\\
        G^{(ij)}(\tau,y)&=-2C_V\,y^2\sum_{m\in\mathbb Z}\frac{1}{r_m^{2\Delta_V+2}}=-2C_V\,y^2\,\zeta_{\text{EH}}(\Delta_V+1,\tau,y)\,.
    \end{split}
\end{equation}
Note that all images enter with the same sign, including in the mixed channel. $G^{0i}$ is odd under time reflection, but like the other channels it is periodic under $\tau\to\tau+1$, and its oddness is already carried by the single image through the factor $\tau_m$.

Comparing \eqref{eq:GFVFchannels} to the Polyakov blocks of a scalar exchange \eqref{eq:polyakovScalars}, we notice that the thermal correlator is exactly a single spin-0 Polyakov block, namely that of the identity. The identity has $\Delta=0$ and its three-point coefficients can be read off from \eqref{eq:GFVF2pt}: $f_1=C_V$ and $f_2=-2C_V$. Its Polyakov block is the sum over images of its thermal block, which is precisely \eqref{eq:GFVFchannels},
\begin{equation}\label{eq:GFVFisIdentity}
    G^{\mathcal R}(\tau,y)=P^{\mathcal R}_{\mathbf 1}(\tau,y)\;.
\end{equation}
In particular, the arc contribution vanishes and no other operator contributes to the Polyakov block expansion.

This might seem surprising, since the OPE of two generalized free vectors does contain double-trace operators, and some of them have dimensions low enough that their blocks could a priori have poles at $\bar z=1$ and hence contribute to the dispersion relation, see \eqref{eq:polecondition}. Schematically, the even-spin double traces appearing in $V\times V$ are
\begin{equation}\label{eq:GFVFspec}
    \begin{aligned}
        &:\!V_{(\mu_1}\,\Box^n \partial_{\mu_2}\cdots\partial_{\mu_{J-1}}\,V_{\mu_J)}:\qquad &&\Delta=2\Delta_V+2n+J-2\\
        &:\!(\partial_\rho V^{\rho})\,\Box^n\partial_{(\mu_1}\cdots\partial_{\mu_{J-1}}\,V_{\mu_J)}:\qquad &&\Delta=2\Delta_V+2n+J\\
        &:\!V_{\rho}\,\Box^n\partial_{( \mu_1}\cdots\partial_{\mu_J)}\,V^{\rho}\!:\;\qquad &&\Delta=2\Delta_V+2n+J
    \end{aligned}
\end{equation}
where, as usual, these are shorthand for the conformal primaries after subtracting traces and descendants. The family in the second line only exists if $V$ is not conserved. It is convenient to label all of these by their dimension, $\Delta=2\Delta_V+J+2k$, so that the first family has $k=n-1$ and the other two have $k=n$. The pole condition \eqref{eq:polecondition} then reads $k\leq0$. This includes the first family with $n=0,1$ and the other two with $n=0$.

To see why these operators nevertheless do not contribute, we go back to the OPE. For a generalized free field,
\begin{equation}\label{eq:GFVFOPE}
    V^\mu(x)V^\nu(0)=\langle V^\mu(x)V^\nu(0)\rangle+:\!V^\mu(x)V^\nu(0)\!:\;,
\end{equation}
and the normal-ordered product is regular at $x=0$, so it can be Taylor expanded in $x$. All double traces come from this second term. As a result, the coefficient with which a double-trace primary of dimension $\Delta=2\Delta_V+J+2k$ appears in the OPE must be a homogeneous polynomial in $x$ of degree $\Delta_{\mathcal O}-2\Delta_{\mathcal J}=J+2k$. Comparing with the four tensor structures in \eqref{eq:JJtensorstruc}, which come with radial factors
\begin{equation}\label{eq:radialfactors}
    f_1:\ r^{2k}\;,\qquad f_2:\ r^{2k-2}\;,\qquad f_3:\ r^{2k}\;,\qquad f_4:\ r^{2k+2}\;,
\end{equation}
each $f_i$ has to vanish whenever its radial factor is a negative power. This gives
\begin{equation}\label{eq:GFVFfconstraints}
    \begin{aligned}
        k=-1:&\quad f_1=f_2=f_3=0\\
        k=0:&\quad f_2=0\;.
    \end{aligned}
\end{equation}
This holds for each primary separately, independently of how the degenerate operators in \eqref{eq:GFVFspec} mix. If $V$ is conserved, the relations \eqref{eq:spin2relations} are then imposed on top of \eqref{eq:GFVFfconstraints}, and one can check that the two are compatible.

The constraints \eqref{eq:GFVFfconstraints} remove precisely the structures with negative powers of $r^2$, which are the only ones that can produce a pole at $\bar z=1$. Polynomiality of the double traces in the OPE and the absence of poles in their blocks are equivalent. The thermal blocks of all double traces are polynomial in $\tau$ and $y$, so they have neither a cut nor a pole and are annihilated by the dispersion relation. Equivalently, in the image-sum representation they only produce $\zeta_{\text{EH}}(-j,\tau,y)$ with $j=0,1,2,\ldots$, which vanish identically.

So, just as for external scalars, double traces do not contribute to the Polyakov block expansion, but for a different reason. For scalars they drop out on dimensional grounds alone. For currents, the tensor structures shift the pole condition, and it is the analyticity of the double-trace OPE that removes them. They are of course still present in the OPE of \eqref{eq:GFVFisIdentity}, where they are generated by the images $m\neq0$ of the identity. We make this explicit in the next subsection. 

\subsubsection{Expanding into blocks and large spin limit}

To see the double traces explicitly, we expand a Polyakov block back into conformal blocks. For a seed operator $\mathcal O$, we make use of the fact that its block is homogeneous, 
\begin{align}
F^{\mu\nu}_{\mathcal O}(ax^\rho)=a^{-2\Delta_{\mathcal J}+\Delta_{\mathcal O}}F^{\mu\nu}_{\mathcal O}(x^\rho)
\end{align}
for $a>0$, and even under $x^\rho\to-x^\rho$ for even spin. Each image $m\neq0$ can therefore be written as 
\begin{align}
F^{\mu\nu}_{\mathcal O}(x^\rho+me^\rho)=|m|^{\Delta_{\mathcal O}-2\Delta_{\mathcal J}}F^{\mu\nu}_{\mathcal O}(e^\rho+x^\rho/m)\;,
\end{align}
with $e^\mu=\delta^{\mu0}$. Pairing the images at $m$ and $-m$ and Taylor expanding in $x^\rho$, we find
\begin{equation}\label{eq:PolyakovTensorTaylor}
    P_{\mathcal O}^{\mu\nu}(x^\rho)=F_{\mathcal O}^{\mu\nu}(x^\rho)+2\sum_{L=0}^{\infty}\frac{\zeta(2\Delta_{\mathcal J}-\Delta_{\mathcal O}+2L)}{(2L)!}\left.(x\cdot\partial_X)^{2L}F_{\mathcal O}^{\mu\nu}(X)\right|_{X=e^\rho}\;,\qquad|x|<1\;,
\end{equation}
where the derivatives act on the argument of the seed block. The odd orders cancel between $m$ and $-m$, and the sum over $m$ turns into the zeta functions. 

The first term in \eqref{eq:PolyakovTensorTaylor} is the block of the seed itself. The term of degree $2L$ is a polynomial tensor with the homogeneity of a block of dimension $\widetilde\Delta=2\Delta_{\mathcal J}+2L$. Decomposing it into symmetric-traceless representations gives even spins $0\leq J\leq2L+2$, i.e.\ precisely the double-twist families \eqref{eq:GFVFspec} with $\Delta_V\to\Delta_{\mathcal J}$, and with polynomial blocks. A Polyakov block is therefore the block of the seed plus a tower of double-twist blocks generated by its images, just as in the scalar case \cite{Barrat:2026jfg}:
\begin{equation}\label{eq:CurrentPolyakovOPE}
    P_{\mathcal O}^{\mu\nu}(x)=F_{\mathcal O}^{\mu\nu}(x)+\sum_{L=0}^{\infty}\sum_{\substack{J=0,2,\ldots,2L+2\\a}}\widehat a^{(\mathcal O)}_{L,J,a}\, F^{\mu\nu}_{2\Delta_{\mathcal J}+2L,J,a}(x)\;,
\end{equation}
where $a$ labels the independent structures at fixed dimension and spin. The hats emphasize that these coefficients are induced by a single Polyakov block. Since we are summing over each spin structure that appear inside an OPE block given in \eqref{eq:currentOPEblock}, we are denoting the combined thermal OPE coefficients induced by this expansion as
\begin{align}
    \widehat a^{(\mathcal O)}_{L,J,a}=\widehat b^{(\mathcal O)}_{L,J,a}\widehat f^{(\mathcal O)}_{L,J,a}\:.
\end{align}
These coefficients are found by matching the degree-$2L$ polynomial in \eqref{eq:PolyakovTensorTaylor} to the corresponding (conserved, if $\mathcal J$ is a current) double-twist blocks, which is a finite linear problem at each $L$, analogous to the scalar recursion of \cite{Barrat:2026jfg}. For the GFVF, the seed is the identity operator, and \eqref{eq:CurrentPolyakovOPE} is just the $s$-channel OPE of \eqref{eq:GFVFisIdentity}: the identity block plus the double traces of \eqref{eq:GFVFspec}, with OPE data fixed by $\zeta(2\Delta_V+2L)$. This also makes clear why the double traces cannot be counted again as separate Polyakov blocks. Their blocks are the polynomial pieces of \eqref{eq:PolyakovTensorTaylor}, which carry no discontinuity, and they are already contained in the Polyakov block of the identity.

\paragraph{Large spin.} For any theory, the same matching procedure gives access to the large-$J$ asymptotics of the thermal OPE coefficients at fixed double-twist level $n$\footnote{Here we refer to $n$ and $J$ counting as we label double-twist operators $[\phi\phi]_{n,J}$ or as in $[\mathcal{J}\mathcal{J}]_{n,J}$.}. One first retains the spatial
dependence, projects onto the conserved tensor structures, and
then expands the resulting gamma-function ratios and rational
functions of $J$ that are encoded inside $\widehat a^{(\mathcal O)}_{L,J,a}$ given in \eqref{eq:CurrentPolyakovOPE},
\begin{align}
G^{\mu\nu}(x)=\sum_\mathcal{O}b_\mathcal{O}P_{\mathcal O}^{\mu\nu}(x)=\sum_\mathcal{O}b_\mathcal{O}F_{\mathcal O}^{\mu\nu}(x)+\sum_\mathcal{O}b_\mathcal{O}\sum_{L=0}^{\infty}\sum_{\substack{J=0,2,\ldots,2L+2\\a}}\widehat a^{(\mathcal O)}_{L,J,a}\, F^{\mu\nu}_{2\Delta_{\mathcal J}+2L,J,a}(x)
\end{align}
In the first family $2L=J-2+2n$, while in the
second $2L=J+2n$. Hence the common image factor satisfies
$\zeta(2\Delta_{\mathcal J}-\Delta_{\mathcal O}+2L)=1+O(2^{-J})$ at fixed seed and fixed
$n$. The nearest images determine the expansion in inverse powers
of $J$, while more distant images give exponentially suppressed
corrections. As in the scalar analysis of
\cite{Barrat:2026jfg}, this separates the power corrections
controlled by light crossed-channel data from the image
corrections. For currents the powers and their coefficients also
depend on the tensor structure and its normalization; the scalar
recursion cannot be applied to each component with the angular
degree identified directly as the primary spin. Matching gives
the asymptotics of the induced coefficients. Interpreting them
as asymptotics of the physical thermal OPE additionally requires
control of anomalous dimensions, operator mixing, and the arcs.

A similar discussion on the large-$\Delta$ asymptotics will be carried out after we perform the zera spatial separation limit in the following section.


\subsubsection{Zero spatial separation and large $\Delta$ limit}

At finite $y$, finding the induced coefficients in \eqref{eq:CurrentPolyakovOPE} requires solving the linear matching problem at each level. At vanishing spatial separation this simplifies drastically, and the induced coefficients can be computed in closed form. The price to pay is that the spins are no longer resolved. With $y=0$ the two currents both lie on the thermal circle, $r=|\tau|$ and $\eta=1$, so the Gegenbauer polynomials in the blocks reduce to numbers. Operators with the same dimension but different spin can then no longer be distinguished, and the current-current correlator looks very much like a scalar thermal correlator.

For the vector and tensor channels some care is needed, since the structures in \eqref{eq:irrepGdecomp} are built from $n^\mu=y^\mu/|y|$, which is not defined at $y=0$. Regularity of the full correlator at non-coincident points implies $G^{0i}=O(y)$ and $G^{(ij)}=O(y^2)$, so for these two channels we look at the leading coefficients
\begin{equation}\label{eq:zeroYmixeddefinition}
    \widehat G^{0i}(\tau)\equiv\lim_{y\to0}\frac{G^{0i}(\tau,y)}{y}\;,\qquad
    \widehat G^{(ij)}(\tau)\equiv\lim_{y\to0}\frac{G^{(ij)}(\tau,y)}{y^2}\;.
\end{equation}
For an exchanged operator of dimension $\Delta$ and even spin $J$, the projected blocks at $\tau>0$ become pure powers,
\begin{equation}\label{eq:zeroYblocklimits}
    \begin{split}
        F_{\mathcal O}^{00}(\tau,0)
        &= B_J\left(f_1+f_2+2f_3+f_4\right)
        \tau^{\Delta-2\Delta_{\mathcal J}}\,,\\
        F_{\mathcal O}^{ii}(\tau,0)
        &= B_J\left((d-1)f_1-f_4\right)
        \tau^{\Delta-2\Delta_{\mathcal J}}\,,\\
        \lim_{y\to0}\frac{F_{\mathcal O}^{0i}(\tau,y)}{y}
        &= B_J\left[
            f_2+\frac{d-J}{d-1}f_3-\frac{J-2}{d-1}f_4
        \right]\tau^{\Delta-2\Delta_{\mathcal J}-1}\,,\\
        \lim_{y\to0}\frac{F_{\mathcal O}^{(ij)}(\tau,y)}{y^2}
        &= B_J\left[
            f_2-\frac{2(J-1)}{d-1}f_3
            +\frac{(J-2)(J-3)}{(d-1)(d+1)}f_4
        \right]\tau^{\Delta-2\Delta_{\mathcal J}-2}\,.
    \end{split}
\end{equation}
with
\begin{equation}\label{eq:zeroYspinweight}
    B_J\equiv\mathcal N_J\,C_J^{(\nu)}(1)=\frac{(2\nu)_J}{2^J(\nu)_J}\;.
\end{equation}
Here $f_i$ are the three-point function coefficients of the corresponding exchanged operator. For scalar exchange, $J=0$, one sets $f_3=f_4=0$ and $B_0=1$. Note that imposing conservation would reduce the number of unfixed three point functions above.

The thermal data then only enter through the spin-weighted combinations
\begin{equation}\label{eq:zeroYreducedcoefficients}
    a^{\mathcal R}_\Delta\equiv\sum_{\mathcal O:\,\Delta_{\mathcal O}=\Delta}\frac{b_{\mathcal O}}{c_{\mathcal O}}\,B_J\,f^{\mathcal R}_{\mathcal O}\;,
\end{equation}
where $f^{\mathcal R}_{\mathcal O}$ is the combination of three-point coefficients appearing in the corresponding line of \eqref{eq:zeroYblocklimits}, and the sum runs over all operators of dimension $\Delta$, including different spins and degeneracies. These are the same coefficients that enter the sum rules in Appendix~\ref{sec:sumrules}. The spin dependence has not disappeared, but is hidden in the weights.

The image sums of these pure powers are, for $0<\tau<1$,
\begin{equation}\label{eq:zeroYimages}
    \begin{split}
    \mathcal P^+_{2\Delta_{\mathcal J}-\Delta}(\tau)&\equiv\sum_{m\in\mathbb Z}|\tau+m|^{-2\Delta_{\mathcal J}+\Delta}=\zeta_{\text H}(2\Delta_{\mathcal J}-\Delta,\tau)+\zeta_{\text H}(2\Delta_{\mathcal J}-\Delta,1-\tau)\;,\\
    \mathcal P^-_{2\Delta_{\mathcal J}-\Delta}(\tau)&\equiv\sum_{m\in\mathbb Z}\mathrm{sgn}(\tau+m)\,|\tau+m|^{-2\Delta_{\mathcal J}+\Delta}=\zeta_{\text H}(2\Delta_{\mathcal J}-\Delta,\tau)-\zeta_{\text H}(2\Delta_{\mathcal J}-\Delta,1-\tau)\;,
    \end{split}
\end{equation}
understood by analytic continuation where the sums do not converge. $\mathcal P^{\pm}_{2\Delta_{\mathcal J}-\Delta}$ is just the $y\to0$ limit of the Epstein-Hurwitz function and its derivative: 
\begin{equation}
    \begin{split}
        \zeta_{\mathrm{EH}}\!\left(\Delta_{\mathcal J}-\Delta/2,\tau,0\right)&=\zeta_{\mathrm H}(2\Delta_{\mathcal J}-\Delta,\tau)+\zeta_{\mathrm H}(2\Delta_{\mathcal J}-\Delta,1-\tau)\\
        \frac{1}{\Delta-2\Delta_{\mathcal J}}\partial_\tau\zeta_{\mathrm{EH}}\left(\Delta_{\mathcal J}-\Delta/2,\tau,0\right)&=\zeta_{\mathrm H}(2\Delta_{\mathcal J}-\Delta+1,\tau)-\zeta_{\mathrm H}(2\Delta_{\mathcal J}-\Delta+1,1-\tau)\,.
    \end{split}
\end{equation}
At zero spatial displacement the thermal two-point function can be expanded in these reduced Polyakov blocks:
\begin{equation}\label{eq:zeroYPolyakov}
    \begin{split}
    G^{\mathcal R}(\tau,0)=&\sum_\Delta a^{\mathcal R}_\Delta\,\mathcal P^+_{2\Delta_{\mathcal J}-\Delta}(\tau)+G^{\mathcal R}_{\rm arc}(\tau,0)\;,\quad\mathcal R\in\{00,ii\}\;,\\
\widehat G^{0i}(\tau)
=& \lim_{y\to0}\frac{G^{0i}(\tau,y)}{y}
 = \sum_\Delta a_\Delta^{0i}\,
   \mathcal P^-_{2\Delta_{\mathcal J}-\Delta+1}(\tau)
   + \lim_{y\to0}\frac{G_{\rm arc}^{0i}(\tau,y)}{y},\\
\widehat G^{(ij)}(\tau)
=& \lim_{y\to0}\frac{G^{(ij)}(\tau,y)}{y^2}
 = \sum_\Delta a_\Delta^{(ij)}\,
   \mathcal P^+_{2\Delta_{\mathcal J}-\Delta+2}(\tau)
   + \lim_{y\to0}\frac{G_{\rm arc}^{(ij)}(\tau,y)}{y^2}.
    \end{split}
\end{equation}
Writing the exchanged operator explicitly in the coefficients
$A_{n,\mathcal O}^{\mathcal R}$ of
\eqref{eq:schematicExp-tchannel} and \eqref{eq:schematic-t-vector},
we obtain
\begin{align}
a_\Delta^{\mathcal R}
= \sum_{\mathcal O:\,\Delta_{\mathcal O}=\Delta}
  \frac{b_{\mathcal O}}{c_{\mathcal O}}
  \begin{cases}
    \displaystyle\sum_n A_{n,\mathcal O}^{\mathcal R},
      & \mathcal R=00,\,ii,\,0i,\\[4pt]
    \displaystyle-\sum_n n\,A_{n,\mathcal O}^{(ij)},
      & \mathcal R=(ij).
  \end{cases}
\end{align}
For these weighted OPE coefficients we can derive a large-$\Delta$ expansion in the following way.
\paragraph{Large $\Delta$ asymptotics.}
At zero spatial separation, operators of the same dimension contribute
through the spin-weighted coefficients $a_{\Delta_i}^{\mathcal R}$
defined in \eqref{eq:zeroYreducedcoefficients}. We use $\Delta_i$ for
the dimension of a fixed exchanged operator, with $\Delta_0=0$ for the
identity, and reserve $\Delta$ for the large dimension induced by its
thermal images.

For $0<\tau<1$, pairing the images at $m$ and $-m$ gives
\begin{align}
 \mathcal P_s^+(\tau)
 &= \tau^{-s}
  + 2\sum_{L=0}^{\infty}
    \frac{(s)_{2L}}{(2L)!}\,
    \zeta(s+2L)\,\tau^{2L},
 \label{eq:zetaexp}\\
 \mathcal P_q^-(\tau)
 &= \tau^{-q}
  - 2\sum_{L=0}^{\infty}
    \frac{(q)_{2L+1}}{(2L+1)!}\,
    \zeta(q+2L+1)\,\tau^{2L+1}.
 \label{eq:OddZeroYExpansion}
\end{align}
The singlet channels $\mathcal R\in\{00,ii\}$ use
$s=2\Delta_{\mathcal J}-\Delta_i$. The reduced mixed channel
$\widehat G^{0i}(\tau)=\lim_{y\to0}G^{0i}(\tau,y)/y$ uses
$q=2\Delta_{\mathcal J}-\Delta_i+1$. In this channel, each pair
with $m>0$ contributes $(m+\tau)^{-q}-(m-\tau)^{-q}$, which
accounts for the minus sign and the odd powers of $\tau$ in
\eqref{eq:OddZeroYExpansion}. Both expansions hold initially in
the domain of convergence and elsewhere by analytic continuation.

For either singlet channel, the power $\tau^{2L}$ in
\eqref{eq:zetaexp} corresponds to dimension
$\Delta=2\Delta_{\mathcal J}+2L$. Reading off its coefficient gives
the exact contribution induced by exchange at dimension $\Delta_i$,
\begin{equation}\label{eq:ExactInducedZeroYCoefficient}
 \widehat a_{\Delta}^{\mathcal R\,|\,\Delta_i}
 = 2a_{\Delta_i}^{\mathcal R}
   \frac{\Gamma(\Delta-\Delta_i)\,\zeta(\Delta-\Delta_i)}
        {\Gamma(2\Delta_{\mathcal J}-\Delta_i)\,
         \Gamma(\Delta-2\Delta_{\mathcal J}+1)},
 \qquad \mathcal R\in\{00,ii\}.
\end{equation}
Collecting the identity and the light exchanges and expanding the
gamma-function ratio at fixed $\Delta_i$ gives, along this lattice,
\begin{equation}\label{eq:contr}
\begin{aligned}
 \widehat a_{\Delta,\mathrm{light}}^{\mathcal R}
 \sim \frac{2\Delta^{2\Delta_{\mathcal J}-1}}
           {\Gamma(2\Delta_{\mathcal J})}
 \Bigg\{&
 a_0^{\mathcal R}
 \left[
  1+\frac{\Delta_{\mathcal J}(1-2\Delta_{\mathcal J})}{\Delta}
  +\frac{(\Delta_{\mathcal J}-1)\Delta_{\mathcal J}
         (2\Delta_{\mathcal J}-1)(6\Delta_{\mathcal J}-1)}
        {6\Delta^2}
  +O(\Delta^{-3})
 \right]
 \\[2pt]
 &+
 \frac{a_{\Delta_1}^{\mathcal R}\Gamma(2\Delta_{\mathcal J})}
      {\Gamma(2\Delta_{\mathcal J}-\Delta_1)}
 \frac{1}{\Delta^{\Delta_1}}
 \left[
  1+\frac{(\Delta_1-2\Delta_{\mathcal J}+1)
          (\Delta_1+2\Delta_{\mathcal J})}{2\Delta}
  +O(\Delta^{-2})
 \right]
 +\cdots \Bigg\}.
\end{aligned}
\end{equation}
Here $\Delta_1$ is the first nonzero exchange
dimensions retained in the channel, and the ellipsis denotes further
light exchanges. The identity coefficient $a_0^{\mathcal R}$ carries
the normalization of the current projection. An exchange of generic
dimension $\Delta_i$ enters at relative order $\Delta^{-\Delta_i}$,
with its first correction at order $\Delta^{-\Delta_i-1}$. These
powers come from the nearest image pair. For each fixed $\Delta_i$,
the more distant images enter through
$\zeta(\Delta-\Delta_i)-1=O(2^{-\Delta})$.

For the reduced mixed channel, the power
$\tau^{\Delta-2\Delta_{\mathcal J}-1}$ matches $\tau^{2L+1}$ in
\eqref{eq:OddZeroYExpansion} at
$\Delta=2\Delta_{\mathcal J}+2L+2$. The corresponding coefficient is
\begin{equation}\label{eq:MixedInducedCoefficient}
 \widehat a_{\Delta}^{0i\,|\,\Delta_i}
 = -2a_{\Delta_i}^{0i}
   \frac{\Gamma(\Delta-\Delta_i)\,\zeta(\Delta-\Delta_i)}
        {\Gamma(2\Delta_{\mathcal J}-\Delta_i+1)\,
         \Gamma(\Delta-2\Delta_{\mathcal J})}.
\end{equation}
For fixed generic $\Delta_i$, its leading large-$\Delta$ behaviour is
\[
 \widehat a_{\Delta}^{0i\,|\,\Delta_i}
 \sim -\frac{2a_{\Delta_i}^{0i}}
             {\Gamma(2\Delta_{\mathcal J}-\Delta_i+1)}
       \Delta^{2\Delta_{\mathcal J}-\Delta_i}.
\]

At exceptional integer arguments, one must continue the full product
of the Pochhammer symbol and the zeta function in \eqref{eq:zetaexp}
or \eqref{eq:OddZeroYExpansion} before taking the limit. A zero of
the Pochhammer symbol can cancel the pole of the zeta function and
leave a finite polynomial term. For example, at $s=-1$ this gives
$\mathcal P_{-1}^+(\tau)=\tau-\tau^2-1/6$ for $0<\tau<1$.

The hatted coefficients above describe the contributions induced by
individual periodic blocks and their light-exchange sum. At zero
spatial separation the physical thermal OPE resolves only the
spin-weighted data at each dimension. A Tauberian-like interpretation
of the full correlator therefore requires control of the remaining
exchanges and the arc contribution, together with an averaging
prescription. 

\subsection{Comments on arcs}
\label{subsec:arcs}

So far we have collected everything not captured by the thermal Polyakov blocks into $G^{\mathcal{R}}_{\rm arc}$. In this section we take a closer look at this term. It receives three different contributions: the arcs of the original contour, the error made by exchanging the OPE sum with the dispersion integral, and the error made by exchanging the OPE sum with the sum over images. We discuss them in turn and then illustrate them in the examples.
 
\subsubsection{Arc contributions before sum over images}
\label{subsubsec:arcContrpreGMI}
 
It is useful to start with a single image. Inserting the t-channel expansion \eqref{eq:tchannelexp} into \eqref{eq:DRcut} and exchanging the sum with the integral, we write
\begin{equation}
    G^{\mathcal{R}}(r,w) = \sum_{\mathcal O}\frac{b_{\mathcal O}}{c_{\mathcal O}}\,\int_0^r\frac{dw'}{2\pi i}\,K_\pm(w,w')\,\mathrm{Disc}\left[F^{\mathcal{R}}_{t,\mathcal O}(r,w')\right] + G^{\mathcal{R},1}_{\rm arc}(r,w) + G^{\mathcal{R},2}_{\rm arc}(r,w)\,.
\label{eq:singleFrame}
\end{equation}
Here, $G^{\mathcal{R},1}_{\rm arc}$ is the arc term of \eqref{eq:dispnoGMI} and $G^{\mathcal{R},2}_{\rm arc}$ makes up for the error introduced by exchanging the sum over operators $\mathcal{O}$ with the dispersive integral in \eqref{eq:dispnoGMI}.

\paragraph{Contour arcs}

The first contribution comes from the circles around $w'=0,\infty$ in Cauchy's formula, and is therefore controlled by the small- and large-$w$ behavior of the correlator, which are related by \eqref{eq:wtransf}. Having assumed the thermal correlator is polynomial bounded in this limit, $G^{R,1}_{\rm arc}$ is a polynomial of degree $J_\star$ in $\eta$, with $r$-dependent coefficients fixed by the expansion of the full correlator around $w=0$. Importantly, this arc contribution must be holomorphic away from $w=0,\infty$.

Note that $w'=0$ is not an isolated singularity but the endpoint of the cuts $(-r,0)$ and $(0,r)$. Terms in the small-$w$ expansion of the correlator that vanish at $w=0$ do not contribute to the residue. Terms whose coefficient is not single valued around $w=0$ do not contribute either, but they can make the cut integral \eqref{eq:DRcut} diverge at its endpoint, in which case \eqref{eq:dispnoGMI} needs a regulator. We will see an example of this in the free complex scalar.

\paragraph{Exchanging the OPE sum and the dispersion integral}

The t-channel expansion converges for $|1-z'|<1$ and $|1-\bar{z}'|<1$, i.e.\ for $w'\in(\frac{r}{2},\frac{2}{r})$. The cut $(0,r)$, on the other hand, contains the lightcone singularities of all images at $w'=r/|m|$. Inserting the OPE into \eqref{eq:DRcut} therefore cannot reproduce the full discontinuity, and $G^{R,2}_{\rm arc}$ is non-zero even in the simplest examples. This is the out-of-OPE contribution of \cite{Barrat:2025nvu}, which corrects the large-spin OPE coefficients by terms of order $2^{-J}$.

What matters is where the continuation of the discontinuity-carrying part of the OPE beyond its region of convergence is singular. If it is only singular at the lightcones of the thermal images, $G^{\mathcal{R},2}_{\rm arc}$ is just the contribution of these images. We call this image type. If instead the continuation has singularities elsewhere, at a radius set by the OPE data themselves, $\sum_{\mathcal O}P^{R,(0)}_{\mathcal O}$ develops spurious singularities at complex $w_*$. These are singularities of the correlator on a secondary sheet, exposed by continuing the OPE past its region of convergence. Their type is set by the growth of the coefficients: if the coefficient of $r_t^{\,n}$ grows as $R_*^{-n}n^{p-1}$, one finds a pole of order $p$, a logarithmic branch point for $p=0$, and an algebraic branch point otherwise. These singularities have to be canceled by the second arc contribution. We call this spurious type.

Holographic correlators are the prime example. At leading order in $1/N$ only the multi-stress tensors carry a discontinuity, and their coefficients grow geometrically~\cite{Fitzpatrick:2019zqz}. For external scalars the stress-tensor sector develops the bouncing singularity $G_T(\tau)\sim(\tau_c-\tau)^{-(2\Delta-d/2)}$~\cite{Fidkowski:2003nf,Festuccia:2005pi,Parisini:2023nbd,Ceplak:2024bja}, which in the full correlator is canceled by the double traces. These carry no discontinuity term by term, but do so collectively in the out-of-OPE region. This is also how spurious poles can appear in the $\tau$-plane dispersion relation of \cite{Barrat:2025nvu}, where the arcs must cancel these spurious poles \cite{Barrat:2025twb,Buric:2025anb,Buric:2025fye}\footnote{Recently it was shown that the existence of these bouncing singularities are also prohibited in the second sheet \cite{Komargodski:2026oob,Almheiri:2026cpv}, where the arc contributions cannot cure these spurious poles therefore the holographic models do not qualify as complete thermal equilibrium setups. Nevertheless we comment on how analytic bootstrap framework applies to them.}.

\subsubsection{Arc contributions after sum over images}
\label{subsubsec:arcContrpostGMI}

In the $m$-th image, \eqref{eq:singleFrame} holds with $(r,w)$ replaced by $(r_m,w_m)$. Summing over images with the factor $\frac12$ of \eqref{eq:PolyakovBlock} and exchanging the sum over images with the sum over operators, we find
\begin{equation}
    G^{\mathcal{R}}(r,w) = \sum_{\mathcal O}\frac{b_{\mathcal O}}{c_{\mathcal O}}\,P^{\mathcal{R}}_{\mathcal O}(r,w) + \frac{1}{2}\sum_{m\in\mathbb Z}G^{\mathcal{R},2}_{\rm arc,\,spurious}(r_m,w_m) + G^{\mathcal{R},3}_{\rm arc}(r,w)\,,
\label{eq:arcTotal}
\end{equation}
where $G^{\mathcal{R},3}_{\rm arc}$ makes up for the error introduced by this second exchange. Note that $G^{\mathcal{R},1}_{\rm arc}$ does not appear, and neither does all of $G^{\mathcal{R},2}_{\rm arc}$. In each image, these terms consist of the contributions of the other images, which are supplied by the dispersive integrals of the neighbouring images, so that summing them over images would double count. Only the part of $G^{\mathcal{R},2}_{\rm arc}$ that is spurious survives.
 
To see this, suppose $G^{\mathcal{R},2}_{\rm arc}$ is purely of image type and the image sums converge. The remainder $G^{\mathcal{R}}-\sum_{\mathcal O}\frac{b_{\mathcal O}}{c_{\mathcal O}}P^{\mathcal{R}}_{\mathcal O}$ then has no discontinuity, is periodic in $\tau$, and is polynomially bounded. A periodic entire function of $\tau$ with polynomial growth does not depend on $\tau$, so the remainder can at most be a function of $y$ only. By summing over images the contour arc is therefore absorbed into the thermal Polyakov blocks, as we see explicitly in the GFVF example below. The only part of it that could survive is a term without any discontinuity, i.e. one that is analytic at the lightcones of all images and is therefore not seen by any of the dispersive integrals. By the argument above, such a term is a function of $y$ only. 
 
Spurious singularities, on the other hand, are not absorbed. If a single frame has a spurious singularity at $w_*$, the sum over Polyakov blocks produces all its images, and the image-summed arc contribution has to cancel each of them, which gives the second term in \eqref{eq:arcTotal}.

\paragraph{Exchanging the OPE sum and the sum over images}

At large $m$, the $m$-th image of a block behaves as $m^{\Delta_{\mathcal O}-2\Delta_{\mathcal J}}$, so its image sum only converges for $\Delta_{\mathcal O}<2\Delta_J-1$. For all other operators the image sums are defined by analytic continuation, e.g. through \eqref{eq:EHZeta_AnalyticContinuation}. Each continued sum is unique, but exchanging the sum over operators with the continued sums over images can leave a finite term behind, which we call $G^{R,3}_{\rm arc}$. By the same argument as above, such a term has no discontinuity and is periodic, and is therefore independent of $\tau$, i.e. only depends on the spatial separation. The residual found in the scalar large-$N$ $O(N)$ model of \cite{Barrat:2026jfg},
\begin{equation}\label{eq:ONscalarArc}
    g_{\rm arc}(y) = 2\sum_{m=1}^{\infty}\frac{H_{2m}}{(m!)^2}\left(\frac{m_{\rm th}^2y^2}{4}\right)^{m}\,,
\end{equation}
with $H_{2m}$ the harmonic numbers, is of exactly this form. It depends only on $y$ and grows at large $y$, where it cancels the growth of the regularized Polyakov block expansion, so that the full correlator satisfies clustering. 

Putting everything together, the remainder in \eqref{eq:imageDR} is
\begin{equation}\label{eq:arcRemainder}
    G^\mathcal{R}_{\rm arc} = \frac{1}{2}\sum_{m\in\mathbb Z}G^{\mathcal{R},2}_{\rm arc,\,spurious} + G^{\mathcal{R},3}_{\rm arc}\,,
\end{equation}
while $G^{R,1}_{\rm arc}$ and the image-type part of $G^{R,2}_{\rm arc}$ are absorbed into the thermal Polyakov blocks. The three contributions are summarized in Table \ref{tab:arcs}.

\begin{table}[t]
\centering\small
\renewcommand{\arraystretch}{1.3}
\makebox[\textwidth][c]{%
\begin{tabular}{|l|L{3.6cm}|L{3.6cm}|l|}
\hline
 & When non-zero & What it contains & In $G^\mathcal{R}_{\rm arc}$ \\
\hline
$G^{\mathcal{R},1}_{\rm arc}$ & $J_\star\ge0$ & small/large $w$ behaviour & absorbed by image sum \\
$G^{\mathcal{R},2}_{\rm arc}$ (image) & always, in a single frame & other thermal images & absorbed by image sum \\
$G^{\mathcal{R},2}_{\rm arc}$ (spurious) & geometric growth of OPE data & singularities on secondary sheet & all images remain \\
$G^{\mathcal{R},3}_{\rm arc}$ & divergent image sums, $\Delta_{\mathcal O}\ge2\Delta_\mathcal{J}-1$ & $\tau$-independent terms & remains \\
\hline
\end{tabular}}
\caption{The three contributions to the remainder of the thermal Polyakov block expansion.}
\label{tab:arcs}
\end{table}

\subsubsection{Examples of arc contributions}

We now look at three examples where the correlator is known exactly, and at a holographic one where it is known at zero spatial momentum. The generalized free vector field was introduced in Section \ref{subsubsec:GFVF}, and the free complex scalar, the large-$N$ $O(N)$ model and the $R$-current of $\mathcal N=4$ SYM are discussed in more detail in Sections \ref{u1current}, \ref{ONexample} and \ref{subsec:rcurrent}.
 By \eqref{eq:wtransf} it is enough to consider $w\to0$, which we approach away from the real axis.

\paragraph{Generalized free vector field.}
The $m=0$ image in \eqref{eq:GFVFchannels} is a polynomial of degree 2 in $\eta$, while all other images decay as $O(w^{\Delta_V-1})$. Hence $J_\star=2$, and the contour arc is simply the $m=0$ image, i.e.\ the identity block. The $m=-1$ image is the t-channel identity block, which is what the single-image dispersive integral captures; through the (anti-)symmetry $w\to-w$ built into $K_\pm$, it also reproduces the $m=1$ image, whose lightcone singularity sits at $w=-r$. The remaining images, with $|m|\ge2$, have their lightcone singularities at $w=r/|m|$, outside the region of convergence of the t-channel expansion, and make up $G^{\mathcal{R},2}_{\rm arc}$.   Both $G^{\mathcal{R},1}_{\rm arc}$ and $G^{\mathcal{R},2}_{\rm arc}$ are absorbed by the image sum. Since only the identity contributes and its image sum converges, also $G^{\mathcal{R},3}_{\rm arc}=0$. Summing over images hence gives the full correlator \eqref{eq:GFVFisIdentity}.
 
\paragraph{Free complex scalar.}
The leading term is again the $m=0$ image, which grows as $w^{-2}$, so that $J_\star=2$. Since the current is a composite operator, the correlator also contains cross terms between the $m=0$ image of the propagator and the other images, which decay only as $O(w)$. In the current correlator they contribute at next-to-leading-order,
\begin{equation}\label{eq:freeSmallw}
    G^{00}(r,w) = -\frac{w^{2}+w^{-2}}{8\pi^4r^6} + \frac{i\,\mathrm{sgn}(\mathrm{Im}\,w)}{4\pi^3r^5}\,\frac{1}{w} + \frac{1}{6\pi^2r^4} - \frac{1}{4\pi^4r^6} + O(w)\,.
\end{equation}
The $w^{-1}$ term changes sign across the real axis and drops out of the contour arc, but it makes the cut integral diverge at $w'=0$. This divergence cancels against the arc at infinity, so that $G^{\mathcal{R},1}_{\rm arc}$ is the identity block plus a scheme-dependent constant. The image sum removes this ambiguity. All operators that carry a discontinuity have integer $\frac{\Delta_{\mathcal O}}{2}-\Delta_{\mathcal J}$, so their discontinuity is a pole at $w'=r$, well inside the region of convergence, and $G^{\mathcal{R},2}_{\rm arc}$ is only of image type. The image sums of the twist-two operators in \eqref{eq:free-R-polyakovdecomp} need to be defined by analytic continuation, but the agreement with the exact correlator in Section \ref{u1current}, explicitly shown in Appendix \ref{app:free-scalar-00}, indicates that $G^{\mathcal{R},3}_{\rm arc}=0$.

\paragraph{Large-$N$ $O(N)$ model.}
Here the thermal mass screens the images: away from the real axis, the cross terms are suppressed as $e^{-c\,m_{\rm th}\sqrt{r/|w|}}$, with $c$ depending on $\arg w$. The correlator is then given by the $m=0$ image alone and again $J_\star=2$,
\begin{equation}
    G^{00}(r,w) = \frac{e^{-2m_{\rm th}r}}{32\pi^2r^4}\left[2m_{\rm th}r-(2+m_{\rm th}r)\left(w^2+w^{-2}\right)\right] + O\left(e^{-c\,m_{\rm th}\sqrt{r/|w|}}\right)\,,
\end{equation}
and similarly for the other channels. Note that the $m=0$ image of the thermal propagator is not the vacuum propagator, so $G^{\mathcal{R},1}_{\rm arc}$ is not just the identity block. The operators $[\phi\phi]_{0,\ell}$ have half-integer $\frac{\Delta_\mathcal{O}-2\Delta_\mathcal{J}}{2}$ and carry a genuine discontinuity, but they resum into products of image propagators, so $G^{\mathcal{R},2}_{\rm arc}$ is again of image type. As for the free scalar, the image sums of the $[\phi\phi]_{0,\ell}$ with $\ell\ge2$ have to be defined by analytic continuation. Whether this leaves a non-zero $G^{\mathcal{R},3}_{\rm arc}$ can be decided by comparing \eqref{eq:ON-current-dispersive} with the exact correlator \eqref{eq:ON-exact-current}. Indeed in Section \ref{ONexample} we will see that the arc contributions vanish for $O(N)$ model in large-$N$.
\paragraph{R-current of $\mathcal{N}=4$ SYM.}
In this holographic example, the geometric growth of the multi-stress-tensor
OPE coefficients reduces the radius of convergence of the discontinuity-carrying
sector to the distance to the nearest bouncing singularity. As discussed above,
the analytic continuation of the partial operator sum beyond its region of
convergence develops spurious poles, which have to be canceled by
$G^{\mathcal{R},2}_{\rm arc,\,spurious}$ and its thermal images. Importantly,
at zero spatial momentum, these arc contributions can be computed explicitly.

In momentum space, the bouncing singularities are encoded in the poles of
the Borel transform of the large-frequency OPE expansion, which is directly
related to the real-time retarded correlator. The arc contribution can then
be reconstructed as a sum over the residues of the Borel poles crossed
when deforming the resummation contour. In Section~\ref{subsec:rcurrent},
we will compute this contribution exactly and show that, in our resummation
prescription, it is exponentially suppressed at large frequency, yet
accounts for the entire dissipative DC conductivity.

\paragraph{Other CFTs}
In the examples above the correlator is known, fully or at zero spatial momentum, and the contributions can be identified explicitly. 
For a general theory, where only partial OPE data are available, several things remain open. First, the contour arc requires the small $w$ behaviour of the correlator, and neither the s-channel nor the t-channel expansion converges at $w=0$. Without the full correlator we therefore know neither $J_\star$ nor $G^{\mathcal{R},1}_{\rm arc}$. In particular, the identity block alone grows as $w^{-2}$, but the full correlator can grow more slowly, since the sum over the remaining operators can cancel this growth. Second, whether $G^{\mathcal{R},2}_{\rm arc}$ is purely of image type depends on the growth of the OPE coefficients of the operators carrying a discontinuity at large $\Delta_{\mathcal O}$, which is not accessible from a finite number of operators. A truncated Polyakov block expansion cannot detect spurious singularities, and holography shows that they do appear in interacting theories. Third, whether the analytically continued image sums commute with the sum over operators, i.e.\ whether $G^{\mathcal{R},3}_{\rm arc}$ vanishes, can at present only be decided by comparing with the full correlator. 
For the $R$-current of Section~\ref{subsec:rcurrent}, the spurious contribution is known at zero spatial momentum, as described above, while the contour arc and $G^{\mathcal{R},3}_{\rm arc}$ are not: the large-frequency behaviour of the correlator is a statement about short distances, $r\to0$, and does not fix its behaviour at $w\to0$.

What we do know is the form of what can survive. The remainder consists of the images of spurious singularities, and of terms with no discontinuity, which are functions of $y$ only. The latter need not vanish, since they have to cancel any growth of the Polyakov block expansion at large $y$. Looking ahead to momentum space, a $\tau$-independent term only contributes to the Matsubara zero mode $\omega_n=0$. It therefore does not affect the Kubo formula of Section \ref{sec:Kubo}, which uses $\omega_n\neq0$ before continuing to real frequency.

\section{Thermal Polyakov blocks in momentum space}
\label{sec:momentum}
In this section, we will compute the Fourier transform of thermal Polyakov blocks for different contribution of the dispersion relation. We start by deriving the thermal Polyakov blocks for the Euclidean correlator in momentum space. By using the direct connection between the Euclidean correlator and the retarded correlator we obtain the corresponding thermal Polyakov blocks for the retarded correlator and the decomposition of the momentum-space correlator. These results apply to $d>2$ however $d=2$ case can be similarly derived by excahnging the Gegenbauer polynomials to Chebychev polynomials.

\subsection{Fourier transform}
In order to perform the Fourier transform of the thermal Polyakov blocks, in the following, we consider the Fourier transform of the sum over thermal images of a generic function $f(\tau,x)$:
\begin{equation}
    \mathcal{F} \Bigg[\sum_{m=-\infty}^{\infty}f(\tau+m \beta, x)\Bigg] (\omega_n,k)
    =
    \int_0^{\beta} \mathrm{d}\tau \int \mathrm{d}^{d-1}x \,
    e^{i (\tau\omega_n + k \cdot x)} \sum_{m=-\infty}^{\infty}f(\tau+m \beta, x)\,, \label{eq:fouriertransform}
\end{equation}
where we introduced the Matsubara frequencies $\omega_n=\frac{2 \pi n}{\beta}$. By swapping the integration with the sum, we can make use of Poisson resummation to obtain:
\begin{equation}
    \sum_{m=-\infty}^\infty
    \int_0^{\beta} \mathrm{d}\tau\int \mathrm{d}^{d-1}x\,
    e^{i (\tau\omega_n+k \cdot x)}\,
    f(\tau+m\beta,x)
    =
    \int_{-\infty}^\infty \mathrm{d}\tau \int \mathrm{d}^{d-1}x\,
    e^{i (\tau\omega_n+k \cdot x)}\,
    f(\tau,x) \ .
\end{equation}
Therefore to get the thermal Fourier transform of the Polyakov blocks, which are a sum over the images of the thermal OPE blocks \eqref{eq:Polyakovimages}, we just need to take the flat space Fourier transform of the $m=0$ block, given in \eqref{eq:Polyakovimages}. In the following, we use this result to perform the Fourier transform of the thermal Polyakov blocks. 

As one can see from the OPE expansion of the current-current correlator for different representations give in \eqref{eq:irrepDecomp}, and corresponding thermal Polyakov decompositions, the momentum space thermal Polyakov blocks will include various combinations of $r^{\Delta-2\Delta_\mathcal{J}}$ and $\eta^\#$ and Gegenbauer polynomials with shifted indices such as $C_{J-\#}^{(\nu+\#)}$. Furthermore, using the expansion given in \eqref{eq:schematicExp-tchannel} where we used the exact expansion of the Gegenbauer polynomials given in \eqref{eq:expGegenbauer} and the corresponding coefficients $A^\mathcal{R}_n$ coefficients which are explicitly defined in Appendix \ref{app:OPEforallRep}, we can express the entire thermal Polyakov blocks as a sum over images over the radial and angular monomials given as  $r^{\Delta-2\Delta_\mathcal{J}}$ and $\eta^\#$. 

Therefore, using Poisson resummation, we can express the
momentum-space thermal Polyakov blocks in terms of the Fourier
transforms of the individual monomials appearing in the thermal OPE
blocks. In the $s$-channel, the expansion corresponding to
\eqref{eq:schematicExp-tchannel} transformed back to s-channel as $1-\tau\to\tau$. Therefore the coefficients $A_\ell^{\mathcal R}$ are the same as those
appearing in the $t$-channel expansion
\eqref{eq:schematicExp-tchannel}.

We define the momentum-space kernel for each monomial by
\begin{equation}\label{eq:mom-K-def}
    \mathcal K_{\ell}
    \left(\frac{\Delta_{\mathcal O}}{2}-\Delta_{\mathcal J};\omega_n,\mathbf k\right)
    \equiv
    \int_{\mathbb R^d}d^d x\,
    e^{ip\cdot x}\,
    \tau^{2\ell}r^{\Delta_{\mathcal O}-2\Delta_{\mathcal J}-2\ell},
\end{equation}
where $p=(\omega_n,\mathbf k)$. Its explicit form is
\begin{align}
    \mathcal K_{\ell}
    \left(\frac{\Delta_{\mathcal O}}{2}-\Delta_{\mathcal J};\omega_n,\mathbf k\right)
    ={}&
    \frac{
        2^{d+\Delta_{\mathcal O}-2\Delta_{\mathcal J}-2\ell}
        \pi^{d/2}(2\ell)!
    }{
        \Gamma\!\left(\ell-\frac{\Delta_{\mathcal O}}{2}+\Delta_{\mathcal J}\right)
    }
    \sum_{j=0}^{\ell}
    \frac{
        (-1)^{\ell+j}2^{2\ell-2j}
        \Gamma\!\left(
            \frac d2+\frac{\Delta_{\mathcal O}}{2}-\Delta_{\mathcal J}+\ell-j
        \right)
    }{
        j!(2\ell-2j)!
    }
    \nonumber\\
    &\hspace{25mm}\times
    \frac{
        \omega_n^{2\ell-2j}
    }{
        (\omega_n^2+\mathbf k^2)^{
            \frac d2+\frac{\Delta_{\mathcal O}}{2}-\Delta_{\mathcal J}+\ell-j
        }
    }.
    \label{eq:K-explicit}
\end{align}
To derive \eqref{eq:K-explicit}, we use the radial Fourier transform
\begin{align}\label{eq:radialFT}
    \int_{\mathbb R^d}d^d x\,
    e^{ip\cdot x}\,
    r^{\Delta_{\mathcal O}-2\Delta_{\mathcal J}-2\ell}
    &=
    2^{d+\Delta_{\mathcal O}-2\Delta_{\mathcal J}-2\ell}\pi^{d/2}
    \frac{
        \Gamma\!\left(
            \frac d2+\frac{\Delta_{\mathcal O}}{2}-\Delta_{\mathcal J}-\ell
        \right)
    }{
        \Gamma\!\left(\ell-\frac{\Delta_{\mathcal O}}{2}+\Delta_{\mathcal J}\right)
    }
    (\omega_n^2+\mathbf k^2)^{
        -\frac d2-\frac{\Delta_{\mathcal O}}{2}+\Delta_{\mathcal J}+\ell
    }.
\end{align}
With the Fourier convention in \eqref{eq:mom-K-def}, multiplication
by $\tau^{2\ell}$ corresponds to
$i^{2\ell}\partial_{\omega_n}^{2\ell}$. Hence evaluating the derivatives gives \eqref{eq:K-explicit}.

For non-integer $\frac{\Delta_{\mathcal O}}{2}-\Delta_{\mathcal J}$, the momentum-space thermal
Polyakov block for the scalar representations is therefore
\begin{equation}\label{eq:Polyakov-block-mom}
    \widetilde P_{\mathcal O}^{\mathcal R}
    (\omega_n,\mathbf k)
    =
    \sum_{\ell=0}^{J/2+1}
    A_\ell^{\mathcal R}\,
    \mathcal K_{\ell}
    \left(\frac{\Delta_{\mathcal O}}{2}-\Delta_{\mathcal J};\omega_n,\mathbf k\right),
    \qquad
    \mathcal R\in\{00,ii\}.
\end{equation}
For $\frac{\Delta_{\mathcal O}}{2}-\Delta_{\mathcal J}\in\mathbb Z_{\geq0}$, the monomials with
$\ell\leq\frac{\Delta_{\mathcal O}}{2}-\Delta_{\mathcal J}$ are polynomials in the position
coordinates. Their Fourier transforms are supported at zero full
momentum. Thus, at $\omega_n^2+\mathbf k^2\neq0$, the dispersive
block can be written as
\begin{equation}\label{eq:Polyakov-block-mom-integer}
    \widetilde P_{\mathcal O}^{\mathcal R}
    (\omega_n,\mathbf k)
    =
    \sum_{\substack{0\leq\ell\leq J/2+1\\
                    \ell>\frac{\Delta_{\mathcal O}}{2}-\Delta_{\mathcal J}}}
    A_\ell^{\mathcal R}\,
    \mathcal K_{\ell}
    \left(\frac{\Delta_{\mathcal O}}{2}-\Delta_{\mathcal J};\omega_n,\mathbf k\right),
    \qquad
    \frac{\Delta_{\mathcal O}}{2}-\Delta_{\mathcal J}\in\mathbb Z_{\geq0}.
\end{equation}
This is consistent with the fact that the gamma factor $1/\Gamma\!\left(\ell-\frac{\Delta_{\mathcal O}}{2}+\Delta_{\mathcal J}\right)$ in \eqref{eq:radialFT} would kill all the terms outside $\ell>\frac{\Delta_{\mathcal O}}{2}-\Delta_{\mathcal J}$ regime.

The $(ij)$ component requires additional care in momentum space.
Unlike the $00$ and $ii$ components, its scalar coefficient
$G^{(ij)}(\tau,y)$ multiplies a tensor structure that depends
explicitly on the direction of the flat-space coordinate $\mathbf y$.
Consequently, we must Fourier transform the complete tensor structure,
rather than the scalar coefficient alone.

The position-space spatial correlator is
\begin{equation}
    G^{ij}(\tau,\mathbf y)
    =
    \frac{\delta^{ij}}{d-1}\,G^{ii}(\tau,y)
    +
    \left(
        \frac{y^iy^j}{y^2}
        -\frac{\delta^{ij}}{d-1}
    \right)G^{(ij)}(\tau,y).
\end{equation}
For nonzero spatial momentum, we similarly decompose the
momentum-space correlator as
\begin{equation}
    \widetilde G^{ij}(\omega_n,\mathbf k)
    =
    \frac{\delta^{ij}}{d-1}\,
    \widetilde G^{ii}(\omega_n,k)
    +
    \left(
        \frac{k^ik^j}{k^2}
        -\frac{\delta^{ij}}{d-1}
    \right)
    \widetilde G_{\mathrm ten}(\omega_n,k),
    \label{eq:momentum-spatial-decomp}
\end{equation}
where $\widetilde G_{\mathrm ten}$ is the momentum-space traceless
coefficient. In general, it is not given by the Fourier transform of
$G^{(ij)}$ alone. We will demonstrate how to obtain this decomposition in momentum space below. 

To express the tensor transform in terms of the blocks $\mathcal K_\ell$ defined in \eqref{eq:mom-K-def}, we use the fact
that the $(ij)$ thermal OPE block contains an overall factor of
$y^2/r^2$. Its monomial expansion
\eqref{eq:schematicExp-tchannel} can therefore be rewritten as
\begin{equation}\label{eq:ij-block-y2}
    F_{\mathcal O}^{(ij)}(\tau,y)
    =
    y^2
    \sum_{\ell=0}^{J/2}
    B_\ell^{(ij)}\,
    \tau^{2\ell}
    r^{\Delta_{\mathcal O}-2\Delta_{\mathcal J}-2\ell-2},
\end{equation}
where
\begin{equation}\label{eq:Bij-def}
    B_\ell^{(ij)}
    \equiv
    \sum_{n=0}^{\ell}A_n^{(ij)},
    \qquad
    0\leq\ell\leq\frac J2.
\end{equation}
Equivalently, the coefficients obey
$A_\ell^{(ij)}=B_\ell^{(ij)}-B_{\ell-1}^{(ij)}$,
with $B_{-1}^{(ij)}=0$ and
$A_{J/2+1}^{(ij)}=-B_{J/2}^{(ij)}$. We first define the Fourier transform
\begin{align}
    H_{\mathcal O}^{(ij)}(\omega_n,\mathbf k)
    &\equiv
    \int_{\mathbb R^d}d^d x\,
    e^{ip\cdot x}\,
    \frac{F_{\mathcal O}^{(ij)}(\tau,y)}{y^2}
    \nonumber\\
    &=
    \sum_{\ell=0}^{J/2}
    B_\ell^{(ij)}\,
    \mathcal K_\ell
    \left(\frac{\Delta_{\mathcal O}}{2}-\Delta_{\mathcal J}-1;
    \omega_n,\mathbf k\right).
    \label{eq:ij-H-kernel}
\end{align}
Multiplication by $y^iy^j$ corresponds to
$-\partial_{k_i}\partial_{k_j}$ in momentum space. The Fourier
transform of the complete traceless contribution to the block is
therefore
\begin{align}
    &\int_{\mathbb R^d}d^d x\,
    e^{ip\cdot x}
    \left(
        \frac{y^iy^j}{y^2}
        -\frac{\delta^{ij}}{d-1}
    \right)
    F_{\mathcal O}^{(ij)}(\tau,y)
    \nonumber\\
    &\qquad=
    -\left(
        \partial_{k_i}\partial_{k_j}
        -\frac{\delta^{ij}}{d-1}
        \nabla_{\mathbf k}^{\,2}
    \right)
    H_{\mathcal O}^{(ij)}(\omega_n,\mathbf k).
    \label{eq:ij-full-tensor-transform}
\end{align}
Since $H_{\mathcal O}^{(ij)}$ depends on $\mathbf k$ only through
$k=|\mathbf k|$, we can write
\begin{equation}
    -\left(
        \partial_{k_i}\partial_{k_j}
        -\frac{\delta^{ij}}{d-1}
        \nabla_{\mathbf k}^{\,2}
    \right)
    H_{\mathcal O}^{(ij)}
    =
    \left(
        \frac{k^ik^j}{k^2}
        -\frac{\delta^{ij}}{d-1}
    \right)
    \widetilde P_{\mathcal O}^{(ij)}(\omega_n,k),
\end{equation}
with
\begin{align}\label{eq:ij-momentum-block}
    \widetilde P_{\mathcal O}^{(ij)}(\omega_n,k)
    &=
    -\left(
        \partial_k^2-\frac1k\partial_k
    \right)
    H_{\mathcal O}^{(ij)}(\omega_n,k)
    \nonumber\\
    &=
    -\sum_{\ell=0}^{J/2}
    B_\ell^{(ij)}
    \left(
        \partial_k^2-\frac1k\partial_k
    \right)
    \mathcal K_\ell
    \left(\frac{\Delta_{\mathcal O}}{2}-\Delta_{\mathcal J}-1;\omega_n,k\right).
\end{align}
Thus, the momentum-space traceless block is expressed in terms of
the same kernels as the scalar channels, evaluated at
$\frac{\Delta_{\mathcal O}}{2}-\Delta_{\mathcal J}-1$ and acted on by spatial-momentum
derivatives. The spatial-trace contribution requires no such modification:
its tensor structure $\delta^{ij}/(d-1)$ is independent of
$\mathbf y$ and can be taken outside the Fourier integral. At
$k=0$, the traceless tensor contribution vanishes when the angular
integral and the zero-momentum limit are well defined.


Using the momentum-space thermal Polyakov blocks defined above, the
dispersive part of the current-current correlator can be written as
\begin{align}
    \widetilde G_{\mathrm{dr}}^{\mathcal R}
    (\omega_n,\mathbf k)
    =
    \sum_{\mathcal O\in\mathcal J\times\mathcal J}
    \frac{
        b_{\mathcal O}
    }{
        c_{\mathcal O}\beta^{\Delta_{\mathcal O}}
    }\,
    \widetilde P_{\mathcal O}^{\mathcal R}
    (\omega_n,\mathbf k),
    \qquad
    \mathcal R\in\{00,ii,(ij)\}.
    \label{eq:mom-polyakov-block-decomp}
\end{align} Here the sum over the operators $\mathcal{O}$ is only over the operators contributing to dispersion relation as we discussed in Section \ref{subsec:evalope}.
The sum includes scalar exchanged operators, whose coefficients
$A_\ell^{\mathcal R}$ are given separately for $J=0$.

To transform the Euclidean correlator into the retarded correlator, we first fix the continuation conventions\footnote{We use the response convention
in which $G_R^{ij}(\omega,\mathbf0)=i\omega\sigma\delta^{ij}+\cdots$
and $G_R^{00}(0,\mathbf k\to0)=\chi$.}.  When we Wick rotate from the Euclidean signature to the Minkowski, the current field acquires a factor,
\begin{align}
    J_E^\tau=-iJ_M^0\;,\qquad J_E^i=J_M^i\;,
\end{align}
therefore the correlators obey the following relations \cite{Bellac:2011kqa,Meyer:2011gj,Kapusta:2023ftft} for 
$\omega_n>0$,
\begin{equation}\label{eq:current-Wick-inversion}
	G_E^{00}(\omega_n,\mathbf k)
	=-G_R^{00}(i\omega_n,\mathbf k),\qquad
	G_E^{ij}(\omega_n,\mathbf k)
	=G_R^{ij}(i\omega_n,\mathbf k),\qquad
	G_E^{0 i}(\omega_n,\mathbf k)
	=-iG_R^{0i}(i\omega_n,\mathbf k).
\end{equation}
The negative-frequency Euclidean values are obtained from the advanced
function and the corresponding reality and reflection properties.
In particular, $G_E^{00}$ and $G_E^{ii}$ are even in $\omega_E$.
The same retarded function must not be evaluated across both half-planes
without accounting for its singularities. An alternative overall
retarded-sign convention changes all the response signs together, but
does not change the Euclidean inversion below. Contact terms must be
fixed consistently with the Ward identities.

After the wick rotation, we analytically continue $\omega + i 0=i\omega_n$ to obtain the retarded correlator defined in the complex $\omega$-plane.
We suppress the prescription $+ i 0$ in the following for compactness.
The remarkably simple relation between the Euclidean and retarded correlators allows us to directly adapt the momentum-space decomposition obtained in the previous section to the retarded correlator, 
\begin{equation}
    G^\mathcal{R}_R(\omega,k)=(-i)^{\sigma_\mathcal{R}}\widetilde G_{\mathrm{dr}}^{\mathcal R}(-i\omega,\mathbf k)+(-i)^{\sigma_\mathcal{R}}\widetilde{G}^\mathcal{R}_\text{arcs}(-i\omega,k) \,,
    \label{eq:retarded-momentum}
\end{equation}
where $\widetilde{G}^\mathcal{R}_{\text{arcs}}(\omega_n,k) = \mathcal F \left[G^\mathcal{R}_{\text{arcs}} \right] (\omega_n,k)$ is the Fourier transform of the function $G^\mathcal{R}_{\text{arc}}$ 
as given in \eqref{eq:arcRemainder} and $\sigma_\mathcal{R}$
takes into account the additional factors of $i$ in \eqref{eq:current-Wick-inversion}.
As an example, the density-density thermal correlator for $\mathcal{R}=00$ takes the following form,
\begin{equation}\label{eq:retarded-momentum-00}
\begin{aligned}
 G_R^{00}(\omega,k)
 ={}&
 -\sum_{\mathcal O}
  \frac{b_{\mathcal O}}{c_{\mathcal O}\beta^{\Delta_{\mathcal O}}}
  \sum_{\ell=0}^{J_{\mathcal O}/2+1}
  A_{\ell,\mathcal O}^{00}\,
  \frac{2^{d+\Delta_{\mathcal O}-2\Delta_{\mathcal J}-2\ell}
        \pi^{d/2}(2\ell)!}
       {\Gamma\!\left(\ell+\Delta_{\mathcal J}
                      -\tfrac{\Delta_{\mathcal O}}{2}\right)}
 \\
 &\quad\times
  \sum_{j=0}^{\ell}
  \frac{2^{2\ell-2j}\,
        \Gamma\!\left(\tfrac{d+\Delta_{\mathcal O}}{2}
                      -\Delta_{\mathcal J}+\ell-j\right)}
       {j!\,(2\ell-2j)!}
  \frac{\omega^{2\ell-2j}}
       {\bigl[k^2-\omega^2\bigr]^{
         \frac{d+\Delta_{\mathcal O}}{2}-\Delta_{\mathcal J}+\ell-j}}
  \\
 &\quad-\widetilde G_{\rm arcs}^{00}\!\left(-i\omega,k\right)\;,
\end{aligned}
\end{equation}
such that the first sum is over operators $\mathcal{O}$ that contributes to the dispersion relation.
At fixed real $k$, each retarded thermal Polyakov block is analytic
for $\operatorname{Im}\omega>0$, since $k^2-\omega^2$ avoids the cut
$(-\infty,0]$. Causality requires the sum weighted by the thermal OPE
coefficients, together with any arc contribution, to preserve this
analyticity. For a Borel-resummed expansion, a sufficient condition
on the dispersive sum is that its Borel transform $\mathcal B(\xi)$
continue along the positive real axis and satisfy
\begin{align}
    \int_0^\infty e^{-\epsilon \xi}\,|\mathcal B(\xi)|\,d\xi
    &< \infty
    \qquad \text{for every } \epsilon>0\,.
    \label{eq:borel-analyticity}
\end{align}
Its retarded Laplace integral then converges locally uniformly in the
upper half-plane and is analytic there. This allows both a Drude pole which we will define in the following section,
at the origin and quasinormal poles in the lower half-plane, as in
Sections~\ref{ONexample} and~\ref{subsec:rcurrent}.
\subsection{Taking the $k=0$ limit}
\label{subsec:kzero-momentum}

To simplify the decomposition above, we set the spatial momentum to
zero. At nonzero Matsubara frequency, the kernel
\eqref{eq:K-explicit} takes the form
\begin{equation}
    \mathcal K_{\ell}\!
    \left(\frac{\Delta_{\mathcal O}}{2}-\Delta_{\mathcal J};
    \omega_n,\mathbf 0\right)
    =
    K_{\ell}\!
    \left(\frac{\Delta_{\mathcal O}}{2}-\Delta_{\mathcal J}\right)
    |\omega_n|^{2\Delta_{\mathcal J}-d-\Delta_{\mathcal O}},
\end{equation}
where
\begin{equation}\label{eq:kzero-kernel}
    K_{\ell}\!
    \left(\frac{\Delta_{\mathcal O}}{2}-\Delta_{\mathcal J}\right)
    =
    \frac{
        (-1)^\ell\,2\pi^{(d+1)/2}
        \Gamma(d+\Delta_{\mathcal O}-2\Delta_{\mathcal J})
    }{
        \Gamma\!\left(
            \frac{d+1+\Delta_{\mathcal O}}{2}
            -\Delta_{\mathcal J}-\ell
        \right)
        \Gamma\!\left(
            \ell+\Delta_{\mathcal J}-\frac{\Delta_{\mathcal O}}{2}
        \right)
    }.
\end{equation}
To combine the two cases in \eqref{eq:Polyakov-block-mom} and
\eqref{eq:Polyakov-block-mom-integer}, we define the set of
contributing monomials as
\begin{equation}\label{eq:monomials}
    \mathcal I_J^{\mathrm{dr}}\!
    \left(\frac{\Delta_{\mathcal O}}{2}-\Delta_{\mathcal J}\right)
    =
    \begin{cases}
        \left\{\ell\in\mathbb Z:
        0\leq\ell\leq J/2+1\right\},
        & \dfrac{\Delta_{\mathcal O}}{2}-\Delta_{\mathcal J}
          \notin\mathbb Z_{\geq0},
        \\[6pt]
        \left\{\ell\in\mathbb Z:
        \dfrac{\Delta_{\mathcal O}}{2}-\Delta_{\mathcal J}
        <\ell\leq J/2+1\right\},
        & \dfrac{\Delta_{\mathcal O}}{2}-\Delta_{\mathcal J}
          \in\mathbb Z_{\geq0}.
    \end{cases}
\end{equation}
We then introduce first the momentum-space OPE coefficients
\begin{equation}\label{eq:kzero-ope-coef}
    a_{\mathcal O}^{\mathcal R}
    \equiv
    \frac{b_{\mathcal O}}
    {c_{\mathcal O}\beta^{\Delta_{\mathcal O}}}
    \sum_{\ell\in\mathcal I_J^{\mathrm{dr}}
        (\Delta_{\mathcal O}/2-\Delta_{\mathcal J})}
    A_\ell^{\mathcal R}\,
    K_{\ell}\!
    \left(\frac{\Delta_{\mathcal O}}{2}-\Delta_{\mathcal J}\right)\;,
\end{equation}
then the weighted sum over these OPE coefficients
\begin{equation}
    \widetilde a_{\Delta}^{\mathcal R}
    \equiv
    \sum_{\substack{\mathcal O\in\mathcal J\times\mathcal J\\
                    \Delta_{\mathcal O}=\Delta}}
    a_{\mathcal O}^{\mathcal R}.
    \label{eq:momOPEcoef}
\end{equation}
The zero-momentum dispersive correlator is therefore given in terms of the weighted momentum space OPE coefficients in the following way
\begin{equation}
\label{eq:polyakovzeromomentumEuclidean}
    \widetilde G_{\mathrm{dr}}^{\mathcal R}(\omega_n,\mathbf 0)
    =
    \sum_{\Delta}
    \widetilde a_{\Delta}^{\mathcal R}
    |\omega_n|^{d-2-\Delta},
\end{equation}
such that we also used $\Delta_{\mathcal J}=d-1$.
The operator sum includes scalar exchanges, $J=0$, for which
$f_3=f_4=0$ and $\ell\in\{0,1\}$ before the dispersive restriction
is imposed.

To obtain the retarded correlator, we analytically continue from
positive Matsubara frequencies,
\begin{equation}
    \omega_n\longrightarrow-i\omega.
\end{equation}
Here and below the real-frequency value is understood as the
boundary value from the upper half-plane. With the channel-dependent
Wick-rotation factors in \eqref{eq:current-Wick-inversion}
understood, the dispersive contribution becomes
\begin{align}
    G_R^{\mathcal R}(\omega,\mathbf 0)
    -G_{R,\mathrm{arcs}}^{\mathcal R}(\omega,\mathbf 0)
    &=
    \sum_{\Delta}
    \widetilde a_{\Delta}^{\mathcal R}
    (-i\omega)^{2\Delta_{\mathcal J}-d-\Delta}
    \nonumber\\
    &=
    \sum_{\Delta}
    \widetilde a_{\Delta}^{\mathcal R}
    (-i\omega)^{d-2-\Delta}.
    \label{eq:polyakovzeromomentum}
\end{align}
At exceptional parameter values where the Fourier transform requires
subtractions, these expressions are understood by analytic
continuation, and the finite terms can include logarithms and contact
terms. The frequency dependence at $k=0$ agrees with the dimensional
analysis of the asymptotic OPE
\cite{Manenti:2019wxs,Dodelson:2023vrw,Jia:2025jbi,Arnaudo:2026axe}.
The coefficient $\widetilde a_{\Delta}^{\mathcal R}$ collects the
weighted contributions of all operators of dimension $\Delta$,
including different spins and degeneracies.

At nonzero Matsubara frequency, regularity of each block justifies
setting $k=0$ in its kernel. Interchanging $k\to0$ with the infinite
operator sum additionally requires convergence uniform near $k=0$
or an appropriate resummation prescription. When the OPE is
asymptotic, \eqref{eq:polyakovzeromomentumEuclidean} gives a
large-frequency expansion. Taking the subsequent $\omega\to0$ limit
requires control of the resummed correlator and the arc contribution.
We discuss this limit in the following section and illustrate the
role of the arc in the $R$-current example of
Section~\ref{subsec:rcurrent}.

\paragraph{Ward identity checks.}
Current conservation at zero spatial momentum requires
\begin{align}
\omega_n^2\widetilde G^{00}(\omega_n,\mathbf 0)=0\;,
\end{align}
up to contact
terms. For each conserved thermal Polyakov block contributing to the
dispersion relation, this requires
\begin{equation}
    \sum_{\ell\in\mathcal I_J^{\mathrm{dr}}
        (\Delta_{\mathcal O}/2-\Delta_{\mathcal J})}
    A_{\ell,\mathcal O}^{00}\,
    K_{\ell}\!
    \left(\frac{\Delta_{\mathcal O}}{2}-\Delta_{\mathcal J}\right)
    =0.
\end{equation}
Consequently, $a_{\mathcal O}^{00}=0$ for each such block and
$\widetilde a_{\Delta}^{00}=0$ at each dimension, modulo contact
terms. For generic parameters we checked this cancellation by
eliminating $f_1$ and $f_3$ using the conservation relations
\eqref{eq:spin2relations}.

\section{Momentum inversion formula}
\label{sec:inversion}

In this section, we use momentum-space thermal Polyakov blocks to derive
inversion formulas for conserved current correlators. We treat $k=0$
and $k\neq0$ separately and relate transport coefficients to the
thermal OPE coefficients in momentum space. Our derivation extends the
approach of \cite{Barrat:2026jfg} for scalar thermal correlators and
can be viewed as the momentum-space analogue of the Euclidean inversion
formula for thermal two-point functions developed in
\cite{Iliesiu:2018fao}.

For scalar correlators, the key observation is that, after a change of
variables, the momentum-space blocks factorize into radial and angular
parts. As in position space, one can then invert each part separately.
The radial inversion uses a Mellin--Barnes transform, while the
angular inversion uses the orthogonality of Gegenbauer polynomials.
For conserved currents, the position-space OPE
\eqref{eq:currentOPEblock} and the momentum-space Polyakov-block
decomposition \eqref{eq:mom-polyakov-block-decomp} exhibit the same
factorization. As in other spinning correlators, the tensor structures
give rise to a more involved angular dependence. We carry out the
inversion for $d\geq3$. In $d=2$, the Gegenbauer polynomials of
positive degree vanish, and their limit must be taken together with
the OPE coefficients. The resulting two-dimensional thermal OPE
blocks are expressed in terms of Chebyshev polynomials and can be
used to extend the derivation to this case.

We begin with $k=0$, where the scalar inversion procedure applies
directly to the dimension-grouped coefficients
$\widetilde a_{\Delta}^{\mathcal R}$ appearing in
\eqref{eq:polyakovzeromomentumEuclidean}. These are the sums, at fixed
dimension, of the individual weighted coefficients defined in
\eqref{eq:kzero-ope-coef}. The distinct tensor structures of the
current correlator give rise to additional sum rules compared with
the scalar case. We then turn to the inversion at $k\neq0$. We leave
a detailed study of the relation between the resulting OPE
coefficients and the quasinormal modes of current correlators to
future work.

\subsection{$k=0$ inversion formula}

We start from the full retarded correlator in momentum space.
Comparing its thermal Polyakov-block representation with its
decomposition into pole and branch-cut contributions allows us to
extract the dimension-grouped coefficients
$\widetilde a_{\Delta}^{\mathcal R}$. At $k=0$, operators with the
same dimension have the same frequency dependence, so the inversion
does not distinguish their individual spins or degeneracies.
Setting $\omega=i\omega_n$, with $\omega_n>0$, in
\eqref{eq:polyakovzeromomentum} gives the asymptotic expansion
\begin{equation}\label{eq:kzero-inversion-input}
    G_R^{\mathcal R}(i\omega_n,\mathbf 0)
    -G_{R,\mathrm{arcs}}^{\mathcal R}(i\omega_n,\mathbf 0)
    \sim
    \sum_{\Delta}
    \widetilde a_{\Delta}^{\mathcal R}\,
    \omega_n^{d-2-\Delta}.
\end{equation}

Suppose first that the retarded current correlator in channel
$\mathcal R$ is meromorphic with simple quasinormal poles
$\Omega_m^{\mathcal R}$ in the lower half-plane. Its pole
decomposition takes the form
\begin{equation}\label{eq:kzero-QNM-decomposition}
    G_R^{\mathcal R}(\omega,\mathbf 0)
    =
    E^{\mathcal R}(\omega)
    +\sum_m\frac{r_m^{\mathcal R}}{\omega-\Omega_m^{\mathcal R}},
    \qquad
    r_m^{\mathcal R}
    =
    \operatorname*{Res}_{\omega=\Omega_m^{\mathcal R}}
    G_R^{\mathcal R}(\omega,\mathbf 0),
\end{equation}
where the pole sum is understood with the required subtractions
and $E^{\mathcal R}$ denotes the entire remainder.
To extract the coefficients in \eqref{eq:kzero-inversion-input},
we use the Mellin--Barnes representation of
\cite{Barrat:2026jfg}. After separating subtraction terms, the pole
contribution can be written as
\begin{align}
    \left.G_R^{\mathcal R}(i\omega_n,\mathbf 0)\right|_{\rm poles}
    &=
    \int_{c-i\infty}^{c+i\infty}\frac{du}{2\pi i}\,
    \omega_n^{u-1}
    \frac{\pi\,\mathcal Z^{\mathcal R}(u)}{\sin(\pi u)},
    \qquad 0<c<1,
    \\
    \mathcal Z^{\mathcal R}(u)
    &=
    -i\sum_m r_m^{\mathcal R}
    (i\Omega_m^{\mathcal R})^{-u}.
\end{align}
Here the QNM sum is understood in the same regularization as the
pole expansion. Deforming the contour to the left at large positive
$\omega_n$, a simple Mellin pole at $u=d-1-\Delta$ produces a term
proportional to $\omega_n^{d-2-\Delta}$. Comparing with
\eqref{eq:kzero-inversion-input} gives, in the absence of logarithms
at this order,
\begin{equation}\label{eq:kzero-UV-inversion}
    \widetilde a_{\Delta}^{\mathcal R}
    =
    \oint_{\mathcal C_\Delta}\frac{du}{2\pi i}\,
    \frac{\pi\,\mathcal Z^{\mathcal R}(u)}{\sin(\pi u)},
\end{equation}
where $\mathcal C_\Delta$ is a small counterclockwise contour around
$u=d-1-\Delta$. This expression applies when $d-1-\Delta<c$
and the separated subtraction, entire-remainder, and arc terms have
no UV Mellin residue at that dimension. If higher-order Mellin poles
are present, the corresponding logarithmic terms must also be
included in the asymptotic expansion.

The decomposition of the current-current correlator into the
irreducible channels in \eqref{eq:irrepDecomp} is reflected in the
channel dependence of the weighted OPE coefficients defined in
\eqref{eq:momOPEcoef}. For each exchanged operator, the thermal
one-point coefficient is common to all channels, while each channel
selects a different linear combination of the three-point
coefficients appearing in \eqref{eq:JJtensorstruc}, subject to the
conservation relations \eqref{eq:spin2relations}. For scalar exchange,
the corresponding constraint is \eqref{eq:spin0relations}.
The QNM spectra in these channels are likewise related by symmetry
and current conservation, but need not coincide at finite spatial
momentum.

At strictly zero spatial momentum and nonzero frequency, current
conservation and spatial rotational invariance imply, up to contact
terms,
\begin{equation}
    G_R^{00}(\omega,\mathbf 0)
    =
    G_R^{0i}(\omega,\mathbf 0)
    =0,
    \qquad
    G_R^{ij}(\omega,\mathbf 0)
    =
    \delta^{ij}\,\mathcal G_R(\omega).
\end{equation}
Consequently,
\begin{equation}
    G_R^{ii}(\omega,\mathbf 0)
    =
    (d-1)\mathcal G_R(\omega),
    \qquad
    G_R^{\langle ij\rangle}(\omega,\mathbf 0)
    =0,
\end{equation}
where
$G_R^{\langle ij\rangle}
\equiv G_R^{ij}-\delta^{ij}G_R^{kk}/(d-1)$.
Thus, there is only one independent dynamical current response at
$k=0$ and, when this response is meromorphic, one associated QNM
spectrum.\footnote{The density diffusion pole disappears at strictly
zero momentum because its density-channel residue vanishes as $k^2$.
At finite momentum, longitudinal and transverse responses are
independent and can have different QNM spectra. For a recent study
of the channel dependence of thermal current correlators in the
near-lightcone regime, see \cite{Parnachev:2026mai} and the references
therein.}
Accordingly, the zero-momentum OPE inversion yields one independent
set of dynamical coefficients,
$\widetilde a_\Delta^{ii}$, while the vanishing density, mixed, and
traceless channels impose consistency conditions on the underlying
OPE data. These constraints follow from the Ward identities and
rotational symmetry; the existence of a single QNM spectrum is a
consequence of the same reduction.

These properties also hold separately for the momentum-space
thermal Polyakov blocks, with conservation imposed and contact terms
treated consistently. In the density channel,
\begin{equation}
    \widetilde P_{\mathcal O}^{00}(\omega_n,\mathbf 0)
    =
    |\omega_n|^{d-2-\Delta_{\mathcal O}}
    \sum_{\ell\in\mathcal I_{J_{\mathcal O}}^{\mathrm{dr}}
        (\Delta_{\mathcal O}/2-\Delta_{\mathcal J})}
    A_{\ell,\mathcal O}^{00}
    K_\ell\!
    \left(\frac{\Delta_{\mathcal O}}2-\Delta_{\mathcal J}\right)
    =0,
    \qquad \omega_n\neq0.
\end{equation}
The cancellation follows from the conservation relations
\eqref{eq:spin2relations}, or \eqref{eq:spin0relations} for scalar
exchange. For the mixed channel, the complete position-space block has the
form $F_{\mathcal O}^{0i}(\tau,\mathbf y)
=y^i h_{\mathcal O}(\tau,y^2)$.
Its spatial Fourier transform therefore vanishes at $\mathbf k=0$
by oddness of the angular integrand. For the traceless spatial channel, the spatial block reduces to
\begin{equation}
    \widetilde P_{\mathcal O}^{ij}(\omega_n,\mathbf 0)
    =
    \frac{\delta^{ij}}{d-1}\,
    \widetilde P_{\mathcal O}^{ii}(\omega_n,\mathbf 0).
\end{equation}
The same relations hold after analytic continuation to the retarded
blocks. Passing from individual blocks to the infinite block sum
requires the convergence or resummation conditions discussed above.

\paragraph{Interpretation.}
Following \cite{Barrat:2026jfg}, we summarize four consequences of
the QNM decomposition \eqref{eq:kzero-QNM-decomposition}. We use
$\mathcal Z^{\mathcal R}(u)
=-i\sum_m r_m^{\mathcal R}(i\Omega_m^{\mathcal R})^{-u}$
and write $u_\Delta=d-1-\Delta$. For the UV relations below, we
assume that the separated subtraction terms, entire remainder, and
arc have no UV Mellin residue at the dimension under consideration.
\begin{enumerate}
    \item At a nonpositive integer $u=-p$, with $p=0,1,2,\ldots$,
    if $\mathcal Z^{\mathcal R}$ is regular there, the
    nonlogarithmic coefficient is
    \begin{equation}
        \widetilde a_{d-1+p}^{\mathcal R}
        =
        (-1)^p\mathcal Z^{\mathcal R}(-p).
    \end{equation}
    If no operator contributes at this dimension, or if the weighted
    contributions cancel, the QNM data obey the sum rule
    $\mathcal Z^{\mathcal R}(-p)=0$.

    \item At noninteger $u_\Delta<c$, a nonzero nonlogarithmic
    coefficient $\widetilde a_{\Delta}^{\mathcal R}$ requires a
    simple pole of $\mathcal Z^{\mathcal R}$ with residue
    \begin{equation}
        \operatorname*{Res}_{u=u_\Delta}
        \mathcal Z^{\mathcal R}(u)
        =
        \frac{\sin(\pi u_\Delta)}{\pi}
        \widetilde a_{\Delta}^{\mathcal R}.
    \end{equation}
    A simple pole of $\mathcal Z^{\mathcal R}$ at $u=-p$ coincides
    with a pole of the Mellin kernel and produces a term proportional
    to $\omega_n^{-p-1}\log\omega_n$. Its coefficient can therefore
    be read off from the double Mellin pole.

    \item If the correlator is regular at the origin, the pole
    contribution has the small-frequency expansion
    \begin{equation}
        G_R^{\mathcal R}(i\omega_n,\mathbf 0)
        -E^{\mathcal R}(i\omega_n)
        =
        \sum_{p=0}^{\infty}
        (-1)^p\mathcal Z^{\mathcal R}(p+1)\,\omega_n^p,
    \end{equation}
    where all QNM moments are evaluated with the same subtraction
    prescription. These moments give the Taylor coefficients of the
    pole contribution. Extracting the DC conductivity from the
    thermal Polyakov blocks requires control of the resummed spatial
    current correlator, including any arc contribution.

    \item A finite set of nonzero simple poles gives an entire
    function $\mathcal Z^{\mathcal R}(u)$ and an expansion of the
    pole contribution in integer inverse powers of $\omega_n$.
    Noninteger powers in a meromorphic correlator's pole contribution
    therefore require an infinite tower of QNMs. More generally,
    branch cuts can also generate such powers. For an infinite tower,
    the singularities of $\mathcal Z^{\mathcal R}(u)$ constrain the
    large-$m$ behavior of the frequencies $\Omega_m^{\mathcal R}$
    and residues $r_m^{\mathcal R}$ \cite{Barrat:2026jfg}.
\end{enumerate}

\paragraph{Additional poles and cuts.}
Reality pairs $(\Omega_m^{\mathcal R},r_m^{\mathcal R})$ with
$(-\Omega_m^{\mathcal R*},-r_m^{\mathcal R*})$, but also permits
isolated imaginary poles, as in holographic optical correlators
\cite{Witczak-Krempa:2012qgh,Davison:2014lua}.
A pole at $-i\Gamma$ contributes $-ir\Gamma^{-u}$ to
$\mathcal Z^{\mathcal R}$ and is counted once.
The finite-$k$ diffusion pole has density residue proportional to
$k^2$ and disappears from $G_R^{00}(\omega,\mathbf0)$
\cite{Kovtun:2005ev}. A conductivity pole $1/\omega$ need not
be a correlator pole, because the Kubo relation multiplies by $\omega$.
Genuine zero-frequency poles must be separated before using IR moments;
higher-order poles require differentiated Cauchy kernels.
If branch cuts are present, their contributions must be included
alongside the pole terms before extracting
$\widetilde a_{\Delta}^{\mathcal R}$.

\subsection{$k\neq0$ inversion formula}
At nonzero spatial momentum, the correlator retains information
about both the magnitude of the Euclidean momentum and its
orientation relative to the thermal circle. This angular dependence
contains OPE data that collapse into the single weighted coefficient
$\widetilde a_\Delta^{\mathcal R}$ at $k=0$. Physically, varying the
relative temporal and spatial momenta probes how the exchanged
operators couple to the preferred direction selected by the thermal
state. We exploit this information by separating the momentum-space
thermal Polyakov blocks into radial and angular factors. A UV Mellin
transform isolates contributions of a fixed scaling dimension, while
Gegenbauer projections extract their angular dependence. For current
correlators, a single exchanged operator generally contributes to
several angular harmonics, so the angular projection does not
directly identify its spin. Instead, the inversion determines
weighted combinations of the monomial coefficients, which can be
resolved further when the relevant projection matrix is invertible.
Operators whose contributions remain degenerate under these
projections cannot be distinguished without additional information.

To make the radial and angular dependence of the momentum-space
thermal Polyakov blocks explicit, we introduce
\begin{equation}\label{eq:q_eta_variables}
    q=\sqrt{k^2-\omega^2},
    \qquad
    \eta=\frac{-i\omega}{q}.
\end{equation}
These variables satisfy
\begin{equation}\label{eq:omega_k_q_eta}
    \omega=iq\eta,
    \qquad
    k=q\sqrt{1-\eta^2}.
\end{equation}
On the Euclidean section, where $\omega_n=-i\omega$,
we have
\begin{equation}
    q=\sqrt{\omega_n^2+k^2},
    \qquad
    \eta=\frac{\omega_n}{q},
    \qquad
    -1\leq\eta\leq1.
\end{equation}
For generic fixed $\eta$, the limit $q\to\infty$ corresponds to
large Euclidean momentum, while $q\to0$ corresponds to small
Euclidean momentum. At $\eta=0,\pm1$, one of the two momentum
components vanishes. The Lorentzian lightcone limit, in which
$q\to0$ while $\omega$ and $k$ approach nonzero values, instead
requires $|\eta|\to\infty$. We define
\begin{align}\label{eq:G_definitions}
    G^{\mathcal R}(q,\eta)
    &\equiv
    G_R^{\mathcal R}
    \left(iq\eta,q\sqrt{1-\eta^2}\right),
    \nonumber\\
    G_{\mathrm{arcs}}^{\mathcal R}(q,\eta)
    &\equiv
    G_{R,\mathrm{arcs}}^{\mathcal R}
    \left(iq\eta,q\sqrt{1-\eta^2}\right),
\end{align}
with the retarded boundary value understood in the continuation to
real frequency. We also write
\begin{equation}
    G_{\mathrm{dr}}^{\mathcal R}(q,\eta)
    =
    G^{\mathcal R}(q,\eta)
    -G_{\mathrm{arcs}}^{\mathcal R}(q,\eta).
\end{equation}
In the variables defined in \eqref{eq:omega_k_q_eta}, the monomial kernel
\eqref{eq:mom-K-def} factorizes as
\begin{equation}
    \mathcal K_{\ell}
    \left(\frac{\Delta_{\mathcal O}}{2}-\Delta_{\mathcal J};q,\eta\right)
    =
    q^{2\Delta_{\mathcal J}-d-\Delta_{\mathcal O}}\,
    \mathcal K_{\ell}
    \left(\frac{\Delta_{\mathcal O}}{2}-\Delta_{\mathcal J};\eta\right),
\end{equation}
where the angular factor is
\begin{align}\label{eq:angular-monomial-kernel}
    \mathcal K_{\ell}
    \left(\frac{\Delta_{\mathcal O}}{2}-\Delta_{\mathcal J};\eta\right)
    ={}&
    \frac{
        2^{d+\Delta_{\mathcal O}-2\Delta_{\mathcal J}-2\ell}
        \pi^{d/2}(2\ell)!
    }{
        \Gamma\!\left(\ell-\frac{\Delta_{\mathcal O}}{2}+\Delta_{\mathcal J}\right)
    }
    \nonumber\\
    &\times
    \sum_{j=0}^{\ell}
    \frac{
        (-1)^{\ell+j}2^{2\ell-2j}
        \Gamma\!\left(
            \frac d2+\frac{\Delta_{\mathcal O}}{2}-\Delta_{\mathcal J}+\ell-j
        \right)
    }{
        j!(2\ell-2j)!
    }
    \eta^{2\ell-2j}.
\end{align}
Using the set of contributing monomials
$\mathcal I_J^{\mathrm{dr}}(\frac{\Delta_{\mathcal O}}{2}-\Delta_{\mathcal J})$ defined in \eqref{eq:monomials},
the dispersive correlator becomes
\begin{align}
    G_{\mathrm{dr}}^{\mathcal R}(q,\eta)
    &=
    \sum_{\mathcal O\in\mathcal J\times\mathcal J}
    \frac{b_{\mathcal O}}
         {c_{\mathcal O}\beta^{\Delta_{\mathcal O}}}\,
    q^{2\Delta_{\mathcal J}-d-\Delta_{\mathcal O}}
    \sum_{\ell\in\mathcal I_J^{\mathrm{dr}}\!\left(
        \frac{\Delta_{\mathcal O}}{2}-\Delta_{\mathcal J}\right)}
    A_\ell^{\mathcal R}\,
    \mathcal K_\ell\!\left(
        \frac{\Delta_{\mathcal O}}{2}-\Delta_{\mathcal J};\eta
    \right).
    \label{eq:mom-polyakov-block-decomp-q-eta}
\end{align}
for $ \mathcal R\in\{00,ii\}$. Note that similar to the derivation of momentum space thermal Polyakov blocks for the tensor representation, the inversion formula for the tensor representation requires extra care. However, using the momentum space thermal Polyakov block decomposition given in \eqref{eq:ij-momentum-block} one can derive the inversion formula in a straight forward way. As always, the operator sum includes scalar exchanges and for $J=0$, the
corresponding coefficients are obtained by setting $f_3=f_4=0$.

To invert the momentum-space decomposition, we first project onto
angular polynomials and then use a Mellin transform to isolate the
radial powers of $q$. As in the scalar case, we use the orthogonality
of Gegenbauer polynomials,
\begin{equation}\label{eq:gegenbauer-orthogonality-inversion}
    \int_{-1}^{1}d\eta\,
    (1-\eta^2)^{\nu-\frac12}
    C_L^{(\nu)}(\eta)C_{L'}^{(\nu)}(\eta)
    =
    h_L^{(\nu)}\delta_{LL'},
\end{equation}
where $\nu=(d-2)/2$ and
\begin{equation}
    h_L^{(\nu)}
    =
    \frac{
        \pi\,2^{1-2\nu}\Gamma(L+2\nu)
    }{
        L!(L+\nu)\Gamma(\nu)^2
    }.
\end{equation}
Note that here we consider $d>2$; the two-dimensional case can be treated
separately using Chebyshev polynomials. For each representation, we define the angular projection
\begin{equation}\label{eq:current-angular-projection}
    B_L^{\mathcal R}(q)
    \equiv
    \frac{1}{h_L^{(\nu)}}
    \int_{-1}^{1}d\eta\,
    (1-\eta^2)^{\nu-\frac12}
    C_L^{(\nu)}(\eta)\,
    G_{\mathrm{dr}}^{\mathcal R}(q,\eta).
\end{equation}
The angular kernels in \eqref{eq:angular-monomial-kernel} are
even polynomials in $\eta$. Consequently, only even values of $L$
contribute to the representations considered here. Unlike the scalar case, a current thermal block is in general a
linear combination of Gegenbauer polynomials. It is therefore useful
to define the projection matrix
\begin{equation}\label{eq:current-angular-matrix}
    M_{L\ell}\!\left(\frac{\Delta_{\mathcal O}}{2}-\Delta_{\mathcal J}\right)
    \equiv
    \frac{1}{h_L^{(\nu)}}
    \int_{-1}^{1}d\eta\,
    (1-\eta^2)^{\nu-\frac12}
    C_L^{(\nu)}(\eta)\,
    \mathcal K_\ell\!\left(\frac{\Delta_{\mathcal O}}{2}-\Delta_{\mathcal J};\eta\right).
\end{equation}
Because $\mathcal K_\ell\!\left(\frac{\Delta_{\mathcal O}}{2}-\Delta_{\mathcal J};\eta\right)$ is a polynomial
of degree at most $2\ell$, orthogonality implies
\begin{equation}
    M_{L\ell}\!\left(\frac{\Delta_{\mathcal O}}{2}-\Delta_{\mathcal J}\right)=0
    \qquad\text{for}\qquad L>2\ell.
\end{equation}
Substituting
\eqref{eq:mom-polyakov-block-decomp-q-eta} into
\eqref{eq:current-angular-projection}, we obtain
\begin{align}
    \mathcal{A}_L^{\mathcal R}(q)
    &=
    \sum_{\mathcal O\in\mathcal J\times\mathcal J}
    \frac{b_{\mathcal O}}
    {c_{\mathcal O}\beta^{\Delta_{\mathcal O}}}\,
    q^{2\Delta_{\mathcal J}-d-\Delta_{\mathcal O}}
    \sum_{\ell\in
        \mathcal I_J^{\mathrm{dr}}\!\left(
            \frac{\Delta_{\mathcal O}}{2}-\Delta_{\mathcal J}\right)}
    A_\ell^{\mathcal R}\,
    M_{L\ell}\!\left(\frac{\Delta_{\mathcal O}}{2}-\Delta_{\mathcal J}\right).
    \label{eq:current-projected-decomposition}
\end{align}
Thus, an angular projection generally receives contributions from
several monomials and, potentially, from operators of different
spin. To isolate the powers of $q$, we introduce the UV Mellin transform
\begin{equation}\label{eq:current-UV-Mellin}
    \mathcal M_L^{\mathcal R}(\alpha)
    \equiv
    \int_{\Lambda}^{\infty}\frac{dq}{q}\,
    q^{-\alpha} \mathcal{A}_L^{\mathcal R}(q),
\end{equation}
where $\Lambda$ lies in the large-momentum regime. A single radial
power contributes
\begin{align}
    \int_{\Lambda}^{\infty}\frac{dq}{q}\,
    q^{-\alpha-d-\Delta_{\mathcal O}-2\Delta_{\mathcal J}}
    &=
    \frac{
        \Lambda^{-\alpha-d-\Delta_{\mathcal O}-2\Delta_{\mathcal J}}
    }{
        \alpha+d+\Delta_{\mathcal O}-2\Delta_{\mathcal J}
    },
    \qquad
    \operatorname{Re}(\alpha)>
    -d-\Delta_{\mathcal O}-2\Delta_{\mathcal J}.
\end{align}
It follows that, after analytic continuation in $\alpha$, the
contribution of an exchanged operator appears at
\begin{equation}
    \alpha_{\mathcal O}
    =-d-\Delta_{\mathcal O}-2\Delta_{\mathcal J}
    =d-2-\Delta_{\mathcal O},
\end{equation}
where the second equality uses
$\Delta_{\mathcal J}=d-1$. Taking the residue at a fixed value $\Delta$ gives the
momentum-space inversion formula
\begin{align}
    &\operatorname*{Res}_{\alpha=-d-\Delta+2\Delta_{\mathcal J}}
    \frac{1}{h_L^{(\nu)}}
    \int_{\Lambda}^{\infty}\frac{dq}{q}\,q^{-\alpha}
    \int_{-1}^{1}d\eta\,
    (1-\eta^2)^{\nu-\frac12}
    C_L^{(\nu)}(\eta)\,
    G_{\mathrm{dr}}^{\mathcal R}(q,\eta)
    \nonumber\\
    &\qquad=
    \sum_{\substack{
        \mathcal O\in\mathcal J\times\mathcal J\\
        \Delta_{\mathcal O}=\Delta
    }}
    \frac{b_{\mathcal O}}
    {c_{\mathcal O}\beta^{\Delta_{\mathcal O}}}
    \sum_{\ell\in\mathcal I_J^{\mathrm{dr}}\!\left(
        \frac{\Delta}{2}-\Delta_{\mathcal J}\right)}
    A_\ell^{\mathcal R}\,
    M_{L\ell}\!\left(\frac{\Delta}{2}-\Delta_{\mathcal J}\right).
    \label{eq:current-momentum-inversion}
\end{align}
This is the analogue of the scalar momentum-space inversion
formula. The Mellin residue isolates a scaling dimension, while
the angular projection determines the corresponding combination
of monomial coefficients.

When a finite set of monomials contributes at the selected scaling
dimension, and the associated projection matrix is invertible, we
can also extract their coefficients individually. Let
$\mathcal I^{\mathrm{dr}}\!\left(\frac{\Delta}{2}-\Delta_{\mathcal J}\right)$ denote the union of the
contributing monomial labels at that dimension, and define
\begin{equation}
    \mathsf M_{m\ell}\!\left(\frac{\Delta}{2}-\Delta_{\mathcal J}\right)
    \equiv M_{2m,\ell}\!\left(\frac{\Delta}{2}-\Delta_{\mathcal J}\right),
    \qquad
    m,\ell\in\mathcal I^{\mathrm{dr}}\!\left(\frac{\Delta}{2}-\Delta_{\mathcal J}\right).
\end{equation}
Then, for $\ell\in\mathcal I^{\mathrm{dr}}\!\left(\frac{\Delta}{2}-\Delta_{\mathcal J}\right)$,
\begin{align}
    &\sum_{\substack{
        \mathcal O\in\mathcal J\times\mathcal J\\
        \Delta_{\mathcal O}=\Delta
    }}
    \frac{b_{\mathcal O}}
    {c_{\mathcal O}\beta^{\Delta_{\mathcal O}}}
    A_\ell^{\mathcal R}
    =
    \sum_{m\in\mathcal I^{\mathrm{dr}}\!\left(
        \frac{\Delta}{2}-\Delta_{\mathcal J}\right)}
    \left[\mathsf M\!\left(\frac{\Delta}{2}-\Delta_{\mathcal J}\right)^{-1}\right]_{\ell m}\nonumber\\
    &\quad\times
    \operatorname*{Res}_{\alpha=-d-\Delta+2\Delta_{\mathcal J}}
    \frac{1}{h_{2m}^{(\nu)}}
    \int_{\Lambda}^{\infty}\frac{dq}{q}\,q^{-\alpha}
    \int_{-1}^{1}d\eta\,
    (1-\eta^2)^{\nu-\frac12}
    C_{2m}^{(\nu)}(\eta)\,
    G_{\mathrm{dr}}^{\mathcal R}(q,\eta),
    \label{eq:current-monomial-inversion}
\end{align}
where $A_\ell^{\mathcal R}$ is understood to vanish for an operator
whose monomial expansion does not contain that value of $\ell$.
Operators with the same scaling dimension contribute at the same
Mellin pole and are therefore summed in this expression. Further
information is needed to distinguish their individual OPE data.

The angular label $L$ in the inversion formula does not by itself
identify the spin of an exchanged primary. For example, a spin-$J$
contribution to $G^{00}$ can populate harmonics up to $L=J+2$,
and a given harmonic can receive contributions from several spins.
Reconstructing the OPE therefore requires the explicit angular
structure of the thermal blocks, including the relations among
their monomial coefficients imposed by current conservation.
This information allows the projected residues to be matched to
the allowed operator contributions. If several operators produce
linearly dependent angular structures at the same scaling
dimension, the inversion determines only their weighted sums.

The Mellin residues are independent of the cutoff $\Lambda$,
provided the large-$q$ expansion and its Mellin continuation are
valid: changing $\Lambda$ adds a contribution that is analytic in
the Mellin variable near the poles of interest. At exceptional
values where the Fourier transform requires subtractions,
logarithmic terms can generate higher-order Mellin poles and must
be treated with the corresponding regularization prescription.
\paragraph{The point about the arcs.} The momentum-space OPE describes an asymptotic power-law expansion
at large momentum, with exponentially suppressed contributions
lying beyond this expansion
\cite{Manenti:2019wxs,Caron-Huot:2009ypo,Romatschke:2009ng,Gulotta:2010cu}.
Following the scalar analysis of \cite{Barrat:2026jfg}, we assume
that the angularly projected arc contribution obeys
\begin{equation}
    \left|\mathcal A_L^{\mathcal R}(q)\right|
    \leq Cq^N e^{-\mu q},
    \qquad \mu>0,
\end{equation}
where
\begin{equation}
    \mathcal A_L^{\mathcal R}(q)
    \equiv
    \frac{1}{h_L^{(\nu)}}
    \int_{-1}^{1}d\eta\,
    (1-\eta^2)^{\nu-\frac12}
    C_L^{(\nu)}(\eta)\,
    G_{\mathrm{arcs}}^{\mathcal R}(q,\eta).
\end{equation}
Provided this projection is locally integrable for
$q\geq\Lambda>0$, its UV Mellin transform converges locally
uniformly for every complex $\alpha$. Differentiation with respect
to $\alpha$ introduces only powers of $\log q$, which remain
integrable under the same exponential bound. The arc contribution
to the Mellin transform is therefore entire and cannot affect the
residues entering the inversion formula \cite{Barrat:2026jfg}.
Under this assumption, the weighted OPE data can be extracted
directly from the full correlator without explicitly subtracting
the arc. The same argument applies whenever the projected arc
decays faster than every inverse power of $q$.
\paragraph{Inverting a hydro correlator.}  We consider an isotropic, parity-even thermal state at zero
charge density, so that charge diffusion decouples from energy
and momentum. The hydrodynamic regime is defined by
\begin{equation}
    |\omega|\tau_{\mathrm{eq}}\ll1,
    \qquad
    k\ell_{\mathrm{eq}}\ll1,
\end{equation}
where $\tau_{\mathrm{eq}}$ and $\ell_{\mathrm{eq}}$ denote the
microscopic equilibration time and length, respectively. Using the conductivity convention
\begin{equation}
    G_R^{ij}(\omega,\mathbf 0)
    =i\omega\sigma\,\delta^{ij}+\cdots,
\end{equation}
the leading hydrodynamic current-current correlator can be
\begin{align}
    G_R^{00}(\omega,\mathbf k)
    &=
    \frac{\chi Dk^2}{Dk^2-i\omega},
    \label{eq:hydro-current-00}
    \\
    G_R^{0i}(\omega,\mathbf k)
    =
    G_R^{i0}(\omega,\mathbf k)
    &=
    \frac{\chi D\,\omega k^i}{Dk^2-i\omega},
    \label{eq:hydro-current-0i}
    \\
    G_R^{ij}(\omega,\mathbf k)
    &=
    \frac{\chi D\,\omega^2}{Dk^2-i\omega}
    \frac{k^ik^j}{k^2}
    +i\omega\sigma
    \left(
        \delta^{ij}-\frac{k^ik^j}{k^2}
    \right).
    \label{eq:hydro-current-ij}
\end{align}
Here $k=|\mathbf k|$, and analytic contact terms and higher
derivative corrections have been omitted. The susceptibility
$\chi$, charge diffusion constant $D$, and conductivity $\sigma$
satisfy
\begin{equation}
    \chi
    =
    \left.
    \frac{\partial\langle J^0\rangle}{\partial\mu}
    \right|_{\mu=0},
    \qquad
    \sigma=\chi D,
\end{equation}
where \(\mu\) is the chemical potential for the conserved charge. The momentum space correlators satisfy $-\omega G_R^{0\nu}+k_iG_R^{i\nu}=0$ up to the
chosen contact terms. Stability and positivity require $D>0$ and
$\chi\geq0$; the diffusion pole is at $\omega=-iDk^2$, and
\begin{equation}
	\operatorname{Im}G_R^{00}(\omega,k)
	=\frac{\chi Dk^2\omega}{(Dk^2)^2+\omega^2}\geq0,
	\qquad \omega>0.
\end{equation}
The two limits at the origin do not commute: the static response tends
to $\chi$, whereas $G_R^{00}(\omega,\mathbf0)=0$ for $\omega\neq0$.
This is why finite momentum is essential for probing diffusion.

When we choose one of these hydro-regime correlation functions and invert it to get the OPE coefficients we observe that the hydro correlator leads to towers of operators that violate unitarity bound. The reason can be summarized using the fact that dissipation enters as $|\omega_n|=q|\eta|$, which is non-analytic. The diffusion denominator $Dk^2+|\omega_n|=q\,[Dq(1-\eta^2)+|\eta|]$ is non-polynomial in $\eta$. Its $1/q$ expansion is also non-uniform near $|\eta|=1$, which is the origin of the $\alpha=-\tfrac{d-1}{2}-m$ poles in \eqn{eq:hydro-pole-families}. The details of the inversion of the hydro-regime correlator are in Appendix \ref{app:InvertingHydro}. We should emphasize that this observation does not mean that the CFTs at finite temperature cannot have hydrodynamic regimes. It means that in order to complete a hydro-correlator to its full UV complete thermal CFT form we need to compansate for these unphysical towers of operators.

\section{Conductivity and the Kubo formula}
\label{sec:Kubo}

In this section we use the Kubo formula to see what the thermal Polyakov block decomposition in momentum space implies for transport. The Kubo formula is the basic statement of linear response theory. When a thermal state is perturbed by a weak external source, the change in the expectation value of an observable is linear in the source and its coefficient is an equilibrium retarded correlator. Therefore, these response coefficients can be determined by equilibrium data of the theory. For a conserved current this is the dynamical data encoded in the thermal OPE, $a_{\mathcal O}$. The response coefficient we focus on is the electrical conductivity. We first fix its definition in the conventions of Section~\ref{subsec:kzero-momentum}. We then discuss which of its features are accessible from the thermal Polyakov blocks, and which require more information. 

\subsection{Linear response in the momentum-space conventions}

We couple the current to a weak background gauge field,
\begin{equation}\label{eq:kubo-source}
    \delta H(t)=-\int d^{d-1}x\,A_\mu(t,\mathbf x)\,\mathcal J^\mu(t,\mathbf x)\,.
\end{equation}
To linear order in $A_\mu$, the induced current is
\begin{equation}\label{eq:kubo-linear}
    \delta\langle\mathcal J^\mu(t,\mathbf x)\rangle_\beta
    =\int dt'\,d^{d-1}x'\,G_R^{\mu\nu}(t-t',\mathbf x-\mathbf x')\,A_\nu(t',\mathbf x')\,,
\end{equation}
with the retarded correlator
\begin{equation}\label{eq:kubo-GR}
    G_R^{\mu\nu}(t,\mathbf x)=i\,\theta(t)\,\big\langle[\mathcal J^\mu(t,\mathbf x),\mathcal J^\nu(0)]\big\rangle_\beta\,,
    \qquad
    G_R^{\mu\nu}(\omega,\mathbf k)=\int dt\,d^{d-1}x\,e^{i\omega t-i\mathbf k\cdot\mathbf x}\,G_R^{\mu\nu}(t,\mathbf x)\,.
\end{equation}
The retarded correlator is fixed by the Euclidean continuation as given in \eqref{eq:current-Wick-inversion}. To define the conductivity, we work in the gauge $A_0=0$ and apply a spatially uniform electric field $E_i=-\partial_tA_i$, so that $E_i(\omega)=i\omega A_i(\omega)$. Ohm's law, $\langle\mathcal J^i\rangle=\sigma^{ij}E_j$, then identifies
\begin{equation}\label{eq:kubo-sigma-tensor}
    \sigma^{ij}(\omega)=\lim_{\mathbf k\to0}\frac{G_R^{ij}(\omega,\mathbf k)}{i\omega}\,.
\end{equation}
In an isotropic state $\sigma^{ij}=\sigma\,\delta^{ij}$. The traceless channel of \eqref{eq:momentum-spatial-decomp} and the mixed channel vanish at $\mathbf k=0$, so the conductivity is carried entirely by the spatial trace:
\begin{equation}\label{eq:kubo-sigma}
    \sigma(\omega)=\frac{G_R^{ii}(\omega,\mathbf 0)}{(d-1)\,i\omega}\,,
    \qquad
    \operatorname{Re}\sigma(\omega)=\frac{\operatorname{Im}G_R^{ii}(\omega,\mathbf 0)}{(d-1)\,\omega}\geq0\,.
\end{equation}
We refer to the $\omega\rightarrow0$ limit of the conductivity as DC conductivity. The order of limits matters: $\mathbf k\to0$ is taken first, at fixed $\omega\neq0$. Current conservation, $\omega G_R^{0\nu}=k_iG_R^{i\nu}$ up to contact terms, relates the longitudinal part of $G_R^{ij}$ to the density channel. Since longitudinal and transverse responses coincide at $\mathbf k=0$, the same conductivity can be read off from the density correlator,
\begin{equation}\label{eq:kubo-density}
    \sigma(\omega)=\lim_{\mathbf k\to0}\frac{-i\omega}{k^2}\,G_R^{00}(\omega,\mathbf k)\,.
\end{equation}
For more details we refer to \cite{Kovtun:2012rj,Delacretaz:2026owo}. For the diffusive correlator \eqref{eq:hydro-current-00} this gives the Einstein relation $\sigma=\chi D$. This is how the conductivity enters the hydrodynamic discussion of Appendix~\ref{app:InvertingHydro}. Additionally, the Euclidean version follows from \eqref{eq:current-Wick-inversion}. For $\omega_n>0$,
\begin{equation}\label{eq:kubo-sigma-euclid}
    \sigma(i\omega_n)=-\frac{\widetilde G_E^{ii}(\omega_n,\mathbf 0)}{(d-1)\,\omega_n}\,.
\end{equation}
This is the quantity computed directly by the thermal OPE. Additionally, we use $\sigma_{\rm vac}$ to denote the zero-temperature optical
conductivity of the same theory. In our retarded convention, the
Kubo formula at zero spatial momentum gives
\begin{equation}
    \sigma_{\rm vac}(\omega)
    \equiv \sigma(\omega,T=0)
    = \frac{G_{R,{\rm vac}}^{ii}(\omega,\mathbf 0)}
           {(d-1)\,i\omega} ,
\end{equation}
where the vacuum and thermal
correlators use the same contact-term prescription.

A significant transport coefficient is the Drude weight, $\mathcal{D}$. It is the coefficient of $\delta(\omega)$ in $\operatorname{Re}\sigma$. A non-zero $\mathcal{D}$ signals ballistic transport: part of the current overlaps with a conserved quantity and never relaxes. This is the case in free theories and at $N=\infty$, where $\sigma$ is formally infinite. We will compute these quantity for various examples in Section \ref{eq:sec:examples}.

And finally, the euclidean conductivity given in \eqref{eq:kubo-sigma-euclid} is what lattice and Monte Carlo simulations measure. Continuing it to real frequency is ill-posed without further input \cite{Witczak-Krempa:2013nua}. The continuation is exactly where our analtic bootstrap formalism with thermal Polyakov blocks become decisive by taking into account the arc term and the resummation of operator towers.

\subsection{Conductivity from the thermal Polyakov blocks}
Inserting the zero-momentum decomposition \eqref{eq:polyakovzeromomentum} of the $ii$ channel into \eqref{eq:kubo-sigma} gives
\begin{equation}\label{eq:kubo-sigma-dr}
    \sigma(\omega)
    =-\frac{1}{d-1}\sum_{\mathcal O\in\mathcal J\times\mathcal J}
    a_{\mathcal O}^{ii}\,\bigl[-i\omega\bigr]^{d-3-\Delta_{\mathcal O}}
    +\sigma_{\rm arc}(\omega)\,,
    \qquad
    \sigma_{\rm arc}(\omega)\equiv\frac{G_{R,\mathrm{arcs}}^{ii}(\omega,\mathbf 0)}{(d-1)\,i\omega}\,,
\end{equation}
where $a_{\mathcal O}^{ii}$ are the weighted coefficients \eqref{eq:kzero-ope-coef}. On the Euclidean axis, $-i\omega\to\omega_n$, the first term is the large-$\omega_n$ expansion of \eqref{eq:kubo-sigma-euclid}. Each block contributes a single power $\omega^{d-3-\Delta_{\mathcal O}}$, and three dimensions play a special role.

\paragraph{When $\Delta_{\mathcal O}=d-3$:}
A single block gives a constant contribution to $\sigma$ only if $\Delta_{\mathcal O}=d-3$. In $d=3$ this is the identity, and its contribution is the high-frequency conductivity
\begin{equation}\label{eq:kubo-sigmainf}
    \sigma_\infty=-\frac{a^{ii}_{\mathbf 1}}{2}=\frac{\pi^2}{2}\,C_{\mathcal J}\,,\qquad d=3\,,
\end{equation}
fixed by the vacuum normalization of the current. For the large-$N$ $O(N)$ model this is the constant $1/16$ of \eqref{eq:ON-conductivity-UV}. In $d=4$, $\Delta=1$ saturates the scalar unitarity bound and belongs to a free decoupled scalar. The identity instead gives $\sigma_{\rm vac}\propto\omega\log(-i\omega)$, i.e.\ $\operatorname{Re}\sigma_{\rm vac}\propto\omega$. Only for $d\geq5$ can a genuine thermal scalar with $\Delta=d-3$ produce a constant term. In all cases, such a constant is a statement about the high-frequency behaviour. It coincides with the DC conductivity only if the rest of the series does not contribute at $\omega\to0$, which is generically not the case.
\paragraph{When $\Delta_{\mathcal O}=d-2$:}
An operator of dimension $\Delta_{\mathcal O}=d-2$ contributes a
constant to the large-frequency expansion of
$G_R^{ii}(\omega,\mathbf 0)$. By the Kubo formula, this gives a term
proportional to $i/\omega$ in the retarded conductivity. Only scalars
contribute at this dimension, since a symmetric traceless primary of
even spin $J\geq2$ obeys $\Delta_{\mathcal O}\geq J+d-2$. For scalar
exchange, current conservation fixes $f_2^{\mathcal O}$ through
\eqref{eq:spin0relations}. Imposing this relation before taking
$\Delta_{\mathcal O}\to d-2$ cancels the pole of
$\Gamma(d+\Delta_{\mathcal O}-2\Delta_{\mathcal J})$ in
\eqref{eq:kzero-kernel} and gives
\[
    \sum_\ell A_\ell^{ii}K_\ell
    =-\frac{2(d-1)\pi^{d/2}}{\Gamma(d/2)}\,f_1^{\mathcal O}.
\]
Thus, for real $\omega\gg T$, the contribution of these scalars to
\eqref{eq:kubo-sigma-dr} is
\[
    \left.
    \bigl[\sigma(\omega)-\sigma_{\rm vac}(\omega)\bigr]
    \right|_{\Delta_{\mathcal O}=d-2}
    \sim \frac{iC_{d-2}}{\omega},
    \qquad
    C_{d-2}
    =\frac{2\pi^{d/2}}{\Gamma(d/2)}
     \sum_{\Delta_{\mathcal O}=d-2}
     \frac{b_{\mathcal O}f_1^{\mathcal O}}
          {c_{\mathcal O}\beta^{d-2}} .
\]
An exchange with $d-3<\Delta_{\mathcal O}<d-2$ would give a more
slowly decaying term. Identifying $C_{d-2}$ with the coefficient in
the full real-frequency conductivity requires control of the
analytically continued expansion and, in particular, that
$\sigma_{\rm arc}(\omega)=o(1/\omega)$ along the positive real axis.

To see why an $i/\omega$ tail at high frequency does not determine
the Drude weight, consider a finite relaxation rate $\Gamma>0$:
\[
    \sigma_\Gamma(\omega)=\frac{C}{\Gamma-i\omega}
    =\frac{iC}{\omega}+\frac{C\Gamma}{\omega^2}
     +O(\omega^{-3}),
    \qquad \omega\gg\Gamma .
\]
For every finite $\Gamma$, the pole lies at $\omega=-i\Gamma$ and
$\operatorname{Re}\sigma_\Gamma(\omega)
=C\Gamma/(\Gamma^2+\omega^2)$ is smooth at the origin, so the Drude
weight vanishes. As $\Gamma\to0^+$, the pole reaches the origin and
$\operatorname{Re}\sigma_\Gamma(\omega)\to\pi C\,\delta(\omega)$,
giving a Drude weight $\mathcal D=\pi C$. Both responses have the same
leading $iC/\omega$ tail. The Drude weight depends on whether the
full conductivity has a pole at $\omega=0$.

\paragraph{$\Delta_{\mathcal O}>d-2$: the Kubo limit.}
Every other block grows as $\omega\to0$. The decomposition \eqref{eq:kubo-sigma-dr} is an expansion at large $|\omega|/T$, convergent or asymptotic, whereas the DC limit lies at the opposite end. The DC conductivity can therefore not be obtained by applying the Kubo limit term by term. The DC limit is a property of the resummed operator sum, together with $\sigma_{\rm arc}$. There are then two ways in which a non-trivial DC response can arise. The first is that an infinite tower of operators in the dispersive part resums into a function with a finite, or singular, small-frequency limit. No individual member of the tower carries the result. The second is that the resummed dispersive part is supplemented by an arc term that is invisible in the large-$\omega$ expansion but finite at $\omega\to0$. The examples of Section~\ref{eq:sec:examples} realize both.

The three examples of Section~\ref{eq:sec:examples} realize these mechanisms in
different ways. For the $U(1)$ current of the free complex scalar, the
dispersive part consists of the identity and the tower of bilinears
$[\phi\phi]_{0,J}$, whose blocks contribute through their singular part, see
\eqref{eq:polecondition}, and no arc is needed. For the large-$N$ $O(N)$ model
(Section~\ref{ONexample}), the identity, the scalar $\sigma$ and the towers
$[\phi\phi]_{n,\ell}$ contribute with their full blocks; resummed at Euclidean
frequencies, they reproduce the conductivity, including its Drude pole, again
without an arc. In both cases the low-frequency behaviour is a property of the
resummed tower and not of any single operator. For the $R$-current of
$\mathcal N=4$ SYM (Section~\ref{subsec:rcurrent}), where we resum at real
frequency, the dispersive part must be supplemented by an arc that is
exponentially small at large frequency and carries the dissipative DC
conductivity. As discussed there, the separation into dispersive part and arc
depends on the resummation prescription.

\section{Examples}
\label{eq:sec:examples}
Finally, in this section we apply the machinery developed in this paper
to three examples. We start with the $U(1)$ current of the free complex
scalar in four dimensions, for which we reproduce the exact thermal
correlator by summing the thermal Polyakov blocks in position space and
recover the conductivity expected from kinetic theory. We then consider
the critical $O(N)$ model at large $N$, where we resum the thermal
Polyakov block expansion in momentum space and recover the exact
conductivity. This provides a non-trivial test of our framework beyond
the first few terms of the large-frequency expansion, previously studied
in connection with holography and Monte Carlo simulations
\cite{Herzog:2007ij,Witczak-Krempa:2013nua,Katz:2014rla,Witczak-Krempa:2015pia,Lucas:2016fju,Lucas:2017dqa}. Finally, we consider the $R$-current of
$\mathcal{N}=4$ SYM to illustrate how arc contributions can be computed
from the thermal OPE data and how, in a particular resummation
prescription, they encode the DC conductivity.

These three examples illustrate how different features of the conductivity
emerge from the CFT spectrum through the thermal Polyakov block expansion,
which allows us to trace the Drude pole, the pair-production threshold and the
finite DC conductivity back to the structure of the thermal OPE data.

\subsection{Free complex scalar}\label{u1current}

As our simplest example, we consider a free massless complex scalar
$\phi$ in $d=4$ with a global $U(1)$ symmetry. We write
$x=(\tau,\vec{y})$, with $y=|\vec{y}|$ and $r^2=\tau^2+y^2$.
The scalar propagator on the thermal cylinder is obtained by summing
the zero-temperature propagator over images along the thermal circle,
\begin{align}
g(\tau,y)
&\equiv \langle \phi(x)\,\phi^\dagger(0) \rangle_\beta
= \sum_{n\in\mathbb{Z}} g_0(\tau+n\beta,y) \,.
\end{align}
For a canonically normalized scalar, the zero-temperature propagator is
\begin{align}
g_0(\tau,y)
&= \frac{1}{4\pi^2 r^2} \,.
\label{eq:U1g0}
\end{align}
Performing the image sum gives
\begin{align}
g(\tau,y)
&= \frac{1}{4\pi\beta y}
   \frac{\sinh(2\pi y/\beta)}
        {\cosh(2\pi y/\beta)-\cos(2\pi\tau/\beta)} \,.
\label{eq:currentfreecorr}
\end{align}
We normalize the $U(1)$ current as
\begin{equation}
\mathcal{J}_\mu
= i\bigl(\phi^\dagger\partial_\mu\phi
       -(\partial_\mu\phi^\dagger)\phi\bigr) \,.
\label{eq:U1current}
\end{equation}
With this choice, $C_J=1/(4\pi^4)$ and the particles and antiparticles
carry charges $\pm1$, allowing a direct comparison with kinetic theory.
At separated points, Wick contraction gives the thermal current correlator
\begin{align}
G_{\mu\nu}(\tau,y)
&\equiv \langle \mathcal{J}_\mu(x)\,\mathcal{J}_\nu(0) \rangle_\beta
= 2\Big[
    (\partial_\mu g)(\partial_\nu g)
    - g\,\partial_\mu\partial_\nu g
  \Big] \,,
\label{eq:current-cor-free}
\end{align}
where the derivatives act on $g(\tau,y)$ with respect to $x^\mu$.
Additionally, the spectrum of the theory includes:
\begin{equation}
\begin{aligned}
    &:\!\phi^\dagger\,
\,
\partial_{\mu_2}\cdots
\partial_{\mu_{J}}:\,
\phi\;,\quad\quad &&\Delta=2+J\\
    &:\!j_{\langle \mu_1}\,
\,
\partial_{\mu_2}\cdots
\partial_{\mu_{J-1}}\,
j_{\mu_J\rangle}\;,\quad &&\Delta=6+(J-2)\\
&:\!j_{\rho}\,
\partial_{\langle \mu_1}\cdots
\partial_{\mu_j\rangle}\,
j^{\rho}\!:\;\quad &&\Delta=6+J
\end{aligned}
\end{equation}
Note that these operators include descendants. Nevertheless we find them to be a good representative of the primary operators since after unmixing the contributions of the descendants each of these operators still include a distinct conformal primary. Using the spectrum of the theory we can directly obtain the thermal Polyakov block decomposition of the current correlator,
\begin{align}
G_{\mathrm{dr}}^{\mathcal R}(\tau,y) ={}& \frac{b_{\mathbf 1}}{c_{\mathbf 1}}
P_{\mathbf 1}^{\mathcal R}(\tau,y)+
\sum_{J\mathrm{ even}}
\frac{b_{[\phi\phi]_{0,J}}}{c_{\mathcal O}\beta^{J+2}}
P_{[\phi\phi]_{0,J}}^{\mathcal R}(\tau,y)
\,,
\label{eq:free-R-polyakovdecomp}
\end{align}
As we discussed in Section \ref{subsubsec:GFVF}, the double traces of the current $[jj]_{0,J}$ do not contribute.

Since this theory is free we can compute all three-point function coefficients and one-point functions to construct the thermal OPE coefficients $a_\Om$ via Wick contraction. The details of this computation is presented in Appendix \ref{app:free-scalar-00}. Once we input the thermal OPE coefficients into the thermal Polyakov block distribution given above we obtain that the dispersion relation reproduces the exact correlator and we conclude that the $G_\text{arcs}^\mathcal{R}(\tau,y)$ vanishes. Since there are distinct infinite sum over operator contributions this computation is a non-trivial check for the thermal Polyakov block decomposition.

Similarly, we can also reconstruct the exact current correlators for the rest of the irreducible representations. In the following part we particularly focus on the spatial trace representation, $G^{ii}$ and use it to compute the conductivity.
\paragraph{Spatial trace at zero momentum.}
We specialize the thermal Polyakov block decomposition to $\vec{k}=0$
and nonzero Matsubara frequency $\omega_n=2\pi n/\beta$.
The spatial trace $\widetilde G^{ii}$ denotes the sum over the three
spatial components. Besides the identity, the dispersive exchanges are
the even-spin bilinears $\mathcal O_J=[\phi\phi]_{0,J}$ of dimension
$\Delta_\mathcal{J}=J+2$. The scalar is
$\mathcal O_0=:\!\phi^\dagger\phi\!:$, and $\mathcal O_2$ is
proportional to the stress tensor. With the contact term fixed by
$\widetilde G^{ii}(0,\vec{k}\to0)=0$, the decomposition reads
\begin{align}
\widetilde G^{ii}(\omega_n,0)
\underset{\beta|\omega_n|\to\infty}{\sim}{}&
\widetilde P^{ii}_{\mathbf 1}(\omega_n,0)
-\frac{1}{2\beta^2}
+\sum_{\substack{J\geq 2\\ J\ {\rm even}}}
\frac{b_{\mathcal O_J}}{c_{\mathcal O_J}\,\beta^{J+2}}\,
\widetilde P^{ii}_{\mathcal O_J}(\omega_n,0) \,.
\label{eq:free-Gii-k0-blocks}
\end{align}
For the identity exchange, $\Delta_\mathbf{1}/2-\Delta_\phi=-3$, and the spatial
trace of the vacuum correlator is
\begin{align}
F_{\mathbf 1}^{ii}(\tau,y)
&=\frac{C_J}{r^6}\left(3-\frac{2y^2}{r^2}\right)
=C_J\left(\frac{1}{r^6}+\frac{2\tau^2}{r^8}\right).
\end{align}
The momentum-space identity block is therefore given by the combination
$C_J(K_0+2K_1)$. Setting $\lambda=-3+\epsilon$ in both kernels and
using \eqref{eq:K-explicit} at $k=0$ gives, for $n\neq0$,
\begin{align}
C_J\mu^{2\epsilon}
\bigl[K_0(-3+\epsilon;\omega_n,0)+2K_1(-3+\epsilon;\omega_n,0)\bigr]
&=-\frac{\pi^2 C_J}{4}\,\omega_n^2
  \left(\frac{\mu^2}{\omega_n^2}\right)^\epsilon
  \left[\frac{1}{\epsilon}+O(1)\right].
\end{align}
Expanding in $\epsilon$ and subtracting the local pole yields
\begin{align}
\widetilde P_{\mathbf 1}^{ii}(\omega_n,0)
&=\frac{\pi^2 C_J}{4}\,\omega_n^2
  \log\frac{\omega_n^2}{\mu^2}
  +c_{\rm loc}\,\omega_n^2 .
\end{align}
Thus the logarithm follows directly from the regulated Fourier transform
of the vacuum identity block. For $C_J=1/(4\pi^4)$ its coefficient is
$1/(16\pi^2)$, while $c_{\rm loc}$ depends on the choice of finite
local counterterm.
For the unit-charge current, the identity and the weighted
positive-spin blocks are
\begin{align}
\widetilde P^{ii}_{\mathbf 1}(\omega_n,0)
&=\frac{\omega_n^2}{16\pi^2}\log\frac{\omega_n^2}{\mu^2}
  +c_{\rm loc}\,\omega_n^2 \,,
\\
\frac{b_{\mathcal O_J}}{c_{\mathcal O_J}\,\beta^{J+2}}\,
\widetilde P^{ii}_{\mathcal O_J}(\omega_n,0)
&=(-1)^{J/2-1}
  \frac{2^J\Gamma(J+2)\zeta(J+2)}
       {\pi^2\beta^{J+2}\omega_n^J} \,,
\qquad J=2,4,6,\ldots \,.
\label{eq:free-Gii-k0-spin-J}
\end{align}
Here $c_{\rm loc}$ parametrizes the finite vacuum counterterm.
The constant $-1/(2\beta^2)$ includes the contact term in the scalar
channel. To obtain the positive-spin coefficients, we write the exact thermal
bubble at $\vec{k}=0$ as
\begin{align}
\widetilde G^{ii}(\omega_n,0)
&=\widetilde P^{ii}_{\mathbf 1}(\omega_n,0)-\frac{1}{2\beta^2}
 +\frac{4}{\pi^2}\int_0^\infty dp\,
   \frac{p^3}{(e^{\beta p}-1)(\omega_n^2+4p^2)} \,,
\qquad n\neq0 \,.
\label{eq:free-Gii-k0-exact}
\end{align}
This integral can be obtain by expression the $\Gamma(J+2)\zeta(J+2)$ as an integral over the Bose factor. Equivalently one can perform Borel transformation of the sum over the double-twist operators and the inverse Laplace transform would give the expression above. 
\paragraph{$k\neq0$ inversion.} The free $U(1)$ current provides a direct check of the
$k\neq0$ inversion formula, since both the thermal two-point
function and its OPE data can be computed independently by Wick
contractions. Starting from the exact momentum-space correlator,
we express its large-momentum expansion in terms of $q$ and
$\eta$. We then project its angular dependence onto Gegenbauer
harmonics and take the UV Mellin residues to isolate contributions
at each scaling dimension. Using the known tensor structure of the
current OPE and the conservation relations, we match these residues
to the allowed thermal blocks and invert the resulting projection
matrix to recover the weighted monomial coefficients. Finally,
we compare these coefficients with the combinations
$b_{\mathcal O}A_{\ell,\mathcal O}^{\mathcal R}/
(c_{\mathcal O}\beta^{\Delta_{\mathcal O}})$ obtained directly from
the exact OPE data. The two calculations agree, with contributions
summed over operators that remain degenerate under the inversion,
providing a check of both the momentum-space kernels and the
inversion procedure.

\paragraph{Conductivity of the $U(1)$ current.}
We analytically continue the resummed correlator
\eqref{eq:free-Gii-k0-exact} from positive Matsubara frequencies
to the retarded correlator. With $z=\omega+i0^+$, the continuation
$\omega_n\to-iz$ gives
\begin{align}
G_R^{ii}(z,0)
&=-\frac{z^2}{16\pi^2}\log\frac{-z^2}{\mu^2}
  -c_{\rm loc}z^2-\frac{1}{2\beta^2}
  +\frac{4}{\pi^2}\int_0^\infty dp\,
    \frac{p^3}{(e^{\beta p}-1)(4p^2-z^2)} \,.
\label{eq:free-Gii-retarded}
\end{align}
The branch of the logarithm is fixed by continuation from the upper
half-plane.

We now apply the Kubo formula given in \eqref{eq:kubo-sigma}. Since the contact term has already been
fixed by the static condition $G_R^{ii}(0,\vec{k}\to0)=0$, the
conductivity is $\sigma(z)=G_R^{ii}(z,0)/(3iz)$, where the factor of
three converts the spatial trace to the response in one direction and we obtain,
\begin{align}
\sigma(z)
&=\frac{i}{9\beta^2 z}
  +\frac{iz}{48\pi^2}\log\frac{-z^2}{\mu^2}
  +\frac{i c_{\rm loc}z}{3}
  +\frac{z}{3i\pi^2}\int_0^\infty dp\,
    \frac{p}{(e^{\beta p}-1)(4p^2-z^2)} \,.
\label{eq:free-sigma-retarded}
\end{align}
For $\omega>0$, the discontinuity of the logarithm gives the vacuum
contribution $\omega/(48\pi)$. The pole of the thermal integrand at
$p=\omega/2$ supplies the Bose enhancement factor, giving
\begin{align}
\operatorname{Re}\sigma_{\rm reg}(\omega)
&=\frac{\omega}{48\pi}
  \left(1+\frac{2}{e^{\beta\omega/2}-1}\right)
 =\frac{\omega}{48\pi}\coth\frac{\beta\omega}{4} \,.
\end{align}
Including the zero-frequency contribution from
$i/(\omega+i0^+)$, we obtain the full dissipative conductivity,
\begin{align}
\operatorname{Re}\sigma(\omega)
&=\frac{\pi}{9\beta^2}\,\delta(\omega)
  +\frac{\omega}{48\pi}\coth\frac{\beta\omega}{4} \,.
\label{eq:free-Resigma}
\end{align}
This matches exactly with previous results \cite{Damle:1997rxu}. The Drude weight, defined by
$\operatorname{Re}\sigma\supset \mathcal{D}\,\delta(\omega)$, is
$\mathcal{D}=\pi/(9\beta^2)$. This is the ballistic (Drude) response of the free gas of particles and antiparticles and is exactly the result of the Boltzmann equation without a collision term. The regular part has the finite limit
\begin{align}
\lim_{\omega\to0}\operatorname{Re}\sigma_{\rm reg}(\omega)
=1/(12\pi\beta)\;.
\end{align}
This regular part in general, corresponds to the continuum is the creation of a particle--antiparticle pair at rest, each with energy $\omega/2$, weighted by the Bose factors $(1+n_B)^2-n_B^2=1+2n_B(\omega/2)=\coth(\beta\omega/4)$. In the presence of interactions the $\delta$-function broadens into a transport peak of width set by the collision rate, while its total weight is preserved \cite{Moore:2006qn}. 

For the free complex scalar, the neutral operator
$\phi^\dagger\phi$ has $\Delta=2$, while there is no neutral
$\Delta=1$ operator in $J\times J$. From the perspective of thermal Polyakov blocks, there are two distinct observations. First, the full DC
conductivity is divergent: the pole produces a zero-frequency
delta function. The condition $\Delta=1$ concerns a possible finite contribution
from an individual block; it does not exclude this ballistic
contribution. The distinction between the zero-frequency delta
function and the pair-production continuum is standard for
collisionless bosons; see \cite{Damle:1997rxu}.
Second, the regular part has a finite limit despite the absence
of a $\Delta=1$ exchange:
\begin{align}
\lim_{\omega\to0}
\operatorname{Re}\sigma_{\mathrm{reg}}(\omega)
=
\frac{1}{12\pi\beta}.
\end{align}
This limit cannot be obtained by taking the small-frequency
limit of the OPE term by term. Indeed, for $\omega>0$,
\begin{align}
\operatorname{Re}\sigma_{\mathrm{reg}}(\omega)
=
\frac{\omega}{48\pi}
+
\frac{\omega}{24\pi}
\frac{1}{e^{\beta\omega/2}-1}.
\end{align}
The second term is exponentially small at large real frequency,
yet approaches a nonzero constant at small frequency.
A large-frequency power expansion therefore does not, by itself,
determine this limit. Nevertheless, the tower of double-twist operators contributing to the dispersion relation recovers these exponentially suppressed terms.

\subsection{$O(N)$ at Large $N$}
\label{ONexample}
In this section, we consider the $O(N)$ model in large-$N$ in $3d$. It is well known that for finite $N$, this model is defined with a Landau-Ginzburg model with quartic coupling and it has the upper critical dimension four. In particular, this means that a possible definition of the $O(N)$ fixed point is as the infrared fixed point of the Lagrangian
which includes a vector field $\phi^I$ and the quartic potential, in the range $2 < d < 4$. And when $d=4$ this IR fixed point becomes the free theory.

When we go away from the $4$-dimensions this theory becomes strongly coupled and it becomes notoriously hard to study it. One way to simplify the problem is to take the $N \to \infty$ limit, where the Landau-Ginzburg action becomes
\begin{equation}\label{eq:LNlag}
	S=\int d^3x\left[
	\frac12(\partial_\mu\phi^I)^2+
	\frac12\sigma\phi^I\phi^I-
	\frac{N}{4u_0}(\sigma-r_0)^2\right],
\end{equation}
with the usual Hubbard--Stratonovich integration contour. The mass
parameter is tuned to criticality before taking the infrared scaling
limit. The disappearance of the quadratic auxiliary-field term in
that limit is distinct from the large-$N$ approximation, which makes the saddle-point treatment exact at leading order. At zero chemical potential the thermal saddle is translation
invariant, with $\langle\sigma\rangle_\beta=m_{\mathrm{th}}^2$.
For canonically normalized fundamental fields,
\begin{equation}\label{eq:ON-propagator}
	\langle\phi^I(x)\phi^J(0)\rangle_\beta
	=\delta^{IJ}g(x),\qquad
	g(\tau,y)=\frac{1}{4\pi}
	\sum_{p\in\mathbb Z}\frac{e^{-m_{\mathrm{th}}r_p}}{r_p},
	\qquad r_p^2=(\tau+p\beta)^2+y^2.
\end{equation}
The critically subtracted gap equation is
\begin{equation}\label{eq:ON-gap}
	-m_{\mathrm{th}}-
	\frac{2}{\beta}\log(1-e^{-\beta m_{\mathrm{th}}})=0,
	\qquad
	\beta m_{\mathrm{th}}
	=2\log\frac{1+\sqrt5}{2}.
\end{equation}
Thus the auxiliary-field expectation value is a mass squared, rather
than a mass. We retain $\beta$ in this example to make the dimensions
of the thermal quantities explicit. Choose one fixed $O(N)$ generator and define
\begin{equation}
	\mathcal J_\mu^{12}=\phi^1\partial_\mu\phi^2
	-\phi^2\partial_\mu\phi^1.
\end{equation}
There is no sum over generators in this definition. Wick contraction
at the saddle gives, at separated points,
\begin{equation}\label{eq:ON-exact-current}
	G^{\mu\nu}(x)
	=2\left[\partial^\mu g(x)\partial^\nu g(x)
	-g(x)\partial^\mu\partial^\nu g(x)\right]
	+O(N^{-1}).
\end{equation}
This implies that the clustering behaviour of the current correlator is given as 
\begin{align}
G^{ii}(\tau,y)
&\sim \frac{e^{-2m_{\rm th}y}}{4\pi\beta^2 y^2} \,,
\qquad y\gg\beta \,,\quad N=\infty \,.
\end{align}
Moreover, the zero-temperature normalization is
$C_{\mathcal J}=1/(8\pi^2)$. A different normalization of the
current rescales all the expressions below by its square. The spectrum of operators of the large-$N$ theory is listed as
\begin{equation}
\begin{aligned}
    &[\sigma^m]\quad\quad &&\Delta_{\sigma^m}=2m\;, \\
    &[\phi\phi]_{n,\ell}\quad &&\Delta_{[\phi\phi]_{n,\ell}}=1+2n+\ell\;,\\
    &[J^\mu J^\nu]_{n,\ell}\quad &&\Delta_{[J^\mu J^\nu]_{n,\ell}}=2+2n+\ell\;,
    \\
    &[J^\mu J_\mu]_{n,\ell}\quad &&\Delta_{[J^\mu J_\mu]_{n,\ell}}=4+2n+\ell\;,
    \end{aligned}
\end{equation}
where $\Delta_\phi=\frac{1}{2}$ and $\Delta_\mathcal{J}=2$ and the operators $[J^\mu J^\nu]$ have spin $\ell=2,4,\cdots$ and the operators $[J^\mu J_\mu]$ have spin $\ell=0,2,4,\cdots$. In the leading order in large-$N$, all double-twist operators with $n>0$ contribute as $O(1)$ thermal OPE coefficients $b_\mathcal{O}f_{\mathcal{J}\mathcal{J}\mathcal{O}}$, however they are degenerate with the $n=0$ operators therefore the kinematic factors encoded inside thermal Polyakov blocks of $[\phi\phi]_{0,\ell}$ are enough however we will include their OPE coefficients. The following operators contribute fully to the dispersion relation
\begin{align}
    \{\mathbf{1},[\sigma],[\phi\phi]_{n,\ell}\}\quad\quad \ell,n\in \mathbb Z^{\geq 0} \quad \text{and $l$ even}\;.
\end{align}
Although, $[\sigma^2]$ also contributes to the dispersion relation together with the conservation relations its contribution becomes a constant term in position space. Therefore we ignore it. Additionally, similar to the $U(1)$ current case, there are potentially partially contributing terms coming from double-trace-current operators, however the three-point functions of these contributions vanish due to conservation and allowed tensor structures as discussed in Section \ref{subsubsec:GFVF} therefore we are left with
\begin{align}
G_{\mathrm{dr}}^{\mathcal{R}}(\tau,y)
={}&
\frac{b_{\mathbf1}}{c_{\mathbf1}}
P_{\mathbf1}^{\mathcal{R}}(\tau,y)
+\frac{b_\sigma}{c_\sigma\beta^2}
P_\sigma^{\mathcal{R}}(\tau,y)
+\sum_{\substack{n,\ell\ge0\\ \ell\ \mathrm{even}}}\frac{b_{[\phi\phi]_{n,\ell}}}
{c_{[\phi\phi]_{n,\ell}}\beta^{2n+\ell+1}}
P_{[\phi\phi]_{n,\ell}}^{\mathcal{R}}(\tau,y)\;.
\label{eq:ON-current-dispersive}
\end{align}
We can directly transform the dispersion relation to momentum space using \eqref{eq:mom-K-def} and definition of momentum space thermal Polyakov blocks given in \eqref{eq:Polyakov-block-mom},
\begin{align}
\widetilde G_{\mathrm{dr}}^\mathcal{R}(\omega_n,k)
=&
\frac{b_{\mathbf 1}}{c_{\mathbf 1}}
\widetilde P_{\mathbf 1}^\mathcal{R}(\omega_n,k)
+\frac{b_\sigma}{c_\sigma\beta^2}
\widetilde P_\sigma^\mathcal{R}(\omega_n,k)+\sum_{\substack{m,\ell\ge0\\ \ell\ \mathrm{even}}}
\frac{b_{[\phi\phi]_{m,\ell}}}
{c_{[\phi\phi]_{m,\ell}}\beta^{2m+\ell+1}}
\widetilde P_{[\phi\phi]_{m,\ell}}^\mathcal{R}(\omega_n,k).
\label{eq:ON-current-dispersive-momentum}
\end{align}
Then we input the thermal OPE coefficients which can be computed by the CFT data which is available in the literature:
\begin{itemize}
    \item \textbf{Thermal one-point function of $\sigma$.}
    In the Hubbard--Stratonovich normalization used here,
    $\langle\sigma\rangle_\beta=m_{\mathrm{th}}^2$, where
    $m_{\mathrm{th}}$ follows from the critical large-$N$ gap
    equation \cite{Sachdev:1993pr,Katz:2014rla}.

    \item \textbf{Thermal one-point function of $\phi^I$.}
    $O(N)$ invariance of the thermal state implies
    $\langle\phi^I\rangle_\beta=0$.

    \item \textbf{Thermal one-point functions of $[\phi\phi]_{0,\ell}$.}
    The leading large-$N$ coefficients for all even spins
    $\ell\geq 2$ were computed by thermal inversion in
    \cite{Iliesiu:2018fao}.

    \item \textbf{Vacuum three-point function
    $\langle\mathcal J\mathcal J\sigma\rangle$.}
    The leading large-$N$ scalar exchange coefficient was computed
    from the scalar triangle with an external Hubbard--Stratonovich
    propagator in \cite{Katz:2014rla}.

    \item \textbf{Vacuum three-point functions
    $\langle\mathcal J\mathcal J[\phi\phi]_{0,\ell}\rangle$.}
    The free-boson generating function for the conserved-current
    tensor structures in three dimensions is given in
    \cite{Giombi:2011rz}.
\end{itemize}
However, this list is not complete. In order for us to reproduce the
exact correlator given in \eqref{eq:ON-exact-current}, we also need the
one-point and three-point function coefficients of the
$[\phi,\phi]_{n,\ell}$ operators for all $n>0$. The thermal inversion
formula of \cite{Iliesiu:2018fao} gives access to these families by
keeping subleading terms in the inversion of the scalar two-point
function. For the current correlator we also need the vacuum
three-point coefficients
$f_{\mathcal J\mathcal J[\phi,\phi]_{n,\ell}}^{(i)}$. To our
knowledge, a closed expression for these coefficients for general
$n$ and $\ell$ is unavailable. Individual coefficients can be
studied by computing vacuum diagrams in the $1/N$ expansion, as
was done for the thermal scalar in \cite{Katz:2014rla}, or by
isolating the corresponding exchange in a vacuum four-point
function.\footnote{Since we know the exact thermal correlator
\eqref{eq:ON-exact-current}, we can also project its short-distance
expansion onto \eqref{eq:JJtensorstruc} and extract the products
$b_{\mathcal O}f_{\mathcal J\mathcal J\mathcal O}^{(i)}/c_{\mathcal O}$.
At higher twist more operators can share the same dimension and spin,
and the projection gives a sum over these operators. This makes the
extraction of individual coefficients increasingly difficult.}

As a first step, we keep finitely many thermal Polyakov blocks in
\eqref{eq:ON-current-dispersive-momentum} and compute the conductivity
at large frequency. At $k=0$, each operator of dimension $\Delta$
contributes a power $(-i\omega)^{-\Delta}$ to the conductivity in
three dimensions. Keeping the identity, the thermal scalar $\sigma$
and the stress tensor gives, for positive real $\beta\omega\gg1$,
\begin{equation}\label{eq:ON-conductivity-UV}
    \sigma(\omega)
    \sim \frac{1}{16}
    -\frac{m_{\mathrm{th}}^2}{4\omega^2}
    +\frac{16i\zeta(3)}{5\pi(\beta\omega)^3}
    +O\!\left((\beta\omega)^{-5}\right).
\end{equation}
The gap equation \eqref{eq:ON-gap} cancels the term of order
$\omega^{-1}$, while the polynomial $[\sigma^2]$ block gives no
nonlocal contribution at order $\omega^{-4}$. The three terms
displayed in \eqref{eq:ON-conductivity-UV} agree with the analytic
continuation of Eq.~(C21) of \cite{Katz:2014rla}. The first
higher-twist data missing from the list above enter at order
$\omega^{-5}$.

We can check this next order directly. At $\Delta=5$, the leading-twist
spin-four current and the $(n,\ell)=(1,2)$ sector give the same power
of frequency. To distinguish them, we retain the angular dependence
of \eqref{eq:ON-exact-current} before taking $k=0$. The spin-two part
of the scalar propagator begins as
\begin{equation}
    \left.4\pi g(\tau,y)\right|_{\ell=2}
    =h_2r^2P_2(\tau/r)
    \left(1+\frac{m_{\mathrm{th}}^2r^2}{14}
    +O(m_{\mathrm{th}}^4r^4)\right),
    \qquad h_2=\frac{8\zeta(3)}{5\beta^3}.
\end{equation}
The factor $1/14$ follows from
$\partial^2[r^4P_2(\tau/r)]=14r^2P_2(\tau/r)$ and agrees with the
$n=1$, $\ell=2$ residue of the scalar inversion formula of
\cite{Iliesiu:2018fao}. In the current Wick contraction there are two
terms of order $m_{\mathrm{th}}^2h_2$. The leading spin-two harmonic
multiplies the $m_{\mathrm{th}}^2r/2$ term of the singular propagator,
and its first radial correction multiplies the $1/r$ singularity.
Including both terms and adding the spin-four contribution gives
\begin{equation}\label{eq:ON-conductivity-dim-five}
    \left.\sigma(\omega)\right|_{\Delta=5}
    =\frac{i}{\pi\omega^5}
    \left(96h_4-\frac87m_{\mathrm{th}}^2h_2\right),
\end{equation}
where $h_4$ is the coefficient of $r^4P_4(\tau/r)$ in $4\pi g$.
The first term comes from the leading-twist spin-four current and
the second from the dimension-five spin-two sector. Their sum agrees
with the expansion of the exact integral in Eq.~(C20) of
\cite{Katz:2014rla}, one order beyond the expansion displayed there.

The finite sum of blocks in \eqref{eq:ON-conductivity-UV} does not
give direct access to the small-frequency conductivity. In
particular, the gap equation removes the $\omega^{-1}$ term at large
frequency even though the exact conductivity has a Drude pole at
small frequency. To recover this pole from the momentum-space blocks
we have to resum the operator sum before taking the Kubo limit. We
can test this using the exact correlator to supply the weighted OPE
coefficients \eqref{eq:kzero-ope-coef} at all dimensions.

For the resummation we set $\beta=1$ and start on the positive
Euclidean frequency axis. Fourier transforming
\eqref{eq:ON-exact-current}, setting $k=0$ and including the
diamagnetic contact term, we obtain
\begin{equation}
    \sigma(i\omega_n)\sim
    -\frac12\sum_{\Delta}\frac{1}{\omega_n^\Delta}
    \sum_{\mathcal O:\,\Delta_{\mathcal O}=\Delta}a_{\mathcal O}^{ii}.
    \label{eq:ON-weighted-expansion}
\end{equation}
The identity and scalar give $a_{\mathbf 1}^{ii}=-1/8$ and
$a_{\sigma}^{ii}=-m_{\mathrm{th}}^2/2$. All remaining nonzero
coefficients occur at $\Delta=2j+3$ for $j\geq0$. At each such
dimension we find
\begin{align}
    \sum_{\mathcal O:\,\Delta_{\mathcal O}=2j+3}a_{\mathcal O}^{ii}
    &=
    \frac{4(-4)^j}{\pi}
    \Bigg[
    \frac{m_{\mathrm{th}}^{2j+3}}{(2j+1)(2j+3)}
    +\sum_{p=0}^{2j}\binom{2j}{p}m_{\mathrm{th}}^{2j-p}
    \Big\{
    2m_{\mathrm{th}}(p+1)!
    \operatorname{Li}_{p+2}(e^{-m_{\mathrm{th}}})
    \nonumber\\[-2pt]
    &\hspace{47mm}
    +(p+2)!\operatorname{Li}_{p+3}(e^{-m_{\mathrm{th}}})
    \Big\}
    \Bigg].
    \label{eq:ON-weighted-closed}
\end{align}
The sum over operators on the left is precisely the combination
visible to conductivity. In particular, its $j=1$ term includes
both exchanges in \eqref{eq:ON-conductivity-dim-five}.

The coefficients in \eqref{eq:ON-weighted-closed} grow factorially.
Nevertheless, their Borel sum can be computed analytically. After
removing the identity and scalar terms and multiplying the remaining
series by $\omega_n^2$, the Borel transform reads
\begin{equation}
    -\frac1\pi\int_0^{m_{\mathrm{th}}}dE\,
    (m_{\mathrm{th}}^2-E^2)\cos(2Et)
    -\frac2\pi\int_{m_{\mathrm{th}}}^{\infty}dE\,
    \frac{E^2-m_{\mathrm{th}}^2}{e^E-1}\cos(2Et).
\end{equation}
There are no singularities on the positive real Borel contour. The
Laplace integral of the cosine gives
$\omega_n/(\omega_n^2+4E^2)$. Restoring the first two terms and using
\eqref{eq:ON-gap}, we obtain
\begin{equation}\label{eq:ON-conductivity-resummed}
    \sigma(i\omega_n)
    =\frac{\omega_n^2+4m_{\mathrm{th}}^2}{4\pi\omega_n}
    \int_{m_{\mathrm{th}}}^{\infty}dE\,
    \frac{\coth(E/2)}{\omega_n^2+4E^2}.
\end{equation}
This agrees with the exact large-$N$ conductivity in Eq.~(C20) of
\cite{Katz:2014rla}. In the language of Section~\ref{subsec:arcs},
the Euclidean Borel sum followed by retarded continuation reproduces
the full zero-momentum response without a separate arc contribution.

We emphasize that the Borel resummation performed here is defined at
Euclidean frequencies, with the analytic continuation to real frequencies
performed only after resumming the operator tower. This differs from the
prescription employed for the $R$-current of $\mathcal{N}=4$ SYM in
Section~\ref{subsec:rcurrent}, where we first analytically continue the
large-frequency expansion and then perform the Borel resummation.
In the present case, the singularities of the Borel transform lie along
the imaginary axis and hence do not obstruct the integration contour along
the positive real axis. No additional arc contribution is therefore
required in this prescription, and the full conductivity is recovered
from the resummed operator tower alone. The distinction between the two
examples should thus be understood with the prescription dependence of
the decomposition into dispersive and arc contributions in mind.

After peforming the borel sum, we can now continue \eqref{eq:ON-conductivity-resummed} to real
frequency. The expansion for
$0<|\omega|<2m_{\mathrm{th}}$ is given as
\begin{align}
    \sigma_{O(N)}(\omega)
    =\frac{i\mathcal D}{\pi\omega}
    -i\left[
        0.0173171\,\beta\omega
        +0.00116928\,(\beta\omega)^3
        +O\!\left((\beta\omega)^5\right)
    \right],
    \label{eq:ON-drude-weight}
\end{align}
where $\frac{\beta\mathcal D}{\pi}=0.109722\ldots$. At the origin the retarded pole contributes
$\mathcal D\,\delta(\omega)$ to $\operatorname{Re}\sigma$, in the
convention of Section~\ref{sec:Kubo}. Both the Drude weight and the
regular terms agree with the small-frequency expansion of the exact
integral of \cite{Katz:2014rla}. At $N=\infty$ the thermally occupied
charged excitations have infinite lifetime and carry a ballistic
current. Away from the origin, absorption starts at the
pair-production threshold $|\omega|=2m_{\mathrm{th}}$. At large
finite $N$, collisions broaden the zero-frequency peak.

This example illustrates the role of resummation in the thermal
Polyakov-block expansion. A finite set of blocks gives the first
large-frequency corrections, while summing the full tower recovers
both the Drude weight and the regular response below threshold. Here
the exact saddle-point correlator supplied the higher-twist data
through their weighted sums. Once these sums are available, the
momentum-space expansion admits a direct analytic continuation to
real frequency. For this large-$N$ example the resummation therefore
gives access to transport without introducing a holographic model
for the continuation, a step used in \cite{Katz:2014rla} to study
the finite-$N$ Monte Carlo data.

\subsection{R-current of \texorpdfstring{$\mathcal N=4$}{N=4} SYM}
\label{subsec:rcurrent}

We illustrate the conductivity discussion of Section~\ref{sec:Kubo} using the retarded correlator of an \(SU(4)_R\) current in thermal \(\mathcal N=4\) SYM, in the planar and infinite-coupling limits. At zero spatial momentum, rotational invariance makes the spatial correlator proportional to \(\delta_{ij}\). We denote the common diagonal component for one suitably normalized \(R\)-symmetry generator by \(G_R(\omega)\). The correlator is known exactly \cite{Myers:2007we} and by introducing the dimensionless frequency
\[
\mathfrak w\equiv \frac{\omega}{2\pi T},
\]
it is given as
\begin{equation}
G_R(\omega)
=
-
\frac{N_c^2T^2}{8}
\left[
i\mathfrak w
+
\mathfrak w^2
\left(
\psi\!\left(\frac{1-i}{2}\mathfrak w\right)
+
\psi\!\left(-\frac{1+i}{2}\mathfrak w\right)
\right)
\right],
\label{eq:Rcurrent-exact}
\end{equation}
up to local contact terms. Holographically, this result follows by solving the equation for the bulk gauge field dual to the \(R\)-current in the AdS-Schwarzschild background, imposing infalling boundary conditions at the horizon, and evaluating the boundary response~\cite{Son:2002sd,Policastro:2002se}; see also~\cite{Teaney:2006nc,Caron-Huot:2006te} for the $R$-current spectral function. In the conventions of Section~\ref{sec:Kubo}, the complex conductivity is
\begin{equation}
\sigma(\omega)=\frac{G_R(\omega)}{i\omega},
\qquad
\operatorname{Re}\sigma(\omega)
=\frac{1}{\omega}\operatorname{Im}G_R(\omega).
\label{eq:Rcurrent-kubo}
\end{equation}
Thus the imaginary part of the correlator determines the dissipative conductivity; no additional imaginary-part operation is needed when defining the full complex conductivity. Expanding the exact result gives
\begin{equation}
\sigma(\omega)
=
\frac{N_c^2T}{16\pi}
\left[
1
-2i\gamma_E\mathfrak w
+\zeta(2)\mathfrak w^2
+\frac{\zeta(4)}{2}\mathfrak w^4
+\frac{i\zeta(5)}{2}\mathfrak w^5
-\frac{\zeta(6)}{4}\mathfrak w^6
+\cdots
\right] \, ,
\label{eq:Rcurrent-conductivity-exact}
\end{equation}
and
\begin{equation}
\sigma_{0}
=\lim_{\omega\to0}\operatorname{Re}\sigma(\omega)
=\frac{N_c^2T}{16\pi}
\, .
\end{equation}
In particular, the \(1/z\) poles of the two digamma functions must be included when taking the small-frequency limit.

We now compare this result with the thermal Polyakov-block decomposition. Using the momentum-space blocks derived above, the thermal contribution to the correlator can be expressed in terms of weighted OPE data. In the present example, the exact correlator determines the combinations of OPE coefficients and thermal one-point functions that occur in this zero-momentum channel. Its large-\(\mathfrak w\) expansion is
\begin{align}
G_R(\omega)
\sim
-
\frac{N_c^2T^2}{8}
\left[
\mathfrak w^2
\left(\log\frac{\mathfrak w^2}{2}-i\pi\right)
+
\sum_{m=1}^{\infty}
(-1)^{m+1}
\frac{2^{2m-1}B_{4m}}{m}\,
\mathfrak w^{\,2-4m}
\right],
\label{eq:Rcurrent-asymptotic}
\end{align}
for positive real frequency, with the displayed branch of the logarithm. The first term is the vacuum contribution. The inverse-power series gives the thermal OPE data relevant to this channel: the first correction has the scaling of stress-tensor exchange, while higher powers receive contributions with the scaling expected from multi-stress-tensor operators. The zero-momentum expansion fixes their weighted sums which were formally defined in \eqref{eq:kzero-ope-coef}; it does not by itself resolve every individual operator contribution.

The series in \eqref{eq:Rcurrent-asymptotic} is asymptotic. To resum it, define its Borel transform by
\[
\mathfrak w^{-(4m-2)}
\longmapsto
\frac{\xi^{4m-3}}{(4m-3)!}.
\]
Writing \(a=(1+i)/2\), the transform of the thermal series is
\begin{equation}
\mathcal B(\xi)
=
-\frac{N_c^2T^2}{8\xi^3}
\left[
4
-2(a\xi)^3
\left(
\frac{\cos(a\xi)}{\sin^3(a\xi)}
+
\frac{\cosh(a\xi)}{\sinh^3(a\xi)}
\right)
\right].
\label{eq:Rcurrent-borel}
\end{equation}
The Borel transform has third-order poles at
\begin{align}
\xi_n=\pi n(\pm1\pm i),
\qquad n\in\mathbb Z_{>0}\,.
\end{align}
Since $G_R(i\omega_n)=\int_0^\infty dt\,e^{-\omega_n t}\,G_R(t)$, the Borel
transform of the Euclidean large-frequency expansion is, up to normalization
and contact terms, the real-time retarded correlator at zero spatial momentum. The above poles therefore correspond to complex-time
singularities at $t_n=n\beta(\pm1\pm i)/2$, which we identify with the
bouncing singularities and their repetitions
\cite{Afkhami-Jeddi:2025wra}.

Unlike in Section~\ref{ONexample}, here we perform the Borel resummation
after analytically continuing the OPE expansion to real frequencies. The
Laplace integral of $\mathcal B$ along the positive real $\xi$ axis, together
with the vacuum term, defines the dispersive contribution $G_{\rm dr}(\omega)$
for positive real $\mathfrak w$. The two prescriptions are related by a rotation of the Borel integration
contour, which crosses the poles at $\xi_n=\pi n(1-i)$. The corresponding
residues give precisely the arc contribution,
\begin{align}
G_{\rm arc}(\omega)
&=2\pi i\sum_{n=1}^{\infty}
\underset{\xi=\pi n(1-i)}{\operatorname{Res}}
\left[e^{-\mathfrak w\xi}\mathcal B(\xi)\right]
\nonumber\\
&=\frac{N_c^2T^2}{8}
\frac{2\pi i\,\mathfrak w^2}
{e^{\pi(1-i)\mathfrak w}-1}.
\label{eq:Rcurrent-arc}
\end{align}
Adding this contribution to the Borel-resummed dispersive part,
\begin{equation}
G_R(\omega)=G_{\rm dr}(\omega)+G_{\rm arc}(\omega),
\label{eq:Rcurrent-split}
\end{equation}
we recover the exact correlator \eqref{eq:Rcurrent-exact}.
The arc is thus determined by the singularity structure of the Borel
transform rather than by comparison with the exact correlator.

This computation also provides a momentum-space realization of the
spurious arc contributions discussed in Section~\ref{subsec:arcs}.
At zero spatial momentum, the sum over operators within each thermal
image develops third-order poles at the bouncing singularities. The single-image correlator is regular at these points, so the remainder must
contain poles that cancel them, and summing over thermal images reproduces the
structure of \eqref{eq:arcTotal}. At Matsubara frequencies, the Fourier
transform of this position-space remainder is the real part of
\eqref{eq:Rcurrent-arc} evaluated at $\mathfrak w=\omega_n/(2\pi T)$; the full
expression \eqref{eq:Rcurrent-arc} arises when the resummation is instead
performed at real frequency. In both cases the sum over $n$ runs over the
repetitions of the bouncing singularity, and the exponential suppression at
large frequency follows from their finite distance from the origin.

To see how the two pieces enter the Kubo limit, let
\[
\sigma_0\equiv\frac{N_c^2T}{16\pi},
\qquad
\sigma_{\mathrm{dr}}(\omega)\equiv\frac{G_{\mathrm{dr}}(\omega)}{i\omega},
\qquad
\sigma_{\mathrm{arc}}(\omega)\equiv\frac{G_{\mathrm{arc}}(\omega)}{i\omega}.
\]
Equation~\eqref{eq:Rcurrent-arc} gives
\begin{equation}
\sigma_{\mathrm{arc}}(\omega)
=
\sigma_0\,
\frac{2\pi\mathfrak w}
{e^{\pi(1-i)\mathfrak w}-1}
\quad\Longrightarrow\quad
\lim_{\omega\to0}\sigma_{\mathrm{arc}}(\omega)
=\sigma_0(1+i).
\label{eq:Rcurrent-sigma-arc}
\end{equation}
Subtracting this from the exact conductivity yields
\begin{equation}
\lim_{\omega\to0}\sigma_{\mathrm{dr}}(\omega)
=-i\sigma_0,
\qquad
\lim_{\omega\to0}
\bigl(\sigma_{\mathrm{dr}}+\sigma_{\mathrm{arc}}\bigr)
=\sigma_0.
\label{eq:Rcurrent-sigma-split}
\end{equation}
Consequently, in this decomposition,
\[
\lim_{\omega\to0}\operatorname{Re}\sigma_{\mathrm{dr}}=0,
\qquad
\lim_{\omega\to0}\operatorname{Re}\sigma_{\mathrm{arc}}=\sigma_0.
\]
The arc supplies the full dissipative DC conductivity, while its imaginary contribution cancels that of the dispersive part. 
The two pieces are prescription-dependent components of the reconstruction, rather than independently physical conductivities. In the Euclidean prescription of Section~\ref{ONexample}, the Borel sum reproduces the exact correlator on the imaginary frequency axis without a remainder, and the full conductivity is then carried by the resummed operator tower. This example shows how a nonzero conductivity can arise even though the thermal OPE contains no operator of dimension \(\Delta=1\): an exponentially suppressed contribution at large frequency can remain essential when the reconstructed correlator is continued to small frequency.

\newpage
\acknowledgments

We are particularly grateful to Mukund Rangamani, Enrico Marchetto,
and Giulia Fardelli for insightful discussions.
WK and EP are supported by the European Research Council (ERC) under
the Consolidator Grant BrokenSymmetries (ERC-2021-CoG, grant agreement
No.~101044226). DB, WK, and EP acknowledge support from the German
Research Foundation (DFG) under Germany's Excellence Strategy --
EXC 2121 Quantum Universe -- 390833306. DB also acknowledges the support from KU Leuven grants iBOF-21-084 and C16/25/010.


\paragraph{Note added:}
While this manuscript was being finalized, the preprint~\cite{Ratcliffe:2026fux}
appeared, which also relates transport coefficients to the thermal OPE. Our analysis is based on thermal Polyakov blocks and the associated dispersion relation for conserved
currents, at arbitrary separation and momentum,  whereas~\cite{Ratcliffe:2026fux}
reconstructs the retarded correlator at zero spatial momentum from the
large-frequency expansion and focuses on the shear viscosity. The overlap is
limited to the observation, used in Section~\ref{subsec:rcurrent}, that the Borel
transform of the Euclidean large-frequency expansion is the real-time retarded
correlator.

\appendix
\section{Conformal blocks for all representations}
\label{app:OPEforallRep}
In this section, we will start by explicitly writing the thermal OPE blocks for different representations after stripping off the unit vactors defined in \eqref{eq:irrepGdecomp}. Than, we explicitly give the coefficients of these thermal OPE blocks after expanding the Gegenbauer polynomials as defined in \eqref{eq:schematic-t-vector}.

Starting from \eqref{eq:currentOPE} we obtain the following thermal OPE blocks,
\begin{align}
F_{\mathcal O}^{00}
={}&\mathcal N_{J}r^{\Delta_{\mathcal O}-2\Delta_{\mathcal J}}
\Bigg[
(f_1+f_2\eta^2)C_J^{(\nu)}(\eta)\nonumber\\
&+\frac{f_3}{J}
\Big(
4\nu\eta(1-\eta^2)C_{J-1}^{(\nu+1)}(\eta)
+2J\eta^2 C_J^{(\nu)}(\eta)
\Big)\nonumber\\
&+\frac{f_4}{J(J-1)}
\Big(
2\nu(2J-3)\eta(1-\eta^2)
C_{J-1}^{(\nu+1)}(\eta)\nonumber\\
&\quad+4(\nu)_2(1-\eta^2)^2
C_{J-2}^{(\nu+2)}(\eta)
+J\big(1+(J-2)\eta^2\big)
C_J^{(\nu)}(\eta)
\Big)
\Bigg].\\
F_{\mathcal O}^{ii}
={}&\mathcal N_J r^{\Delta_{\mathcal O}-2\Delta_{\mathcal J}}
\Bigg[
\big((d-1)f_1+f_2(1-\eta^2)\big)
C_J^{(\nu)}(\eta)
\nonumber\\
&+\frac{f_3}{J}
\Big(
-4\nu\eta(1-\eta^2)C_{J-1}^{(\nu+1)}(\eta)
+2J(1-\eta^2)C_J^{(\nu)}(\eta)
\Big)
\nonumber\\
&+\frac{f_4}{J(J-1)}
\Big(
-2\nu\eta\big[d-1+(2J-3)(1-\eta^2)\big]
C_{J-1}^{(\nu+1)}(\eta)
\nonumber\\
&\quad+4(\nu)_2\eta^2(1-\eta^2)
C_{J-2}^{(\nu+2)}(\eta)
+J\big[d-1+(J-2)(1-\eta^2)\big]
C_J^{(\nu)}(\eta)
\Big)
\Bigg].\\
F_{\mathcal O}^{0i}
={}&\mathcal N_J r^{\Delta_{\mathcal O}-2\Delta_{\mathcal J}}
\sqrt{1-\eta^2}
\Bigg[
f_2\eta C_J^{(\nu)}(\eta)
+\frac{f_3}{J}
\Big(
2\nu(1-2\eta^2)C_{J-1}^{(\nu+1)}(\eta)
+2J\eta C_J^{(\nu)}(\eta)
\Big)
\nonumber\\
&+\frac{f_4}{J(J-1)}
\Big(
2\nu\big[J-1-(2J-3)\eta^2\big]
C_{J-1}^{(\nu+1)}(\eta)
\nonumber\\
&\hspace{30mm}
-4(\nu)_2\eta(1-\eta^2)
C_{J-2}^{(\nu+2)}(\eta)
+J(J-2)\eta C_J^{(\nu)}(\eta)
\Big)
\Bigg].
\\
F_{\mathcal O}^{(ij)}
={}&\mathcal N_J r^{\Delta_{\mathcal O}-2\Delta_{\mathcal J}}
(1-\eta^2)
\Bigg[
f_2C_J^{(\nu)}(\eta)
+\frac{f_3}{J}
\Big(
-4\nu\eta C_{J-1}^{(\nu+1)}(\eta)
+2JC_J^{(\nu)}(\eta)
\Big)
\nonumber\\
&+\frac{f_4}{J(J-1)}
\Big(
-2\nu(2J-3)\eta C_{J-1}^{(\nu+1)}(\eta)
+4(\nu)_2\eta^2C_{J-2}^{(\nu+2)}(\eta)
+J(J-2)C_J^{(\nu)}(\eta)
\Big)
\Bigg].
\end{align}
Moreover, starting from the thermal OPE blocks given in \eqref{eq:currentOPEblock}, the coefficients $A_n^{\mathcal R}$ are obtained by expanding the
thermal OPE blocks in powers of $\tau/r$ and if we are particularly considering t-channel than  $\tau_t/r_t$. These coefficients first appear in the $t$-channel expansion
\eqref{eq:schematicExp-tchannel}. For even $J\geq 2$, we first define the coefficients of the Gegenbauer polynomial by
\begin{equation}
    C_J^{(\nu)}(\eta)
    =
    \sum_{k=0}^{J} c_k\eta^k,
    \qquad
    c_k=
    \begin{cases}
        \displaystyle
        \frac{
            (-1)^{(J-k)/2}2^k
            (\nu)_{(J+k)/2}
        }{
            \left(\frac{J-k}{2}\right)!\,k!
        },
        & 0\leq k\leq J,\quad k\ \text{even},
        \\[8pt]
        0,
        & \text{otherwise}.
    \end{cases}\label{eq:expGegenbauer}
\end{equation}
In particular, $c_k=0$ for $k<0$ and $k>J$. Using these coefficients we can explicitly define the coefficients in \eqref{eq:schematicExp-tchannel}.

For $\mathcal R=00,ii,(ij)$, the coefficients in the $00$
representation are
\begin{align}
    A_n^{00}
    =\mathcal N_J\Bigg[
    &\left(f_1+\frac{f_4}{J-1}\right)c_{2n}
    +\left(f_2+2f_3+\frac{J-2}{J-1}f_4\right)c_{2n-2}
    \nonumber\\
    &+\left(
        \frac{2f_3}{J}
        +\frac{(2J-3)f_4}{J(J-1)}
    \right)
    \left[2n\,c_{2n}-(2n-2)c_{2n-2}\right]
    \nonumber\\
    &+\frac{f_4}{J(J-1)}
    \left[
        (2n+2)(2n+1)c_{2n+2}
        -2(2n)(2n-1)c_{2n}
        +(2n-2)(2n-3)c_{2n-2}
    \right]
    \Bigg].
\end{align}
For the spatial-trace representation, they are
\begin{align}
    A_n^{ii}
    =\mathcal N_J\Bigg[
    &\left[
        (d-1)f_1+f_2+2f_3
        +\frac{J+d-3}{J-1}f_4
    \right]c_{2n}
   -\left(
        f_2+2f_3+\frac{J-2}{J-1}f_4
    \right)c_{2n-2}
    \nonumber\\
    &-\left[
        \frac{2f_3}{J}
        +\frac{(2J+d-4)f_4}{J(J-1)}
    \right]2n\,c_{2n}
    +\left[
        \frac{2f_3}{J}
        +\frac{(2J-3)f_4}{J(J-1)}
    \right](2n-2)c_{2n-2}
    \nonumber\\
    &+\frac{f_4}{J(J-1)}
    \left[
        2n(2n-1)c_{2n}
        -(2n-2)(2n-3)c_{2n-2}
    \right]
    \Bigg].
\end{align}
For the symmetric-traceless tensor representation, they are
\begin{align}
    A_n^{(ij)}
    =\mathcal N_J\Bigg[
    &\left(
        f_2+2f_3+\frac{J-2}{J-1}f_4
    \right)(c_{2n}-c_{2n-2})
   -\left(
        \frac{2f_3}{J}+\frac{(2J-3)f_4}{J(J-1)}
    \right)
    \left[2n\,c_{2n}-(2n-2)c_{2n-2}\right]
    \nonumber\\
    &+\frac{f_4}{J(J-1)}
    \left[
        2n(2n-1)c_{2n}
        -(2n-2)(2n-3)c_{2n-2}
    \right]
    \Bigg].
\end{align}
For the vector representation, the coefficients are
\begin{align}
    A_n^{0i}
    =\mathcal N_J\Bigg[
    &\left(
        f_2+2f_3+\frac{J-2}{J-1}f_4
    \right)c_{2n}
   +\left(
        \frac{f_3}{J}+\frac{f_4}{J}
    \right)(2n+2)c_{2n+2}
    -\left(
        \frac{2f_3}{J}
        +\frac{(2J-3)f_4}{J(J-1)}
    \right)2n\,c_{2n}
    \nonumber\\
    &-\frac{f_4}{J(J-1)}
    \left[
        (2n+2)(2n+1)c_{2n+2}
        -2n(2n-1)c_{2n}
    \right]
    \Bigg].
\end{align}
For $J=0$, only the structures proportional to $f_1$ and $f_2$
are present. The nonzero coefficients are 
\begin{gather}
    A_0^{00}=f_1, \qquad A_1^{00}=f_2, \qquad
    A_0^{ii}=(d-1)f_1+f_2, \qquad A_1^{ii}=-f_2,
    \nonumber\\
    A_0^{(ij)}=f_2, \qquad A_1^{(ij)}=-f_2, \qquad A_0^{0i}=f_2.
\end{gather}

\section{Sum rules at zero spatial separation}
\label{sec:sumrules}

In this appendix, we derive sum rules for the thermal data entering the current-current correlator by imposing the KMS condition directly on the conformal block expansion. This closely follows the analysis of \cite{Marchetto:2023xap} for external scalars, and we will point out along the way where the spinning case differs.

We would like to implement the constraint of KMS on the thermal data by taking derivatives of the conformal block expansion evaluated at the crossing symmetric point $(\tau,y)=\left(\frac12,0\right)$. Since each channel $G^{\mathcal R}$ is either even or odd under $\tau\to1-\tau$, see \eqref{eq:currentKMSeven} and \eqref{eq:currentKMSodd}, half of its derivatives at this point vanish identically,
\begin{equation}\label{eq:sumrulederivatives}
    \frac{\partial^n}{\partial \tau^n}\frac{\partial^\ell}{\partial y^\ell}G^\mathcal{R}(\tau,y)\Big|_{(\tau,y)=\left(\frac12,0\right)}=0\;,
\end{equation}
with $n$ odd for the KMS-even channels $G^{00}$, $G^{ii}$, $G^{(ij)}$ and $n$ even for the KMS-odd channel $G^{0i}$. Inserting the block expansion \eqref{eq:currentOPE}, which converges at this point, each such condition becomes a sum rule on the thermal data. For the following we restrict to zero spatial separation, i.e. to the lowest non-trivial order in $y$ in each channel.

At $y=0$ we have $r=\tau$ and $\eta=1$, so the Gegenbauer polynomials in the blocks reduce to numbers and each block collapses to a single power of $\tau$. The information about the spin of the exchanged operator is then entirely contained in the coefficient, and it is natural to collect all operators with the same dimension inside the weighted OPE coefficient defined in $a^{\mathcal R}_\Delta$ which is defined in \eqref{eq:zeroYreducedcoefficients}. Each derivative in $\tau$ then acts on a pure power, and using
\begin{align}
    \frac{\partial^n}{\partial\tau^n}\tau^{p}\Big|_{\tau=1/2}=n!\,\binom{p}{n}\,2^{n-p}
\end{align}
the sum rules take the form of a weighted sum over dimensions with a binomial weight.

The main difference between the channels lies in their behavior at small $y$. For the two singlets the correlator is non-vanishing at $y=0$. For the vector and the tensor, the structures in \eqref{eq:irrepGdecomp} are built from the normalized vector $n^\mu$. Since the correlator itself is regular at $y=0$, the corresponding scalar functions must vanish there, and the block expansion comes with an overall factor of $y$ and $y^2$, respectively. We can write all four channels at once as
\begin{align}\label{eq:smallyexpansion}
    G^{\mathcal R}(\tau,y)=y^{\delta_{\mathcal R}}\sum_\Delta a^{\mathcal R}_\Delta\,\tau^{\Delta-2\Delta_{\mathcal J}-\delta_{\mathcal R}}+O\big(y^{\delta_{\mathcal R}+2}\big)\;,\qquad
    \delta_{\mathcal R}=\begin{cases}0\;, & \mathcal R=00,\,ii\;,\\ 1\;, & \mathcal R=0i\;,\\ 2\;, & \mathcal R=(ij)\;,\end{cases}
\end{align}
so the first non-trivial $y$-derivative is shifted up by $\delta_{\mathcal R}$. By dimensional analysis, the power of $\tau$, and hence the argument of the binomial, is shifted down by the same amount. Combined with the parity under KMS, the lowest non-trivial sum rules come from $(n,\ell)=(1,0)$ for the singlets, $(0,1)$ for the vector and $(1,2)$ for the tensor. The vector sum rule at $n=0$ simply states that $\partial_yG^{0i}$ vanishes at $\tau=\frac12$. In general we obtain
\begin{equation}\label{eq:sumrules}
    \sum_\Delta a^{\mathcal R}_\Delta \,2^{-\Delta}\binom{\Delta-2\Delta_{\mathcal{J}}-\delta_{\mathcal R}}{n}=0\;, \qquad
    \begin{cases} n=1,3,5,\ldots\;, & \mathcal R=00,\,ii,\,(ij)\;,\\ n=0,2,4,\ldots\;, & \mathcal R=0i\;,\end{cases}
\end{equation}
where the coefficients are
\begin{align}\label{eq:sumrulecoeffs}
    \begin{split}
        a^{00}_\Delta &= \sum_\mathcal{O}\frac{b_\mathcal{O}}{c_\mathcal{O}} B_J\left(f_1+f_2+2f_3+f_4\right)\;,\\
        a^{ii}_\Delta &= \sum_\mathcal{O}\frac{b_\mathcal{O}}{c_\mathcal{O}}B_J\left((d-1)f_1-f_4\right)\;,\\
        a^{0i}_\Delta &= \sum_\mathcal{O}\frac{b_\mathcal{O}}{c_\mathcal{O}}B_J\left(f_2+\frac{d-J}{d-1}f_3-\frac{J-2}{d-1}f_4 \right)\;,\\
        a^{(ij)}_\Delta &= \sum_\mathcal{O}\frac{b_\mathcal{O}}{c_\mathcal{O}}B_J\left(f_2-\frac{2(J-1)}{d-1}f_3+\frac{(J-2)(J-3)}{(d-1)(d+1)}f_4 \right)\;,
    \end{split}
\end{align}
with
\begin{equation}
    B_J\equiv\mathcal N_J\,C_J^{(\nu)}(1)=\frac{(2\nu)_J}{2^J(\nu)_J}\;.
\end{equation}
 For the singlets, the sum rules are identical to the scalar case \cite{Marchetto:2023xap}, except for the weighting within $a^{\mathcal R}_\Delta$.

As in the scalar case, operators with the same dimension but different spin all contribute to the same $a^{\mathcal R}_\Delta$. At zero spatial separation the exchanged operator is probed along a line, $\eta=1$, so its spin is invisible. An external scalar is blind to this, and the sum rules of \cite{Marchetto:2023xap} only constrain one combination of the thermal data at each dimension. For external currents, however, the exchanged operator couples to the different components of the currents through different tensor structures. Each channel in \eqref{eq:sumrulecoeffs} therefore weights the contributions with a different, spin-dependent combination of the three-point coefficients $f_i$. Together with the conservation relations \eqref{eq:spin2relations}, the four families of sum rules can therefore a priori disentangle the contributions of operators with the same dimension but different spin.

We can test the sum rules in theories where the thermal correlator is known exactly. We do this for the generalized free vector field (GFVF) with $\Delta_V=\Delta_{\mathcal{J}}=3$ and for the $U(1)$ current of the free complex scalar, both in $d=4$, which are discussed in detail in Sections \ref{subsubsec:GFVF} and \ref{u1current}. For the GFVF, the thermal correlator follows from summing the zero-temperature result over images. For the complex scalar, it follows from Wick contractions with the thermal propagator.

\begin{figure}[h!]
    \centering
    \includegraphics[width=\textwidth]{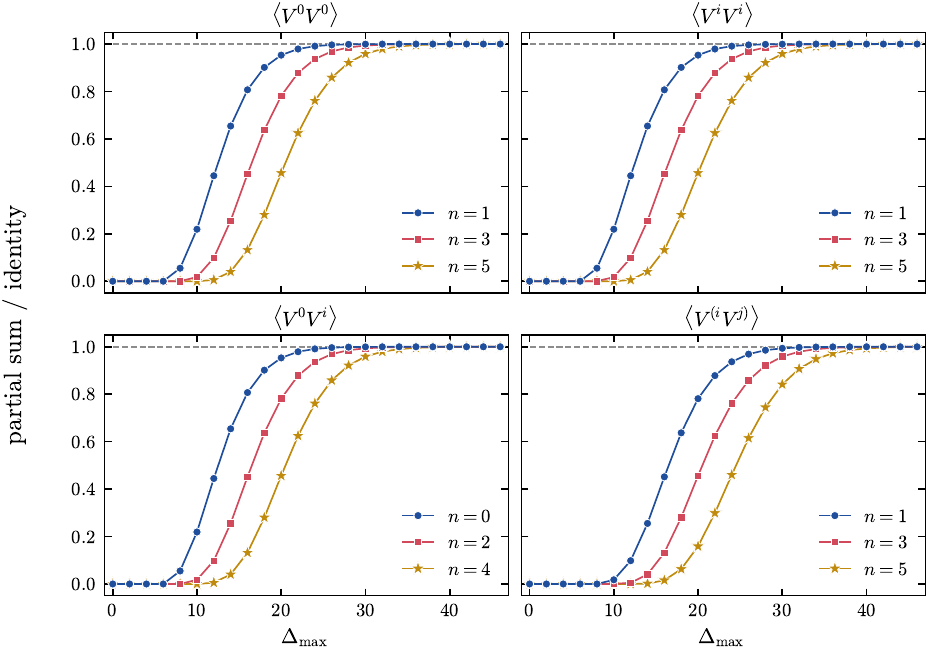}
    \caption{Test of the sum rules \eqref{eq:sumruletest} for GFVF in $d=4$ with $\Delta_V=\Delta_{\mathcal{J}}=3$. We plot the partial sum including operators with dimensions $\Delta\leq \Delta_{\text{max}}$ (right hand side of \eqref{eq:sumruletest}) normalized by the identity contribution (left hand side of \eqref{eq:sumruletest}) for three different $n$. All sum rules converge to $1$ (dashed line) in every channel.}
    \label{fig:sumrules_gfvf}
\end{figure}

\begin{figure}[h!]
    \centering
    \includegraphics[width=\textwidth]{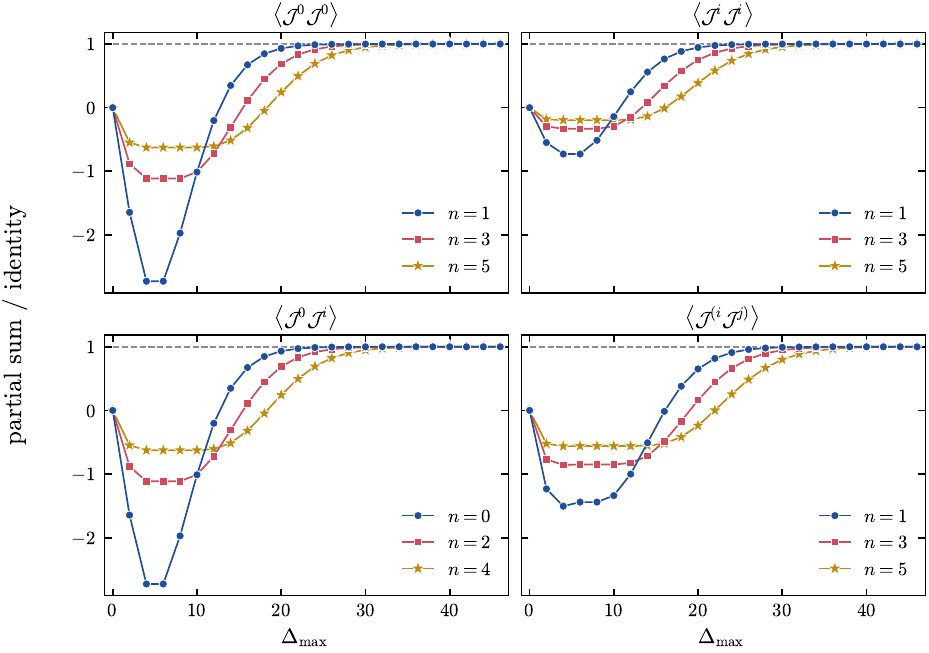}
    \caption{Test of the sum rules \eqref{eq:sumruletest} for the complex free scalar in $d=4$. We plot the partial sum including operators with dimensions $\Delta\leq \Delta_{\text{max}}$ (right hand side of \eqref{eq:sumruletest}) normalized by the identity contribution (left hand side of \eqref{eq:sumruletest}) for three different $n$. All sum rules converge to $1$ (dashed line) in every channel.}
    \label{fig:sumrules_free_scalar}
\end{figure}

To test the sum rules, we move the identity contribution to one side, and on the other side sum up the contributions of the remaining operators, ordered by dimension,
\begin{align}\label{eq:sumruletest}
    -\,a^{\mathcal R}_0\binom{-2\Delta_{\mathcal J}-\delta_{\mathcal R}}{n}=\sum_{0<\Delta\leq\Delta_{\max}} a^{\mathcal R}_\Delta \,2^{-\Delta}\binom{\Delta-2\Delta_{\mathcal{J}}-\delta_{\mathcal R}}{n}\;,
\end{align}
where the coefficients $a^{\mathcal R}_\Delta$ are extracted from the expansion of the exact correlators \eqref{eq:GFVFchannels} and \eqref{eq:current-cor-free} around $\tau=0$. Plotting the right-hand side, normalized by the identity contribution, as a function of $\Delta_{\max}$, we can see the partial sums converge towards the identity contribution, see Figures \ref{fig:sumrules_gfvf} and \ref{fig:sumrules_free_scalar}.

 The two examples behave quite differently at small $\Delta_{\max}$, which reflects the different operator content of the $\mathcal J\times\mathcal J$ OPE. In the GFVF the vector $V^\mu$ itself is the lowest-dimension operator, and apart from the identity only the double traces $[VV]_{n,J}$ appear in the OPE, all with dimension $\Delta\geq 2\Delta_{V}=6$. At $\Delta=2\Delta_{V}$ the binomial weight in \eqref{eq:sumruletest} vanishes for the singlet and tensor sum rules, and the corresponding coefficient vanishes in the vector channel, so the first non-trivial contribution enters at $\Delta=8$ ($\Delta=10$ for the tensor channel). From there on all contributions have the same sign, and the partial sums increase monotonically towards the identity contribution, see Figure \ref{fig:sumrules_gfvf}. For the free complex scalar, on the other hand, the OPE also contains operators with dimension below $2\Delta_{\mathcal J}$, such as $\phi^\dagger\phi$ at $\Delta=2$ and the stress tensor at $\Delta=4$. For $\Delta<2\Delta_{\mathcal J}+\delta_{\mathcal R}$ the binomial in \eqref{eq:sumruletest} has the same sign as the one multiplying the identity, so these light operators contribute with the opposite sign. As a result the partial sums first become negative before the double-trace contributions above $2\Delta_{\mathcal J}$ bring them back up to the identity contribution, see Figure \ref{fig:sumrules_free_scalar}.

In both theories, the sum rules for the lowest $n$ are satisfied to within $1\%$ once $\Delta_{\max}\approx 26$ in the singlet and vector channels, while the tensor channel requires $\Delta_{\max}\approx 30$. Since operators with the same dimension are collected into a single coefficient $a^{\mathcal R}_\Delta$, this corresponds to including around ten distinct dimensions in the GFVF and around twelve in the complex scalar. The higher sum rules converge more slowly, as their binomial weights grow faster with $\Delta$. Overall the convergence is slower than for external scalars \cite{Marchetto:2023xap}. This is expected, since the external dimension $\Delta_{\mathcal J}=d-1$ is already quite high: the coefficients $a^{\mathcal R}_\Delta$ grow polynomially with $\Delta$ (for the GFVF one finds $a^{\mathcal R}_\Delta\sim\Delta^{2\Delta_{\mathcal J}-1}$ directly from the image sum), so the suppression by $2^{-\Delta}$ only takes over at comparatively large $\Delta$. We leave a further numerical exploitation of these sum rules, for example to bound the thermal data of the low-lying operators, to future work.

\section{Reconstructing the free-scalar $00$ correlator}
\label{app:free-scalar-00}
We set $\beta=1$ and normalize the scalar propagator canonically as
$\langle\phi(x)\phi^\dagger(0)\rangle_0=1/(4\pi^2x^2)$, with the unit-charge current \eqref{eq:U1current}, so that $C_J=1/(4\pi^4)$. Every quantity below is related to the one computed with $\langle\phi\phi^\dagger\rangle_0=1/x^2$ and $\mathcal J_\mu=\frac{i}{\sqrt2}(\phi^\dagger\partial_\mu\phi-\partial_\mu\phi^\dagger\phi)$ by an overall factor $1/(8\pi^4)$ in the current two-point function.

We compute the full dispersion relation \eqref{eq:free-R-polyakovdecomp} in the density-density representation,
\begin{equation}
G_{\mathrm{dr}}^{00}
=
\frac{b_{\mathbf 1}}{c_{\mathbf 1}}
P_{\mathbf 1}^{00}(\tau,y)
+\frac{b_{[\phi\phi]_{0,0}}}
{c_{[\phi\phi]_{0,0}}}
P_{[\phi\phi]_{0,0}}^{00}(\tau,y)+\frac{b_T}
{c_T}
P_T^{00}(\tau,y)
+\mathcal S^{00},\label{eq:free-disp}
\end{equation}
where $T=[\phi\phi]_{0,2}$ and $\mathcal S^{00}$ denotes the remaining contributions in \eqref{eq:free-R-polyakovdecomp}, namely the infinite sum over the double-twist operators with $J\geq4$. All image sums are expressed through the Epstein--Hurwitz $\zeta$-function $\zeta_{\rm EH}(q;\tau,y)=\sum_{m}r_m^{-2q}$ defined in \eqref{eq:EHdefiniton}. In $d=4$ only positive integer $q$ appear, and these follow from the $q=1$ function by differentiation,
\begin{equation}
\zeta_{\rm EH}(1;\tau,y)
=
\frac{\pi\sinh(2\pi y)}
{y[\cosh(2\pi y)-\cos(2\pi\tau)]},
\qquad
\zeta_{\rm EH}(q+1;\tau,y)=-\frac{1}{2qy}\,\partial_y\, \zeta_{\rm EH}(q;\tau,y).
\label{eq:EH-integer}
\end{equation}
The first relation is \eqref{eq:EHZeta_AnalyticContinuation} at $q=1$ with the Bessel sum performed, and in particular the thermal propagator is $g=\zeta_{\rm EH}(1;\tau,y)/(4\pi^2)$.
Using \eqref{eq:polyakovScalars} for the two scalars and the general expression for the spin-two operator, the three low-lying Polyakov blocks in \eqref{eq:free-disp} are
\begin{align}
P_{\mathbf 1}^{00}(\tau,y)
&=\frac{1}{8\pi^4}\Big[-2\,\zeta_{\rm EH}(3;\tau,y)+4y^2\,\zeta_{\rm EH}(4;\tau,y)\Big],
\\
P_{[\phi\phi]_{0,0}}^{00}(\tau,y)
&=\frac{1}{32\pi^6}\Big[-6\,\zeta_{\rm EH}(2;\tau,y)+8y^2\,\zeta_{\rm EH}(3;\tau,y)\Big],
\\
P_T^{00}(\tau,y)
&=\frac{1}{32\pi^6}\Big[-96\,\zeta_{\rm EH}(1;\tau,y)+144y^2\,\zeta_{\rm EH}(2;\tau,y)-64y^4\,\zeta_{\rm EH}(3;\tau,y)\Big],
\end{align}
corresponding to $\frac{\Delta_{\mathcal O}}{2}-\Delta_{\mathcal J}=-3,-2,-1$ respectively, with the three-point coefficients given below.

To fix the normalization of the bilinears, we use a null polarization
$z^2=0$ and define the $\phi\phi$ double-twist operators as
\begin{equation}
\mathcal O_J(x,z)
=
\sum_{p=0}^{J}
(-1)^p\binom{J}{p}^{2}
:\!(z\cdot\partial)^p\phi^\dagger(x)\,
(z\cdot\partial)^{J-p}\phi(x)\!:.
\end{equation}
Thermal and vacuum Wick contractions give the one-point coefficients and the two-point normalizations,
\begin{equation}
c_J=\frac{2^J(2J)!}{16\pi^4},
\qquad
b_J=
\frac{2^{J+1}}{4\pi^2}\frac{(2J)!}{J!}\zeta(J+2),
\qquad
\frac{b_J}{c_J}=\frac{8\pi^2\zeta(J+2)}{J!}.
\end{equation}
In particular, $\frac{b_{[\phi\phi]_{0,0}}}
{c_{[\phi\phi]_{0,0}}}=8\pi^2\zeta(2)=\frac{4\pi^4}{3}$ and
$\frac{b_T}{c_T}=4\pi^2\zeta(4)=\frac{2\pi^6}{45}$.
In the OPE tensor basis of the main text, vacuum Wick contractions together with the conservation equations give the three-point coefficients
\begin{equation}
f_1(J)=\frac{2^{J+1}J!}{32\pi^6},
\qquad
f_2(J)=-4f_1(J),
\qquad
f_3(J)=-Jf_1(J),
\qquad
f_4(J)=-\frac{J(J-1)}{2}f_1(J).
\end{equation}
These expressions also hold at $J=0$, where they give the scalar three-point coefficients. The combination entering the dispersion relation is
\begin{equation}
\frac{b_J}{c_J}f_1(J)=\frac{2^{J+2}\zeta(J+2)}{8\pi^4}.
\end{equation}
For the identity, $b_{\mathbf 1}=c_{\mathbf 1}=1$ and
$(f_1,f_2)=(C_J,-2C_J)=\left(\frac{1}{4\pi^4},-\frac{1}{2\pi^4}\right)$.
As a check of these normalizations, the $\Delta=2$ data give $\mathrm{Vol}(S^3)\,\frac{b_{[\phi\phi]_{0,0}}}{c_{[\phi\phi]_{0,0}}}f_1(0)=\frac{1}{6}$, which is the total thermal spectral weight of the conductivity found in Section~\ref{u1current}.

The infinite sum in the dispersion relation therefore reduces to the $[\phi\phi]$ operators, and with the data above it becomes
\begin{align}
\mathcal S^{00}
={}&
\frac{1}{8\pi^4}
\sum_{\substack{J\geq4\\J\ {\rm even}}}
(-1)^{J/2}2^{J+2}\zeta(J+2)\,y^{J-2}
\Big[
\frac{(J+1)(J+2)}{2}\,\zeta_{\rm EH}(1;\tau,y)
\nonumber\\
&\hspace{4cm}-(2J+5)\,y^2\,\zeta_{\rm EH}(2;\tau,y)
+4y^4\,\zeta_{\rm EH}(3;\tau,y)
\Big].
\end{align}
The spin sum follows from the generating function
\begin{equation}
\sum_{h=2}^{\infty}
(-4y^2)^h\zeta(2h+2)
=
\frac{2\pi y\coth(2\pi y)-1}{8y^2}
-\zeta(2)+4y^2\zeta(4),
\end{equation}
with the powers of $J=2h$ generated by differentiation with respect to $y$.
Writing $t=2\pi y$, the result is
\begin{equation}
\mathcal S^{00}
=\frac{1}{16\pi^4}\Big[\mathcal A(y)\,\zeta_{\rm EH}(1;\tau,y)+\mathcal B(y)\,\zeta_{\rm EH}(2;\tau,y)+\mathcal C(y)\,\zeta_{\rm EH}(3;\tau,y)\Big],
\end{equation}
where
\begin{align}
\mathcal A(y)
&=
\frac{t^2\operatorname{csch}^2t\,(t\coth t-1)}{y^4}
-\frac{8\zeta(2)}{y^2}+192\zeta(4),
\\
\mathcal B(y)
&=
\frac{1-3t\coth t+2t^2\operatorname{csch}^2t}{y^2}
+40\zeta(2)-288\zeta(4)y^2,
\\
\mathcal C(y)
&=
4(t\coth t-1)-32\zeta(2)y^2+128\zeta(4)y^4.
\end{align}
The spin series converges for $0<y<1/2$, and these expressions provide
its analytic continuation. Adding the three low-lying contributions gives
\begin{align}
G_{\mathrm{dr}}^{00}
={}&
\frac{1}{16\pi^4}\Bigg[
\left(
\frac{t^2\operatorname{csch}^2t\,(t\coth t-1)}{y^4}
-\frac{8\zeta(2)}{y^2}
\right)\zeta_{\rm EH}(1;\tau,y)
\nonumber\\
&\qquad\quad+
\left(
\frac{1-3t\coth t+2t^2\operatorname{csch}^2t}{y^2}
+16\zeta(2)
\right)\zeta_{\rm EH}(2;\tau,y)
\nonumber\\
&\qquad\quad+(4t\coth t-8)\,\zeta_{\rm EH}(3;\tau,y)+8y^2\,\zeta_{\rm EH}(4;\tau,y)
\Bigg].
\end{align}
Using \eqref{eq:EH-integer}, this simplifies to
\begin{equation}
G_{\mathrm{dr}}^{00}(\tau,y)
=
\frac{\sinh^2(2\pi y)}{2y^2}
\frac{\cosh(2\pi y)\cos(2\pi\tau)-1}
{[\cosh(2\pi y)-\cos(2\pi\tau)]^4},
\end{equation}
which is precisely the exact Wick-contracted correlator given in \eqref{eq:current-cor-free}. Thus the dispersion relation reproduces the
exact density-density correlator without an additional arc term in this prescription. Same computation can be done for any other representation of the current correlator as well.

\section{Inverting a hydro correlator}
\label{app:InvertingHydro}
In this section, we take an example of a hydro-regime correlator for the density-density thermal correlator, transform it to the Euclidean signature and apply inversion formula to see if there can be a direct relation with a CFT. For clarity, define the positive density response
\begin{equation}\label{eq:hydro-positive-Euclidean}
	H^{00}(\omega_E,k)
	\equiv G_R^{00}(i|\omega_E|,k)
	=\frac{\chi Dk^2}{Dk^2+|\omega_E|}.
\end{equation}
In the Cartesian Euclidean-current convention of the preceding blocks,
$G_E^{00}=-H^{00}$. We perform the following integrals for $H^{00}$;
their overall sign is reversed when inserted into
\eqref{eq:current-momentum-inversion}. In particular, the negative
Euclidean temporal sign is a Wick-rotation factor, not a failure of
spectral positivity. The absolute value in
\eqref{eq:hydro-positive-Euclidean} is equally essential: replacing it
by $\omega_E$ evaluates the retarded function in the lower half-plane
and introduces a pole on the angular integration contour.

Set $p=Dq$ and write
\begin{equation}\label{eq:hydro-angular-input}
	\mathcal H(q,\eta)
	=\chi\frac{Dq(1-\eta^2)}{Dq(1-\eta^2)+|\eta|}.
\end{equation}
We now regard this leading hydrodynamic expression as a function at all
$q$ and apply the inversion to that \emph{extrapolated model}.
This is an explicit diagnostic, analogous to the deep-IR examples in
\cite{Barrat:2026jfg}; it does not replace the microscopic correlator
outside the hydrodynamic regime. Define
\begin{equation}
	B_L^H(q)=\frac{2\chi}{h_L^{(\nu)}}\int_0^1dt\,
	(1-t^2)^{\nu-\frac12}C_L^{(\nu)}(t)
	\frac{Dq(1-t^2)}{Dq(1-t^2)+t},\qquad L\ \text{even}.
\end{equation}
These quantities, and their Mellin pole coefficients, are real.

\paragraph{An exact Mellin representation.}
The full Mellin integral is particularly convenient. For $0<\Re\alpha<1$,
\begin{equation}
	\int_0^\infty dp\,\frac{p^{-\alpha}}{p+a}
	=\frac{\pi a^{-\alpha}}{\sin\pi\alpha},\qquad a>0.
\end{equation}
Expanding the Gegenbauer polynomial as
\begin{equation}
	C_L^{(\nu)}(t)=\sum_{j=0}^{L/2}c_{Lj}t^{L-2j},\qquad
	c_{Lj}=\frac{(-1)^j2^{L-2j}(\nu)_{L-j}}{j!(L-2j)!},
\end{equation}
we obtain
\begin{equation}\label{eq:hydro-full-Mellin}
	\mathfrak M_L^H(\alpha)
	\equiv\int_0^\infty\frac{dq}{q}\,q^{-\alpha}B_L^H(q)
	=\frac{\chi D^\alpha\pi}{h_L^{(\nu)}\sin\pi\alpha}
	\sum_{j=0}^{L/2}c_{Lj}
	\mathrm B\!\left(\frac{L-2j+1-\alpha}{2},
	\frac{d-1}{2}+\alpha\right).
\end{equation}
The difference between this expression and the UV transform is the
integral over $0<q<\Lambda$. Since $B_L^H(q)=O(q\log q)$ at the
origin, that difference is analytic for $\Re\alpha<1$. Therefore all
UV poles in $\Re\alpha\leq0$ are obtained directly from
\eqref{eq:hydro-full-Mellin}. Poles arising from the small-$q$ end of
the full Mellin transform must not be mistaken for UV OPE data.

The possible UV pole locations are
\begin{equation}\label{eq:hydro-pole-families}
	\alpha=-n,\quad n=0,1,\ldots,
	\qquad\text{and}\qquad
	\alpha=-\frac{d-1}{2}-m,\quad m=0,1,\ldots,
\end{equation}
subject to cancellations in the finite sum. Under the formal OPE
identification $\Delta=d-2-\alpha$, these give
$\Delta=d-2+n$ and $\Delta=(3d-5)/2+m$.
For even $d$ the second family has half-integer radial powers; for odd
$d$ the two families can collide and produce double poles, hence
$\log q$ terms. Their origin can be seen directly from
\eqref{eq:hydro-angular-input}: an expansion in $(Dq)^{-1}$ is
nonuniform near $|\eta|=1$, where $1-\eta^2=O((Dq)^{-1})$.
Keeping these angular regions is necessary for the inversion.

\paragraph{Explicit results in four dimensions.}
For $d=4$, $\nu=1$ and $h_L^{(1)}=\pi/2$. The first terms are
\begin{equation}\label{eq:hydro-d4-asymptotic}
	B_L^H(q)=\chi\delta_{L0}
	-\frac{4\chi I_L}{\pi Dq}
	+\frac{2\chi(L+1)}{(Dq)^{3/2}}+O(q^{-2}),
	\qquad
	I_L=\int_0^1dt\,\frac{t\,C_L^{(1)}(t)}{\sqrt{1-t^2}}.
\end{equation}
In particular,
\begin{equation}
	I_0=1,\qquad I_2=\frac53,\qquad I_4=\frac{23}{15},
\end{equation}
so the UV Mellin pole coefficients of the positive response are
\begin{equation}\label{eq:hydro-d4-residues}
	\begin{array}{c|ccc}
		&L=0&L=2&L=4\\ \hline
		\operatorname{Res}_{\alpha=0}\mathcal M_L^H
		&\chi&0&0\\[2pt]
		\operatorname{Res}_{\alpha=-1}\mathcal M_L^H
		&-\dfrac{4\chi}{\pi D}&-\dfrac{20\chi}{3\pi D}
		&-\dfrac{92\chi}{15\pi D}\\[6pt]
		\operatorname{Res}_{\alpha=-3/2}\mathcal M_L^H
		&\dfrac{2\chi}{D^{3/2}}&\dfrac{6\chi}{D^{3/2}}
		&\dfrac{10\chi}{D^{3/2}}
	\end{array}
\end{equation}
The $\alpha=-3/2$ coefficient is nonzero for every even $L$.
To match the Euclidean current OPE, all entries in the table acquire
the overall minus sign explained above.

\paragraph{Logarithmic terms in three dimensions.}
For $d=3$, $C_L^{(1/2)}=P_L$ and $h_L^{(1/2)}=2/(2L+1)$.
Define
\begin{equation}
	S_L=\sum_{j=0}^{L/2}c_{Lj}H_{(L-2j)/2},\qquad H_0=0.
\end{equation}
The leading nonconstant term is
\begin{equation}\label{eq:hydro-d3-asymptotic}
	B_L^H(q)=\chi\delta_{L0}
	+\frac{\chi}{h_L^{(1/2)}Dq}
	\bigl[S_L-\log(Dq)\bigr]
	+O(q^{-2}\log q).
\end{equation}
Equivalently, near $\alpha=-1$,
\begin{equation}\label{eq:hydro-d3-Laurent}
	\mathcal M_L^H(\alpha)
	=-\frac{\chi}{h_L^{(1/2)}D}\frac1{(\alpha+1)^2}
	+\frac{\chi[S_L-\log D]}{h_L^{(1/2)}D}
	\frac1{\alpha+1}+O(1).
\end{equation}
Here momenta and $D$ are expressed in the $\beta=1$ units used
throughout. Restoring units replaces logarithms of individual
dimensionful quantities by logarithms relative to the chosen Mellin
scale; the invariant momentum-space logarithm is $\log(Dq)$.
For the first three even harmonics,
$S_0=0$, $S_2=3/2$, and $S_4=45/16$.
Thus a simple-residue prescription alone misses part of the result.

\paragraph{Interpretation and unitarity.}
The inversion of a hydrodynamic extrapolation is not an extraction of
microscopic thermal OPE coefficients. In a unitary CFT in $d>2$, a
nonidentity scalar obeys $\Delta\geq(d-2)/2$, while a symmetric-traceless
primary with spin $J\geq1$ obeys $\Delta\geq J+d-2$.
Since a spin-$J$ current block has angular degree at most $J+2$,
the pole data at a fixed dimension must have finite angular support:
\begin{equation}\label{eq:current-unitarity-angular-support}
	L\leq\max\{2,\Delta-d+4\}.
\end{equation}
This is a necessary condition, not a replacement for the full conserved
tensor decomposition. It already rules out interpreting the hydrodynamic
results as a unitary current OPE. In $d=4$, the pole at $\alpha=-1$
would correspond to $\Delta=3$, where only scalar even-spin exchange
is allowed, yet its $L=4$ coefficient in
\eqref{eq:hydro-d4-residues} is nonzero. The pole at $\alpha=-3/2$
would correspond to $\Delta=7/2$ and has nonzero coefficients at
arbitrarily large even $L$. In $d=3$, the $\alpha=-1$ logarithm would
lie at $\Delta=2$ but likewise has every even angular harmonic.
Fourier-transform anomalies or perturbative anomalous dimensions can
produce logarithms, but they do not remove this finite-spin requirement.

There are two further distinctions. First, the constant $\chi$ in
\eqref{eq:hydro-d4-asymptotic} is a momentum polynomial in the isolated
density component. Its allocation to contact terms is sensitive to the
full tensor Ward identities and subtraction prescription. Its formal
location $\Delta=d-2$ does not establish the existence of a scalar
primary, and it is not the identity contribution. The identity has
$\Delta=0$ and gives the large-momentum current two-point function
with radial degree $d-2$ (and the appropriate logarithms in even
dimensions), which is absent from the hydrodynamic extrapolation.
Second, thermal coefficients contain products
$f_{\mathcal J\mathcal J\mathcal O}b_{\mathcal O}/c_{\mathcal O}$;
they need not all be positive. The inconsistencies above are violations
of the allowed dimension and spin structure, not conclusions drawn
from the signs of individual thermal coefficients.

The hydrodynamic pole, the Einstein relation, and spectral positivity
therefore constrain the infrared response, but do not determine its
ultraviolet completion. Nonhydrodynamic contributions must supply the
identity behavior and replace the inadmissible pole data of the
extrapolated model. The UV Mellin transform samples arbitrarily large
$q$, so neither $\chi$ nor $D$ by themselves fixes these additional
contributions or the microscopic OPE coefficients. Equation
\eqref{eq:hydro-full-Mellin} instead provides a precise way to diagnose
which parts of the formal inversion arise from extending diffusion
beyond its regime of validity.

\bibliography{refs.bib}
\bibliographystyle{./auxi/JHEP}

\end{document}